\documentclass[twocolumn,showpacs,amsfonts,aps,prc,floatfix,superscriptaddress,longbibliography%,nofootinbib]
]{revtex4-2}
\usepackage[colorlinks=true, pdfstartview=FitV, linkcolor=red, citecolor=blue, urlcolor=blue]{hyperref}
\usepackage{amsmath}
\usepackage{bm}
\usepackage{graphicx}
\usepackage{multirow}
\usepackage{xcolor}

\begin{document}

\title{
QCD equation of state for hydrodynamic evolution across critical surfaces
}

\author{Akihiko Monnai}
%\email[]{akihiko.monnai@oit.ac.jp}
\affiliation{Department of General Education, Faculty of Engineering, \\
Osaka Institute of Technology, Osaka 535-8585, Japan}

\author{Gr\'egoire Pihan}
%\email{gpihan@uh.edu}
\affiliation{Physics Department, University of Houston, Box 351550, Houston, TX 77204, USA}

\author{Bj\"orn Schenke}
%\email[]{bschenke@bnl.gov}
\affiliation{Physics Department, Brookhaven National Laboratory, Upton, NY 11973, USA}

\author{Chun Shen}
%\email[]{chunshen@wayne.edu}
\affiliation{Department of Physics and Astronomy, Wayne State University, Detroit, Michigan, USA}

\date{\today}

\begin{abstract}
We implement critical surfaces and first-order phase transitions in a four-dimensional model of the QCD equation of state with baryon, strangeness, and electric charge. The critical region of the three-dimensional Ising model is projected onto the crossover-type model of the equation of state \textsc{neos-4d}. The obtained equation of state is then applied to hydrodynamic simulations of the QCD matter created in relativistic nuclear collisions at a RHIC Beam Energy Scan energy. Numerical estimations indicate that the critical regions might leave imprints on the temperature and chemical potentials of the fireball. Rapidity distributions can be affected by the shape of the critical surfaces, but the effect is small.
\end{abstract}

%\pacs{25.75.-q, 25.75.Nq, 25.75.Ld}
%\keywords{}

\maketitle

%%%%%%%%%%%%%%%%%%%%%%%%%%%%%%%%%%%%%%%%%%%%%%%%%%%%%%%%%%%%%%%%
\section{Introduction}
\label{sec:intro}
\vspace*{-2mm}
%%%%%%%%%%%%%%%%%%%%%%%%%%%%%%%%%%%%%%%%%%%%%%%%%%%%%%%%%%%%%%%%

Elucidation of the phase structure of QCD is one of the primary goals of relativistic nuclear collisions. The quark-gluon plasma (QGP), a high-temperature phase of QCD, was discovered at the Relativistic Heavy Ion Collider (RHIC) \cite{Adcox:2004mh,Adams:2005dq,Back:2004je,Arsene:2004fa,Harris:2023tti} and later confirmed at the Large Hadron Collider (LHC) \cite{Aamodt:2010pa,ATLAS:2011ah,Chatrchyan:2012wg}. The transition from the hadronic phase to the QGP phase is established to be a crossover by lattice QCD simulations at vanishing chemical potentials \cite{Aoki:2006we, Borsanyi:2010bp, Bazavov:2011nk, Borsanyi:2024xrx}. Although finite-density regions cannot be directly computed by the lattice QCD method due to the fermion sign problem, effective theories predict a first-order phase transition at finite baryon chemical potentials, suggesting that there exists a critical point on the phase diagram \cite{Asakawa:1989bq,Stephanov:1998dy,Stephanov:2004wx}. There have also been lattice-QCD-based studies to explore the finite-density properties of QCD matter \cite{Borsanyi:2011sw,Bellwied:2015lba,Borsanyi:2018grb,Bazavov:2012jq, Ding:2015fca, Bazavov:2017dus} and to constrain the location of the critical point in recent years \cite{Basar:2023nkp,Clarke:2024ugt,Borsanyi:2025dyp,Shah:2024img}.

A defining property of the QCD matter produced in relativistic nuclear collisions is its nearly perfect fluidity \cite{Kolb:2000fha,Schenke:2010rr}. Hydrodynamic models incorporating an equation of state based on lattice QCD and Cooper--Frye particlization with thermal phase-space distributions quantitatively reproduce the measured hadron distributions. This agreement suggests that the system is close to local thermal equilibrium by the end of its hydrodynamic evolution, providing a basis for relating the thermodynamic properties of QCD to experimental observables in nuclear collisions.

At lower collision energies, stronger baryon stopping leads to a larger net baryon density in the rapidity region of interest, particularly around midrapidity, and hence to a larger baryon chemical potential $\mu_B$ in the produced QCD matter. Two phases of the beam energy scan (BES) programs have been performed at RHIC \cite{STAR:2010vob} to experimentally search for evidence of a critical point and/or a first-order phase transition. The change in the slope of directed flow $v_1$ \cite{STAR:2014clz,STAR:2017okv} and the anomalies in the net proton fluctuations \cite{STAR:2025zdq} have been reported as candidate signals of the critical behavior. Nuclear collisions at similar energies are being planned at various facilities including the Facility for Antiproton and Ion Research (FAIR) at the GSI Helmholtzzentrum f\"{u}r Schwerionenforschung \cite{CBM:2016kpk}, the Nuclotron-based Ion Collider fAcility (NICA) at the Joint Institute for Nuclear Research \cite{NICA:2016}, the High Intensity heavy-ion Accelerator Facility (HIAF) at the Institute of Modern Physics \cite{Zhou:2022pxl}, and the Japan Proton Accelerator Research Complex (J-PARC) at the Japan Atomic Energy Agency and the High Energy Accelerator Research Organization \cite{JPARC-HI:2016}.

The strong interaction conserves electric charge and strangeness. This means that the conjugate chemical potentials $\mu_Q$ and $\mu_S$ need to be taken into consideration when discussing the QCD phase diagram in heavy-ion collisions. The four-dimensional QCD equation of state has been studied extensively in recent years \cite{Werner:2010aa,Monnai:2019hkn,Noronha-Hostler:2019ayj,Aryal:2020ocm,Karthein:2021nxe,Schafer:2021csj,Monnai:2021kgu,Monnai:2024pvy,Plumberg:2024leb,Abuali:2025tbd,Pala:2025qoa,Li:2026hnl,Shah:2026mzu,DiClemente:2026hne,Gyure:2026stu,Jahan:2026hvs}. 

In the four dimensional space spanned by the temperature and chemical potentials, the critical point is promoted to a critical surface, and the first-order phase transition line to a hypersurface. These structures need to be implemented in the equation of state used in hydrodynamic models of nuclear collisions to correctly analyze the experimental data and extract information regarding the critical behavior \cite{Shah:2026mzu,DiClemente:2026hne,Gyure:2026stu}.

We construct a four-dimensional equation of state model with critical surfaces and a first-order phase transition by extending the \textsc{neos-4d} model \cite{Monnai:2019hkn,Monnai:2024pvy} in this study. The three-dimensional Ising model, which is considered to belong to the same static universality class as QCD \cite{Berges:1998rc,Halasz:1998qr,Stephanov:1998dy}, is used to describe the critical region \cite{Nonaka:2004pg,Parotto:2018pwx,Karthein:2021nxe,Kapusta:2021oco,Mroczek:2022oga,Kahangirwe:2024cny,Karthein:2024zvs}.
The thermodynamic consistency and the causality condition on the speed of sound are checked in the phase space of relevance to typical relativistic nuclear collisions during the numerical construction. Isentropic trajectories are computed to elucidate the phase space explored in nuclear collider experiments. We also perform hydrodynamic simulations of Au+Au collisions at a RHIC BES energy using the obtained equation of state and determine the effects of critical surfaces on the spacetime evolution of the fireball as well as on the rapidity distributions of the net charges.

This paper is organized as follows. Section~\ref{sec:model} presents the formalism for the integration of the critical regions into the equation of state with multiple conserved charges. Numerical construction of the critical equation of state is shown in Sec.~\ref{sec:num}. Its application to the hydrodynamic model of relativistic nuclear collisions is demonstrated in Sec.~\ref{sec:application}. Section~\ref{sec:summary} presents the summary and outlook. We employ natural units $c=\hbar=k_B=1$ and the metric $g^{\mu \nu} = \mathrm{diag(+,-,-,-)}$. 

%%%%%%%%%%%%%%%%%%%%%%%%%%%%%%%%%%%%%%%%%%%%%%%%%%%%%%%%%%%%%%%%
\section{The equation of state}
\label{sec:model}
\vspace*{-2mm}
%%%%%%%%%%%%%%%%%%%%%%%%%%%%%%%%%%%%%%%%%%%%%%%%%%%%%%%%%%%%%%%%

The equation of state model is constructed by mapping the critical region of the three-dimensional Ising model onto the crossover baseline, which is a technique established on the $\mu_B$-$T$ phase diagram \cite{Nonaka:2004pg,Parotto:2018pwx,Karthein:2021nxe}. Here we consider the pressure
\begin{eqnarray}
P(T,\mu_B,\mu_Q, \mu_S)&=&P_\mathrm{crossover}(T,\mu_B,\mu_Q, \mu_S)\nonumber \\
&+&P_\mathrm{critical}(T,\mu_B,\mu_Q, \mu_S),
\end{eqnarray}
and use a model of the four-dimensional equation of state \textsc{neos-4d} \cite{Monnai:2019hkn,Monnai:2024pvy} as the crossover baseline. The model is constructed as a smooth interpolation of the pressure from lattice QCD simulations with the Taylor expansion method up to the fourth order \cite{Bazavov:2012jq, Ding:2015fca, Bazavov:2017dus}, partially supplemented with parametrized sixth-order susceptibilities, and that of the hadron resonance gas model with resonances of masses up to 2 GeV and composed of light quarks as listed by the Particle Data Group \cite{Tanabashi:2018oca}.

The hypersurface of the quark-hadron transition temperature is assumed to be quadratic in the chemical potentials: 
\begin{eqnarray}
T_c(\mu_B,\mu_Q,\mu_S) = T_0 \bigg(1-\sum_{X\leq Y} \kappa_2^{XY} \frac{\mu_X\mu_Y}{T_{0}^2} \bigg), \label{eq:tc}
\end{eqnarray}
where $T_0 = T_{c}(0,0,0)$ and $X,Y\in \{B,Q,S\}$. Note that this temperature is different from the connecting temperature used for the construction of the crossover equation of state. The diagonal coefficients $\kappa_2^{XX}$ have been obtained in lattice QCD simulations using the chiral order parameter and the disconnected chiral susceptibility \cite{HotQCD:2018pds}. Here $T_0 = 0.1565$~GeV and  $\kappa_2^{BB} = 0.016$ are used. For the other coefficients, we consider two cases: (i) the flat hypersurface case where $\kappa_2^{XY}$=0 for $XY\neq BB$, and (ii) the full tilted hypersurface case where $\kappa_2^{QQ} = 0.029$, and $\kappa_2^{SS} = 0.017$. The off-diagonal coefficients $\kappa_2^{BQ} = 0.005$ and $\kappa_2^{QS} = 0.006$ are derived from isospin symmetry, under which the transition temperature satisfies $T_c(\mu_B,\mu_Q,\mu_S)=T_c(\mu_B+\mu_Q,-\mu_Q,\mu_S+\mu_Q)$. $\kappa_2^{BS} = -0.022$ is determined so that it reproduces $\kappa_2^{B,f}$, the baryonic coefficient at $n_Q=0.4n_B$ and $n_S=0$ from lattice QCD, defined in \cite{HotQCD:2018pds}.

We use the case where the transition temperature depends only on $\mu_B$, which is often assumed in analyses of the conventional two-dimensional phase diagram, as a reference to clarify the impact of the full four-dimensional treatment. We label this case ``flat'' as it has no dependence on $\mu_S$ or $\mu_Q$.

The critical part is constructed as 
\begin{eqnarray}
P_\mathrm{critical}(T,\mu_B,\mu_Q,\mu_S)&=&P_\mathrm{c}(T,\mu_B,\mu_Q,\mu_S)\nonumber\\
&+&P_\mathrm{c}(T,-\mu_B,-\mu_Q,-\mu_S),\label{eq:Pcritical}
\end{eqnarray}
and
\begin{eqnarray}
P_c= \lambda Nf_\mathrm{cut} \hat{P}_\mathrm{Ising}, \label{eq:Pcritical2}
\end{eqnarray}
where $\lambda$ is the normalization constant, $N(T,\mu_B,\mu_Q,\mu_S)$ is the dimension factor, $f_\mathrm{cut}(T,\mu_B,\mu_Q,\mu_S)$ is the regulator of the critical region, and $\hat{P}_\mathrm{Ising}(T,\mu_B,\mu_Q,\mu_S)$ is the normalized singular pressure of the Ising model defined at positive $\mu_B$. The charge conjugate term is necessary for the C-symmetry. 

The critical exponents are encoded in the normalized singular pressure $\hat{P}_\mathrm{Ising} (r,h)$, where $r$ and $h$ are the reduced temperature and the external magnetic field. They are parametrized \cite{Schofield:1969zzac,Guida:1996ep} with variables $R$ and $\theta$ as
\begin{eqnarray}
\hat{P}_\mathrm{Ising} (r,h) = h_0 M_0 R^{2-\alpha} f(\theta),
\end{eqnarray}
with
\begin{eqnarray}
r&=&R(1-\theta^2), \\
h&=&h_0 R^{\beta \delta} \theta (1+a\theta^2+b\theta^4),
\end{eqnarray}
where $a = -0.762$ and $b = 0.00804$.
The critical exponents are set to $\beta = 0.326$, $\delta = 4.80$, and $\alpha = 2-\beta(\delta+1)$. $f(\theta)$ is determined so that the magnetization is 
\begin{eqnarray}
M = M_0 R^\beta \theta =\bigg(\frac{\partial \hat{P}_\mathrm{Ising}}{\partial h}\bigg)_r.
\end{eqnarray}

%%%%%%%%%%%%%%%%%%%%%%%%%%%%%%%%%%%%%%%%%%%%%%%%%%%%%%%%%%%%%%%
\begin{figure}[tb]
\includegraphics[width=3.2in]{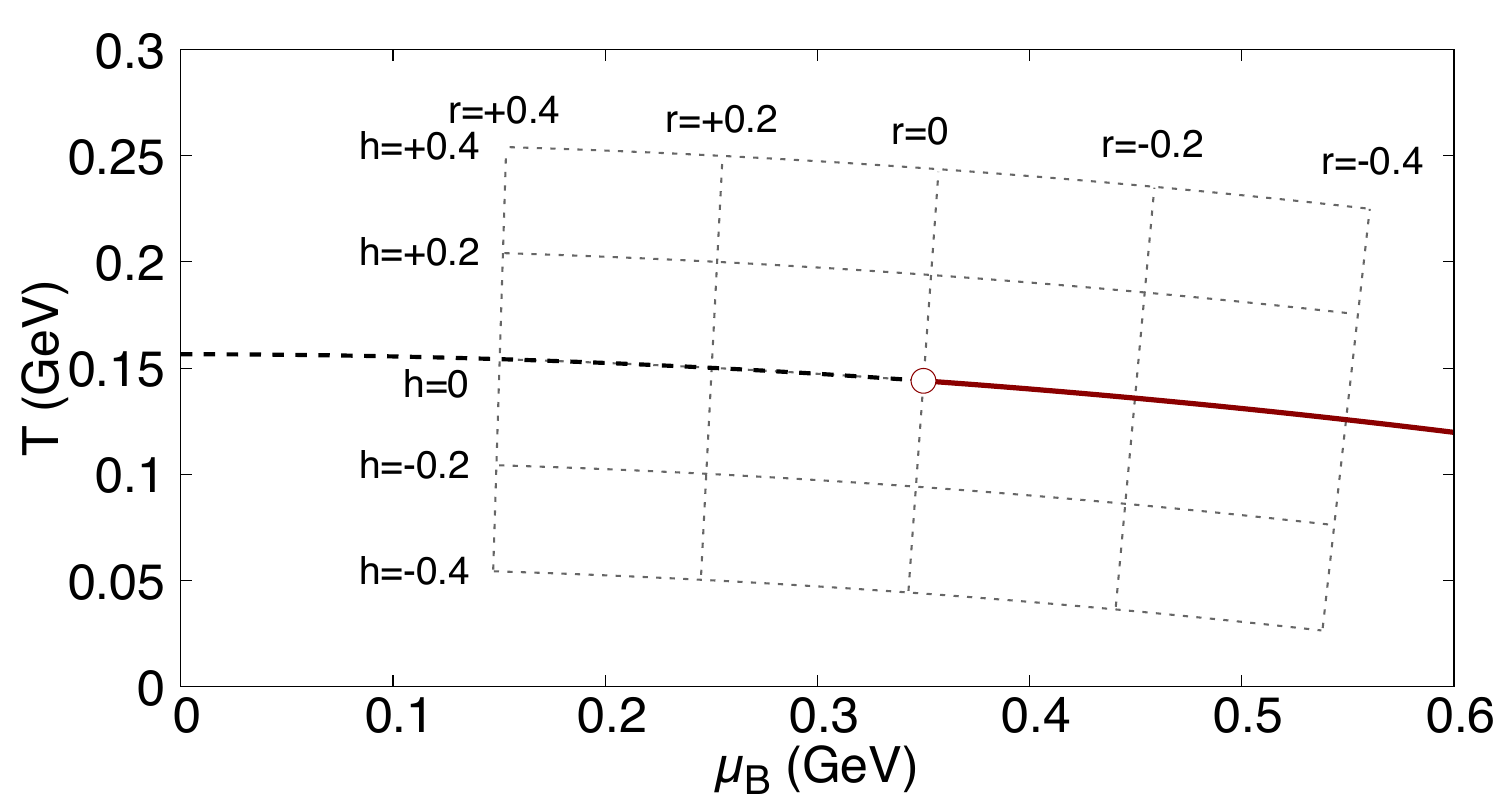}
\caption{The mapping of the critical structure from $(r,h)$ to $(\mu_B,T)$ at $\mu_Q=\mu_S=0$ when $\mu_{B}^\mathrm{cs} = 0.35$ GeV.}
\label{fig:map}
\end{figure}
%%%%%%%%%%%%%%%%%%%%%%%%%%%%%%%%%%%%%%%%%%%%%%%%%%%%%%%%%%%%%%%

\begin{figure}[tb]
\includegraphics[width=3.4in]{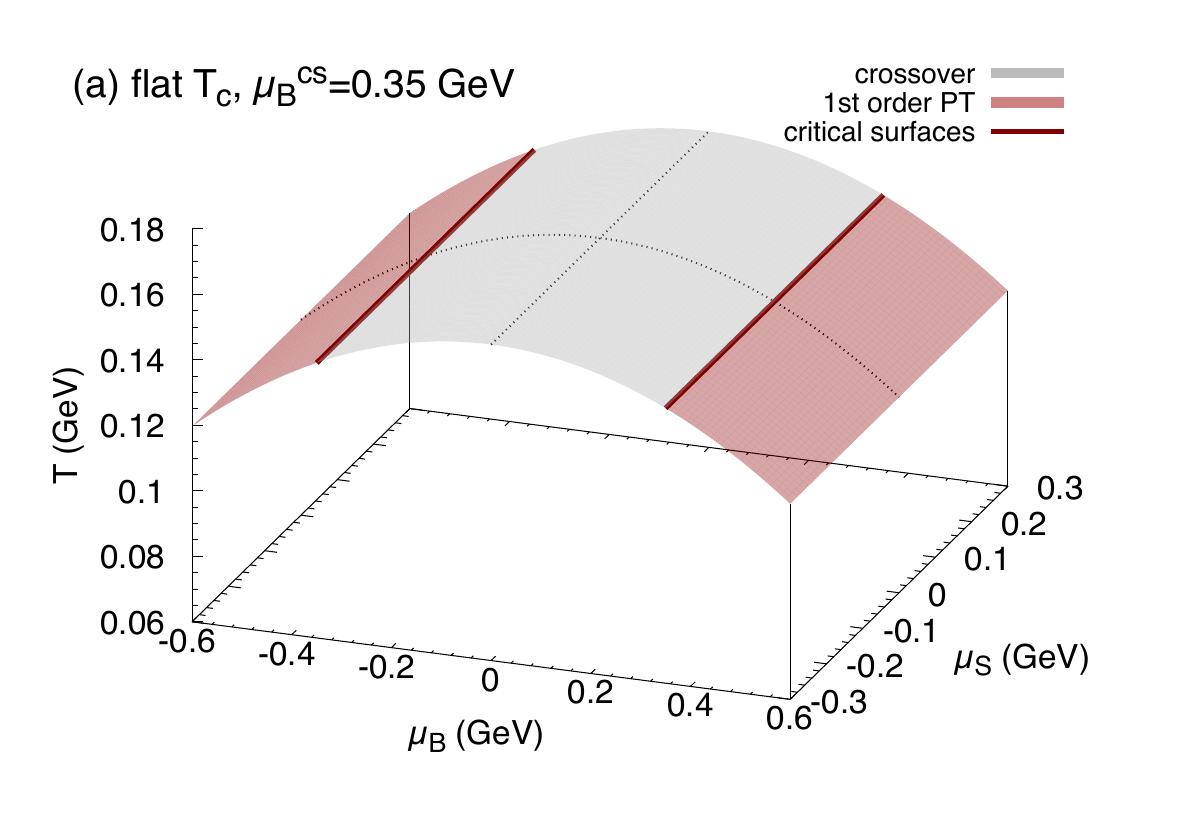}
\includegraphics[width=3.4in]{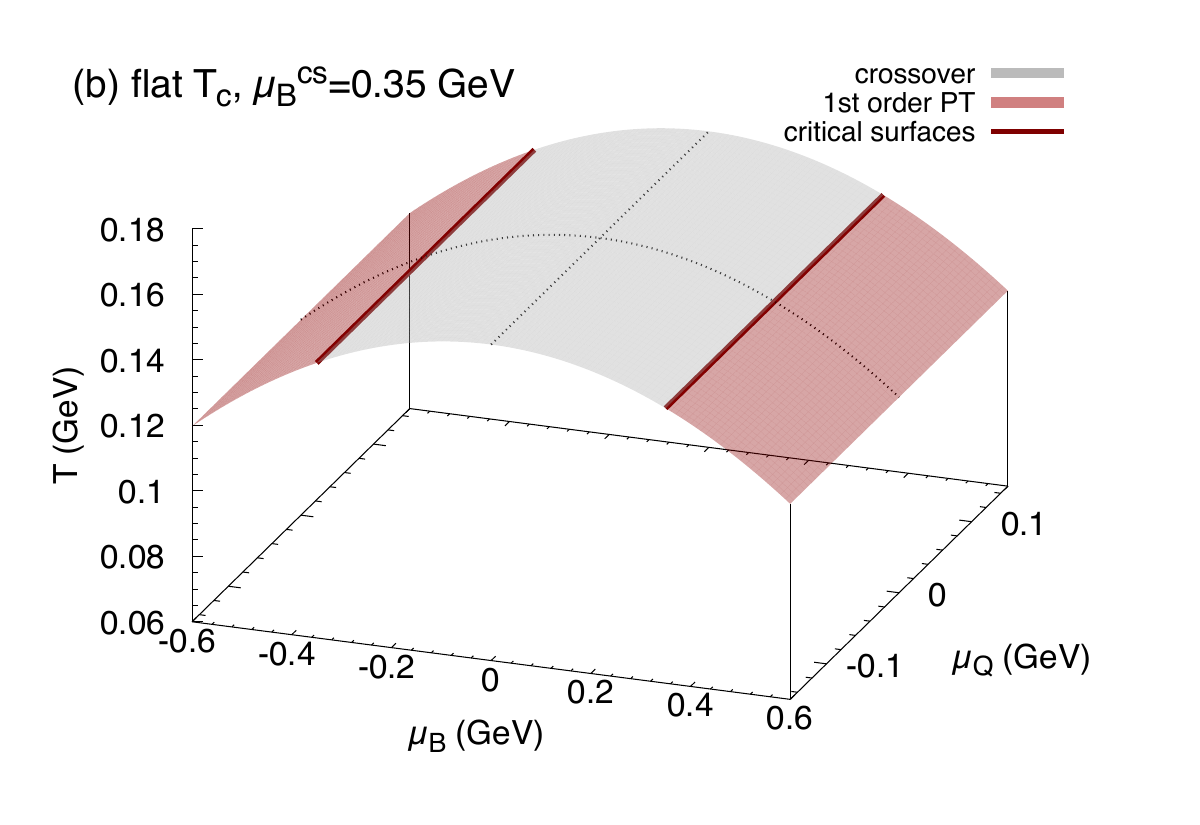}
\caption{The flat $T_c$ hypersurface and the critical surfaces on the (a) $\mu_Q=0$ and (b) $\mu_S
=0$ slices for $\mu_{B}^\mathrm{cs} = 0.35$ GeV.}
\label{fig:flat_surface}
\end{figure}

\begin{figure}[tb]
\includegraphics[width=3.4in]{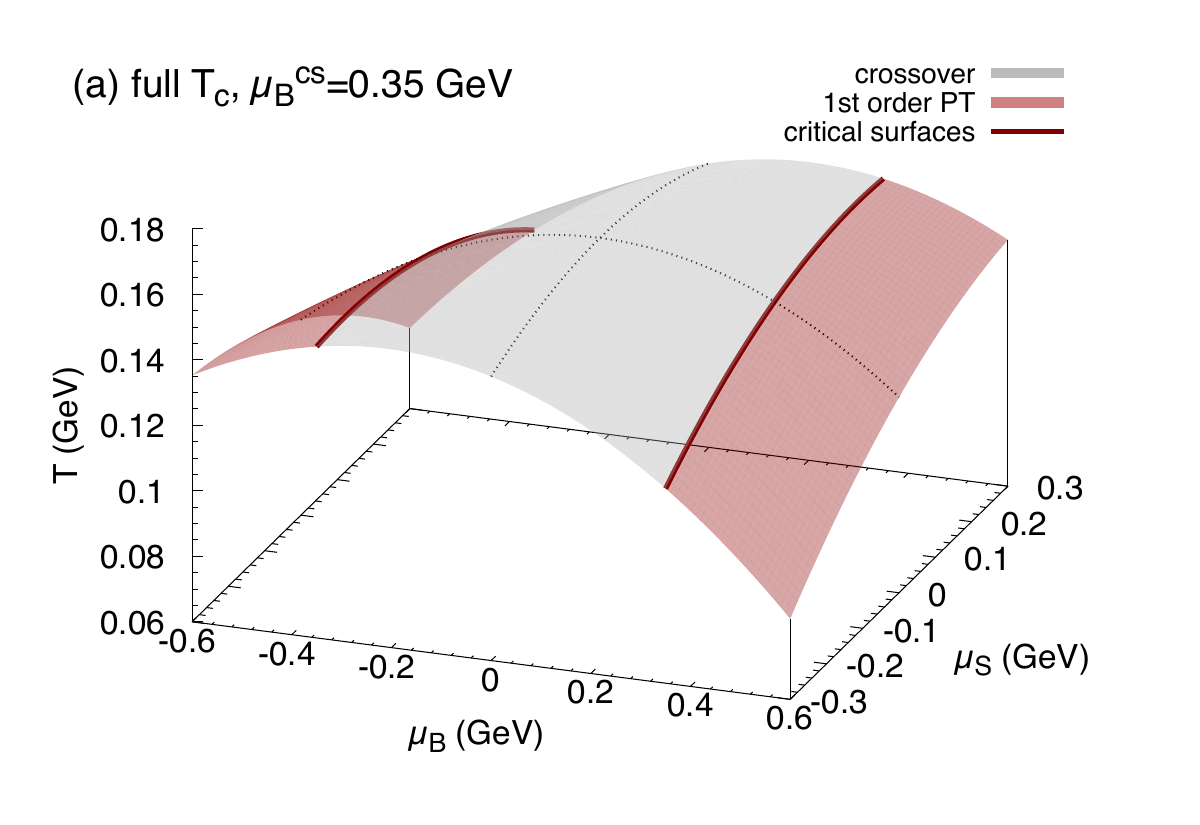}
\includegraphics[width=3.4in]{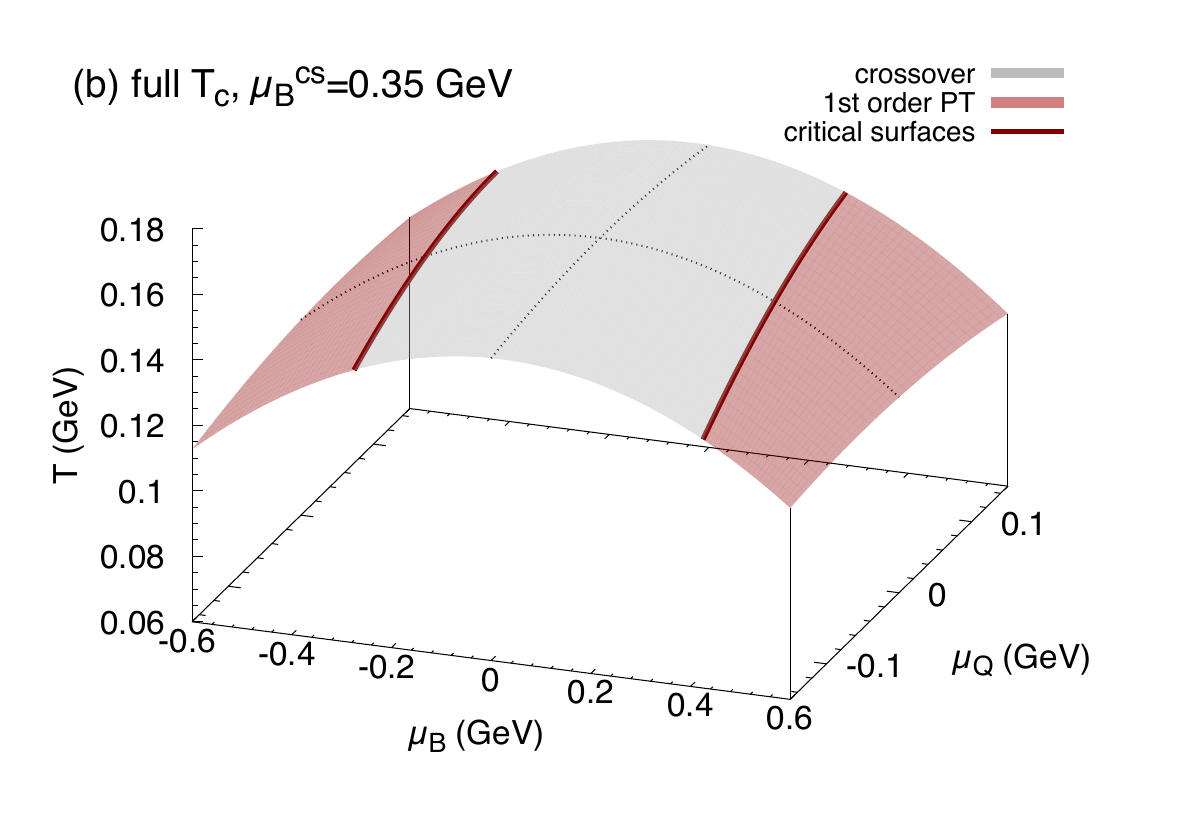}
\caption{The full $T_c$ hypersurface and the critical surfaces on the (a) $\mu_Q=0$ and (b) $\mu_S
=0$ slices for $\mu_{B}^\mathrm{cs} = 0.35$ GeV.}
\label{fig:full_surface}
\end{figure}

The mapping from the three-dimensional Ising model to the QCD phase diagram is non-universal and thus not unique. For the flat $T_c$ scenario, 
the critical region is mapped via
\begin{eqnarray}
r&=&-c_1 l,\\
h&=&c_2 d,
\end{eqnarray}
where $l$ is the arc distance from the critical surface on the hypersurface of the transition temperature $T_c$ in the direction of $\mu_B$ and $d$ is the offset perpendicular to the $T_c$ hypersurface (Fig.~\ref{fig:map}). We note that one can choose a non-perpendicular offset which is to be studied in the future. Tilting of $r$ in the $\mu_Q$ or $\mu_S$ direction can be absorbed into the variation of $c_1$. Here we use constants $c_1 = 2$ GeV$^{-1}$ and $c_2 = 4$ GeV$^{-1}$ for simplicity. For the full tilted $T_c$ scenario, $\mu_B$ is replaced with $\mu_B+\mu_Q/2$ to impose isospin symmetry. The $\mu_Q$ and $\mu_S$ dependencies of the critical surface are also introduced through $T_c (\mu_B,\mu_Q,\mu_S)$ in this case. The numerical results for the critical region with the flat and full tilted $T_c$ hypersurfaces are shown in Figs.~\ref{fig:flat_surface} and \ref{fig:full_surface}, respectively. We treat the location of the critical surface on the $\mu_Q=\mu_S=0$ plane, $\mu_{B}^\mathrm{cs}$, as a parameter in this study. See also Refs.~\cite{Shah:2026mzu,DiClemente:2026hne,Gyure:2026stu} for other types of critical surfaces.

%%%%%%%%%%%%%%%%%%%%%%%%%%%%%%%%%%%%%%%%%%%%%%%%%%%%%%%%%%%%%%%
%%%%%%%%%%%%%%%%%%%%%%%%%%%%%%%%%%%%%%%%%%%%%%%%%%%%%%%%%%%%%%%

%%%%%%%%%%%%%%%%%%%%%%%%%%%%%%%%%%%%%%%%%%%%%%%%%%%%%%%%%%%%%%%
%%%%%%%%%%%%%%%%%%%%%%%%%%%%%%%%%%%%%%%%%%%%%%%%%%%%%%%%%%%%%%%

\begin{figure}[tb]
\includegraphics[width=3.2in]{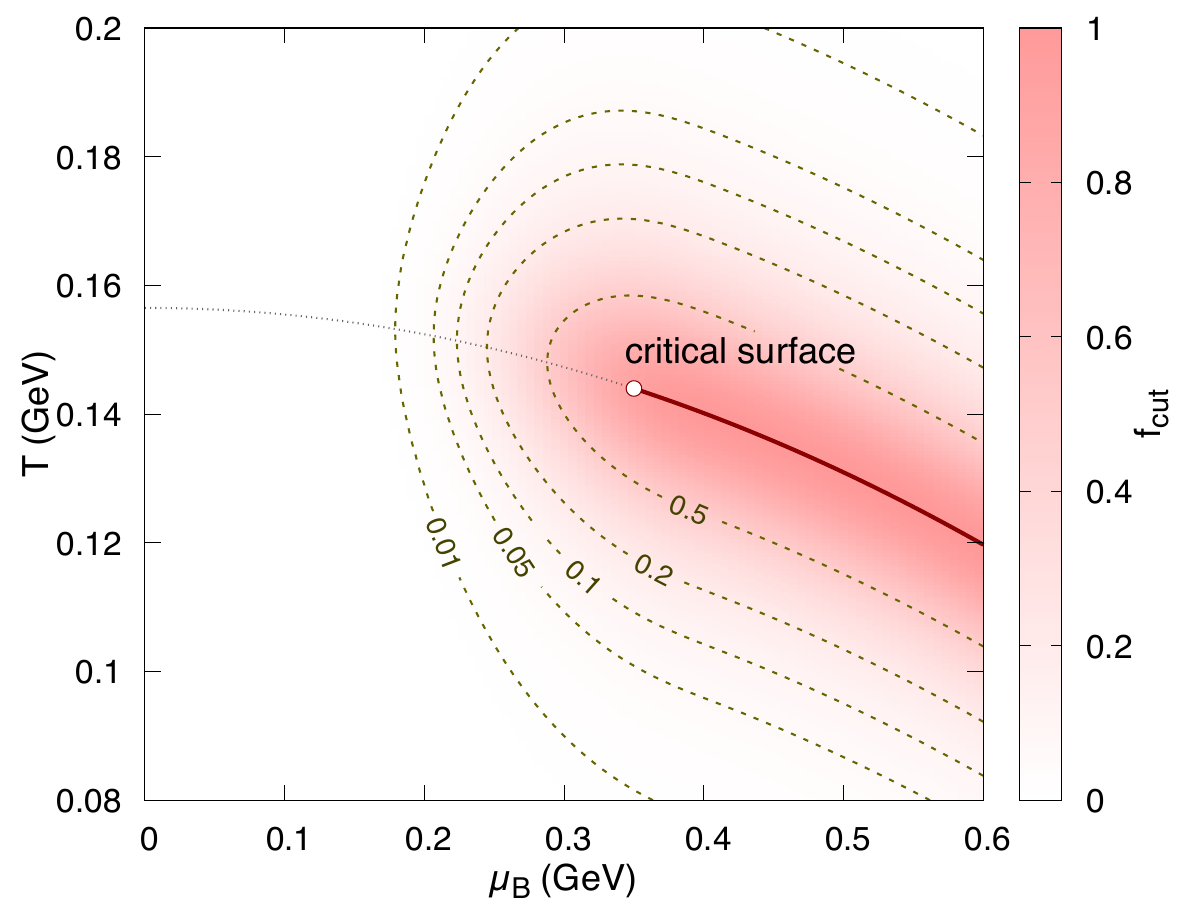}
\caption{The critical region regulated by $f_\mathrm{cut}$ at $\mu_Q=\mu_S=0$ when $\mu_{B}^\mathrm{cs} = 0.35$ GeV.}
\label{fig:fcut}
\end{figure}

The window function $f_\mathrm{cut}$ regulates the critical region to ensure that it does not contaminate the thermodynamic properties far away from the critical surface (Fig.~\ref{fig:fcut}). It determines the boundary of the critical region in the current model. Here it is parametrized with hyperbolic truncations in $T$ and a smooth polynomial truncation in $\mu_B$ for the flat transition hypersurface as
\begin{eqnarray}
f_\mathrm{cut} &=& S\bigg(\frac{\mu_B-\mu_{B;\mathrm{low}}}{\Delta \mu_B}\bigg)\operatorname{sech} \bigg( \frac{T-T_c}{\Delta T}\bigg) \nonumber \\
&\times&\frac{1}{2}\bigg(1+\tanh\frac{T-T_\mathrm{low}}{\Delta T_\mathrm{low}}\bigg) ,
\end{eqnarray}
where
\begin{eqnarray}
S(x)&=&
\begin{cases}
0&(x<0)\\
c_5x^5+c_6x^6+c_7x^7+c_8x^8 &(0\leq x\leq1)\\
1&(x>1)
\end{cases}. \nonumber\\ 
&&
\end{eqnarray}
$c_5=56, c_6=-140,c_7=120,c_8=-35$ are employed so that $S(0)=0$, $S(1)=1$, and the derivatives are vanishing up to the fourth order at $x=0$ and to the third order at $x=1$ to avoid contaminating the susceptibilities and critical properties. We use the smearing widths of $\Delta T = 0.012$~GeV, $\Delta T_\mathrm{low} = 0.01$~GeV and $\Delta \mu_B = 0.3$~GeV. $T_\mathrm{low}=0.05$ GeV and $\mu_{B;\mathrm{low}}=\mu_{B}^\mathrm{cs}-\mu_0$ where $\mu_0=0.23$ GeV. For the full tilted transition hypersurface, $\mu_B$ is again replaced by $\mu_B+\mu_Q/2$. $\mu_Q$ and $\mu_S$ dependencies are introduced through $T_c$. The parameters satisfy the non-negativity conditions for the state variables and the causality condition for the speed of sound in the phase space relevant to nuclear collisions. The window function is also introduced for the charge conjugate sector through Eq.~(\ref{eq:Pcritical}). The overall magnitude of the critical term is controlled by the normalization constant $\lambda$ in Eq.~(\ref{eq:Pcritical2}). The aforementioned conditions imply that $\lambda$ is bounded to a few tenths for the region of the phase diagram relevant to our study in the current parameter settings. We use $\lambda = 0.3$ in the following calculations. Systematic variation of the non-universal parameters will be explored in future studies.

%%%%%%%%%%%%%%%%%%%%%%%%%%%%%%%%%%%%%%%%%%%%%%%%%%%%%%%%%%%%%%%
%%%%%%%%%%%%%%%%%%%%%%%%%%%%%%%%%%%%%%%%%%%%%%%%%%%%%%%%%%%%%%%

The prefactor $N(T,\mu_B,\mu_Q,\mu_S)$ ensures that the critical contribution has the dimensions of pressure. It affects the temperature and chemical potential dependencies of the non-universal amplitude for the critical region. $N$ should be a smooth function free of a transition structure. We choose $N$ to be the pressure of an ideal gas of massless quarks and gluons, which depends explicitly on the chemical potentials:
\begin{equation}
N = \frac{19\pi^2}{36}T^4
+\sum_{f=u,d,s}\left(\frac{1}{2}\mu_f^2T^2+\frac{\mu_f^4}{4\pi^2}\right),
\end{equation}
where $\mu_f$ are the quark chemical potentials. This choice does not affect the critical exponents, which are determined solely by $\hat{P}_\mathrm{Ising}$. One could alternatively choose a constant \cite{Parotto:2018pwx} or $T^4$.

%%%%%%%%%%%%%%%%%%%%%%%%%%%%%%%%%%%%%%%%%%%%%%%%%%%%%%%%%%%%%%%%
\section{Numerical results}
\label{sec:num}
\vspace*{-2mm}
%%%%%%%%%%%%%%%%%%%%%%%%%%%%%%%%%%%%%%%%%%%%%%%%%%%%%%%%%%%%%%%%

\subsection{Thermodynamic variables}

%%%%%%%%%%%%%%%%%%%%%%%%%%%%%%%%%%%%%%%%%%%%%%%%%%%%%%%%%%%%%%%
\begin{figure}[tb]
\includegraphics[width=3.4in]{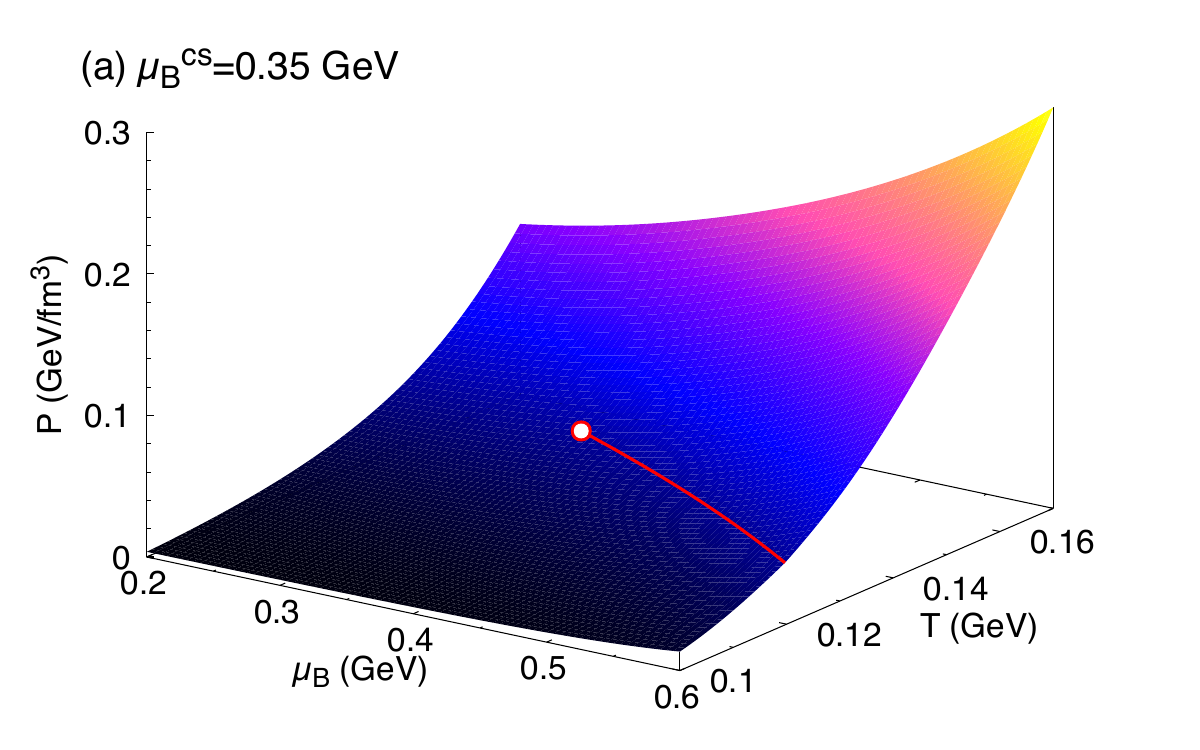}
\includegraphics[width=3.4in]{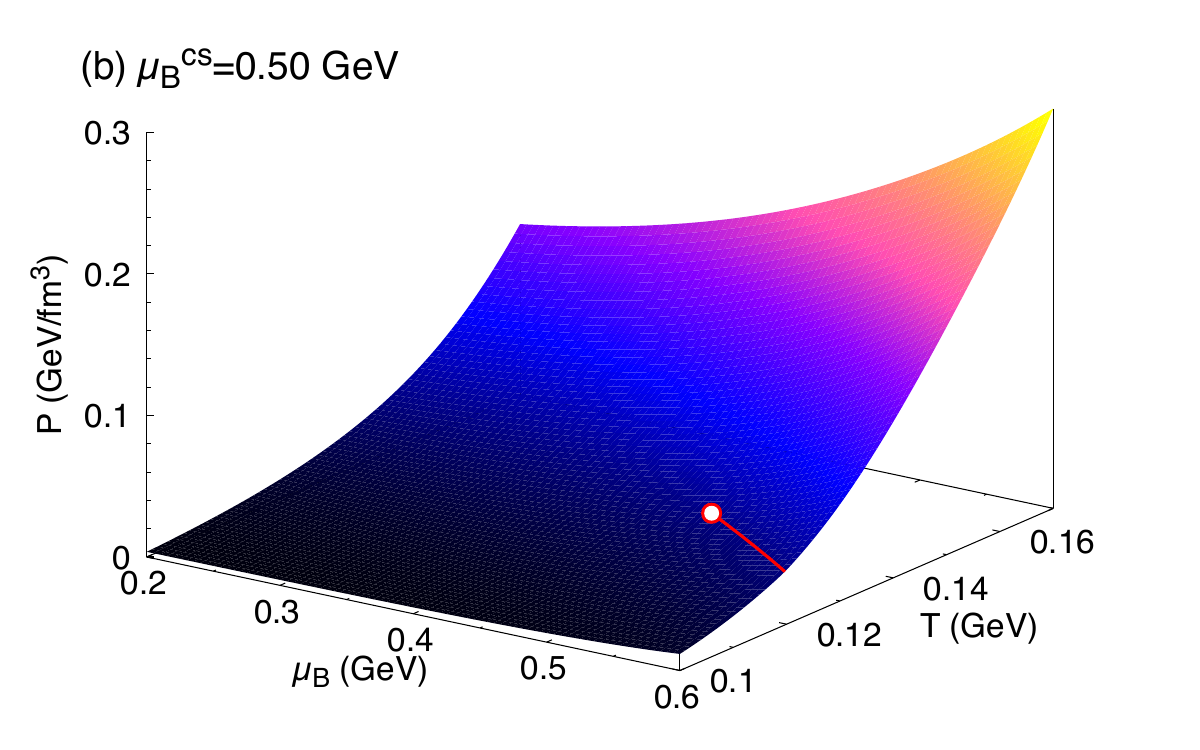}
\caption{The pressure at $\mu_Q=\mu_S=0$ with the critical structure at (a) $\mu_{B}^\mathrm{cs} =$ 0.35 GeV and (b) 0.50 GeV. The solid line denotes the first-order phase transition.}
\label{fig:p}
\end{figure}
%%%%%%%%%%%%%%%%%%%%%%%%%%%%%%%%%%%%%%%%%%%%%%%%%%%%%%%%%%%%%%%

\begin{figure}[tb]
\includegraphics[width=3.4in]{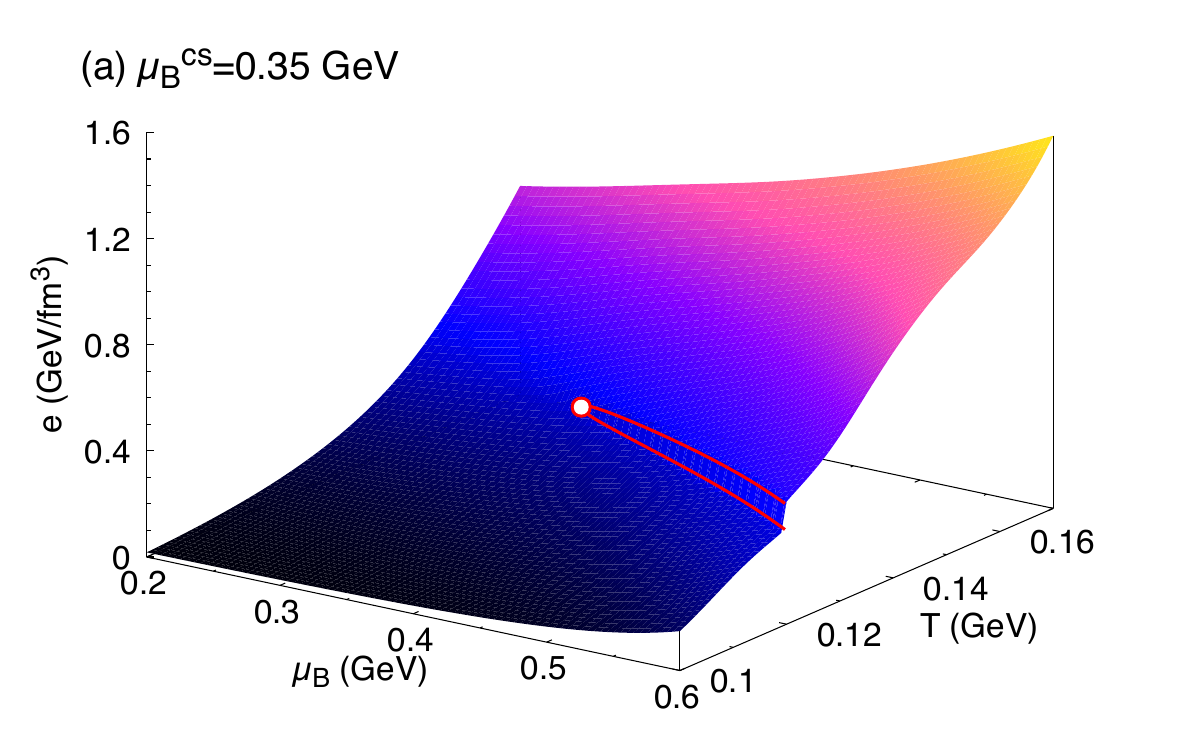}
\includegraphics[width=3.4in]{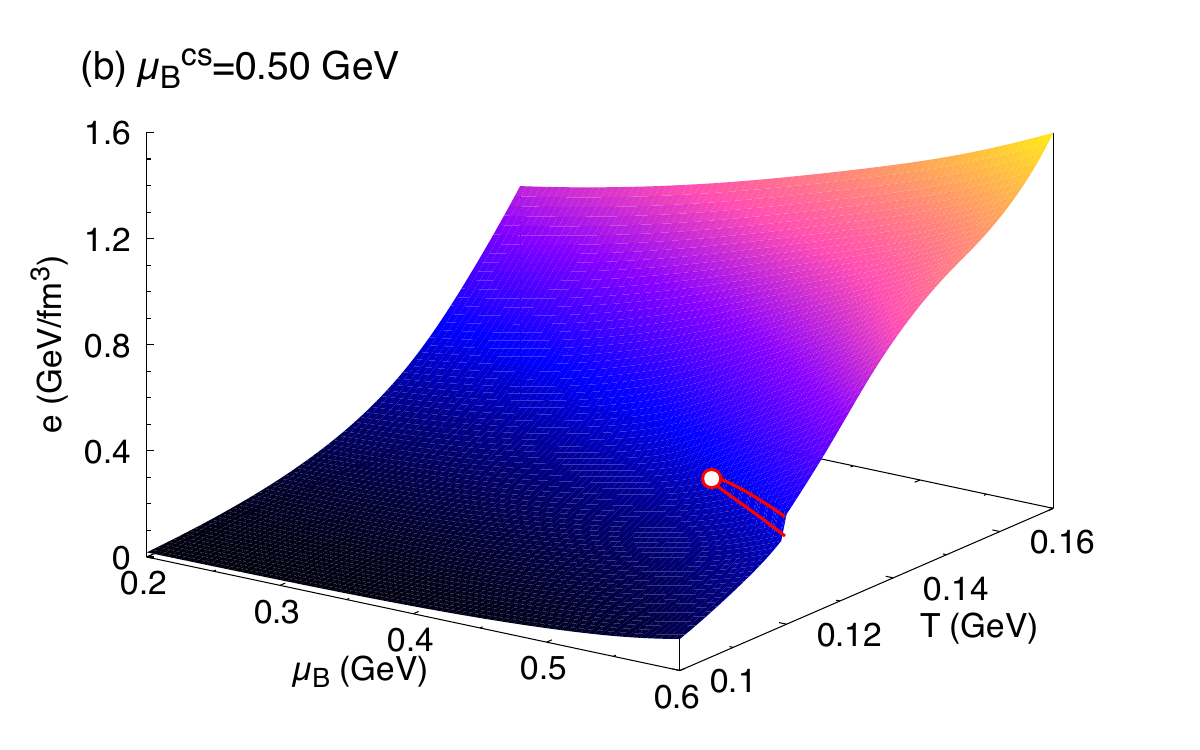}
\caption{The energy density at $\mu_Q=\mu_S=0$ with the critical structure at (a) $\mu_{B}^\mathrm{cs} =$ 0.35 GeV and (b) 0.50 GeV. The solid line denotes the first-order phase transition.}
\label{fig:e}
\end{figure}

The pressure $P$ as a function of $T$ and $\mu_B$ at ${\mu_Q=\mu_S=0}$ is shown in Fig.~\ref{fig:p} for different locations of the critical surfaces $\mu_B^\mathrm{cs} = 0.35$ and 0.5 GeV. The corresponding temperatures are $T^\textrm{cs}=0.14$ and 0.13 GeV, respectively. It should be noted that the flat and full $T_c$ scenarios yield the same pressure at $\mu_Q=\mu_S=0$. A small kink appears at the first-order phase transition denoted by the solid line. This translates into the latent heat in the energy density $e$ (Fig.~\ref{fig:e}) through the thermodynamic relations 
\begin{eqnarray}
e &=& Ts-P+\sum_X \mu_Xn_X,\\
s &=& \bigg(\frac{\partial P}{\partial T}\bigg)_{\mu_X},
\end{eqnarray}
where $s$ is the entropy density, $n_X$ is the conserved charge density, and $X\in\{ B,Q,S \}$. The latent heat becomes larger towards large $\mu_B$. 

The jump in the first-order phase transition can be quantified by the chemical potential dependence of $T_c$. The pressure is continuous at $T_c$ so the Gibbs-Duhem relation $dP=sdT+\sum_X n_Xd\mu_X$ leads to the four-dimensional Clausius-Clapeyron equation
\begin{eqnarray}
s^-dT+\sum_X n_X^-d\mu_X= s^+dT+\sum_X n_X^+d\mu_X,
\end{eqnarray}
for the variation along $T_c$ where the minus and plus signs denote the hadronic and the QGP phases, respectively. The jump in the energy density can be defined as $\Delta e =e^+-e^-$ and similarly for the other thermodynamic variables. This leads to 
\begin{eqnarray}
\Delta n_X&=&-\Delta s \frac{\partial T_c}{\partial \mu_X}\nonumber \\
&=&\Delta s \bigg(2\kappa_2^{XX}\frac{\mu_X}{T_0}+\sum_{X\neq Y} \kappa_2^{XY} \frac{\mu_Y}{T_{0}} \bigg) ,\\
\Delta e&=&T_c\Delta s +\sum_X \mu_X\Delta n_X,
\end{eqnarray}
using the definition of $T_c$ (\ref{eq:tc}). The flat $T_c$ scenario has a jump in $e$ and $n_B$ but not in $n_Q$ and $n_S$ because  $\Delta n_Q=\Delta n_S=0$ follows from $\kappa_2^{QX}=\kappa_2^{SX}=0$.

%%%%%%%%%%%%%%%%%%%%%%%%%%%%%%%%%%%%%%%%%%%%%%%%%%%%%%%%%%%%%%%
%%%%%%%%%%%%%%%%%%%%%%%%%%%%%%%%%%%%%%%%%%%%%%%%%%%%%%%%%%%%%%%

%%%%%%%%%%%%%%%%%%%%%%%%%%%%%%%%%%%%%%%%%%%%%%%%%%%%%%%%%%%%%%%
\begin{figure}[tb]
\includegraphics[width=3.4in]{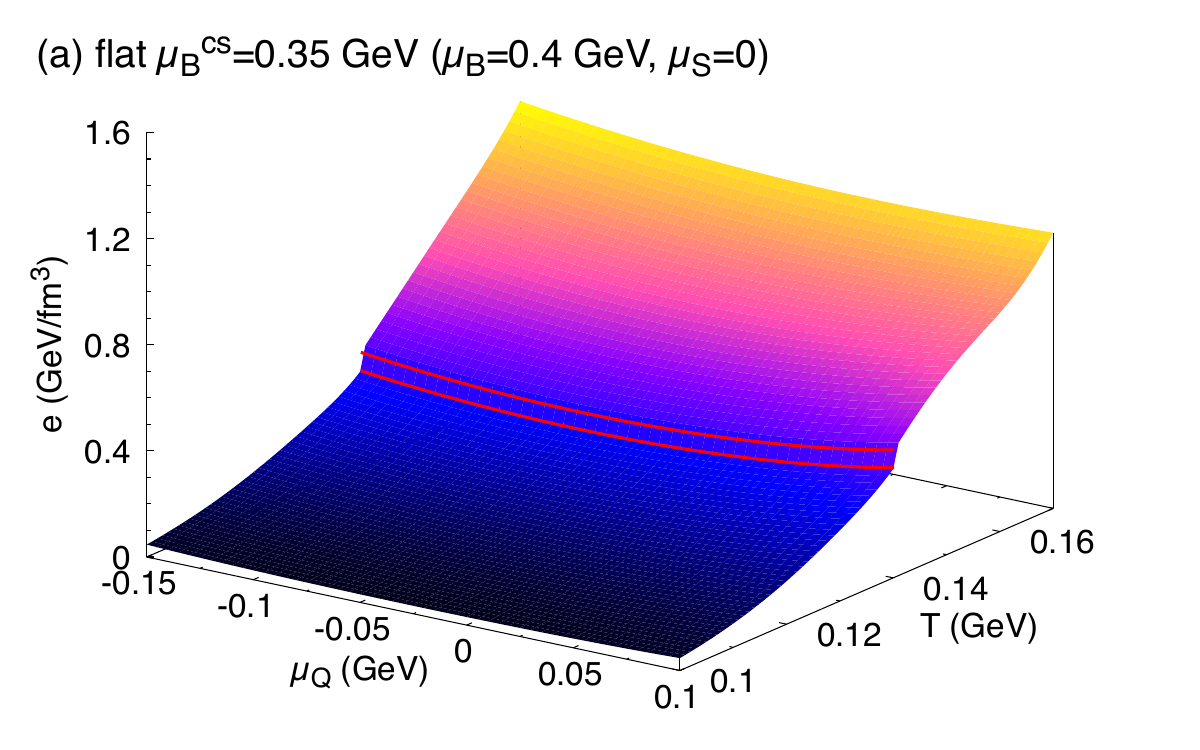}
\includegraphics[width=3.4in]{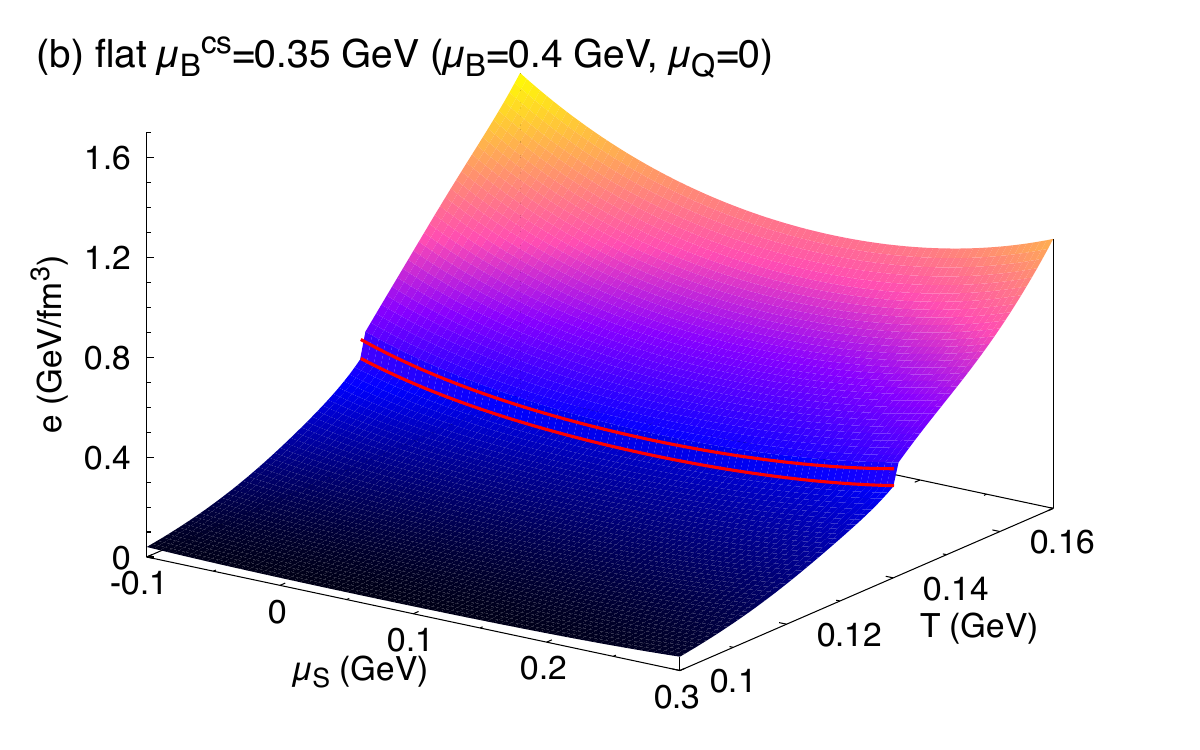}
\caption{The energy density of the flat $T_c$ model at $\mu_B=0.4$ GeV for (a) $\mu_S=0$ and (b) $\mu_Q=0$ with the critical structure at $\mu_{B}^\mathrm{cs} =$ 0.35 GeV. The solid line denotes the first-order phase transition.}
\label{fig:e2}
\end{figure}
%%%%%%%%%%%%%%%%%%%%%%%%%%%%%%%%%%%%%%%%%%%%%%%%%%%%%%%%%%%%%%%

%%%%%%%%%%%%%%%%%%%%%%%%%%%%%%%%%%%%%%%%%%%%%%%%%%%%%%%%%%%%%%%
\begin{figure}[tb]
\includegraphics[width=3.4in]{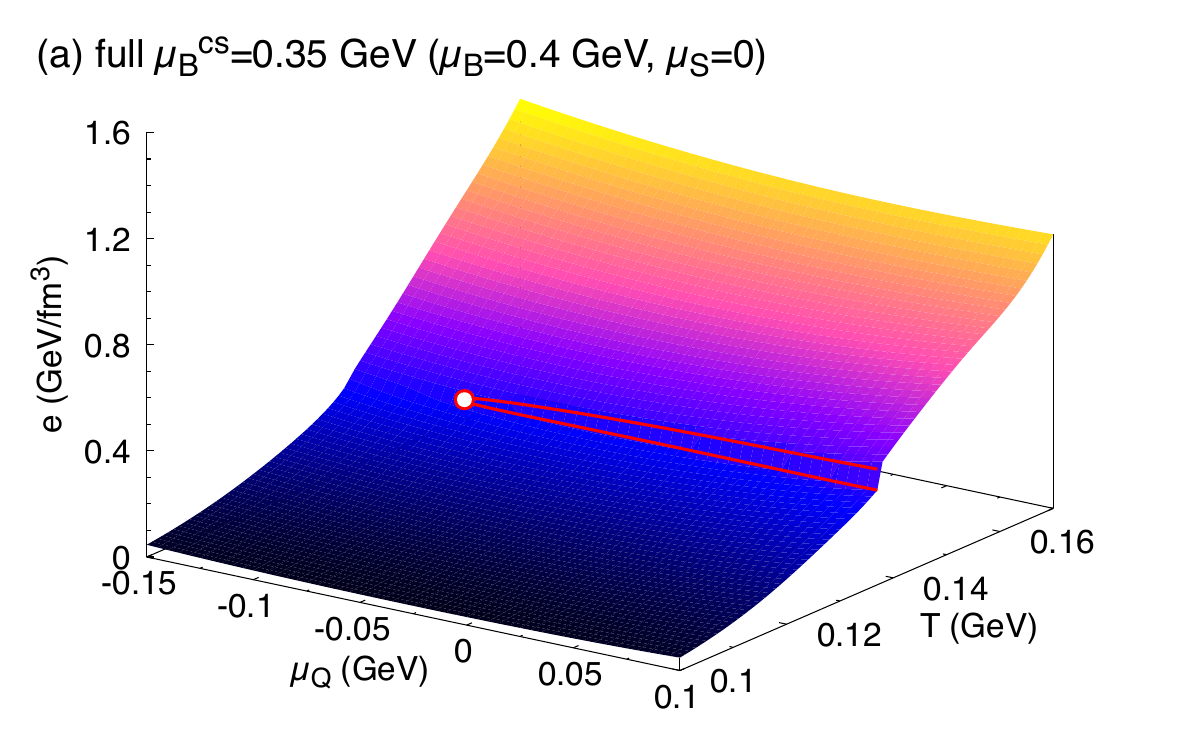}
\includegraphics[width=3.4in]{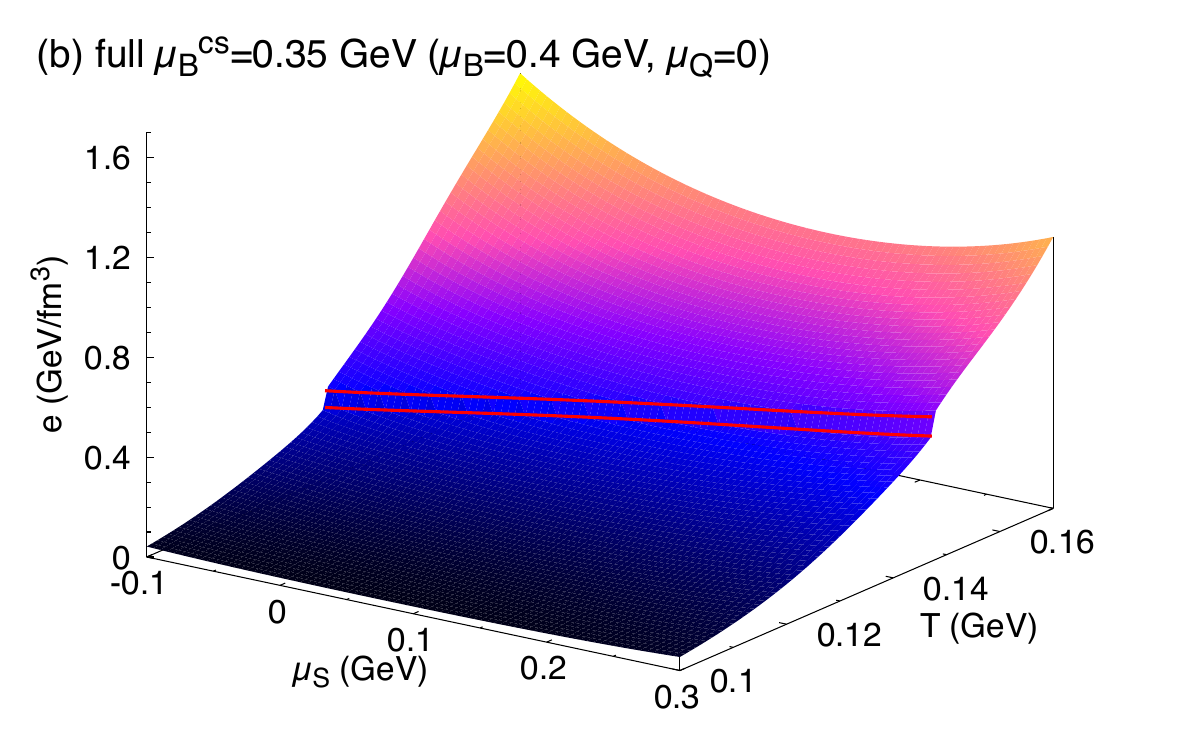}
\caption{The energy density of the full tilted $T_c$ model at $\mu_B=0.4$ GeV for (a) $\mu_S=0$ and (b) $\mu_Q=0$ with the critical structure at $\mu_{B}^\mathrm{cs} =$ 0.35 GeV. The solid line denotes the first-order phase transition.}
\label{fig:e3}
\end{figure}
%%%%%%%%%%%%%%%%%%%%%%%%%%%%%%%%%%%%%%%%%%%%%%%%%%%%%%%%%%%%%%%

Figure~\ref{fig:e2} shows the $\mu_Q$ and $\mu_S$ dependencies of the energy density at $\mu_B = 0.4$ GeV for the flat $T_c$ scenario with $\mu_B^\mathrm{cs} = 0.35$ GeV. Since the location of the critical region does not have $\mu_Q$ or $\mu_S$ dependence, one can find the first-order phase transition at a fixed temperature at this baryon chemical potential. On the other hand, the critical region acquires a richer structure in the full tilted $T_c$ scenario as shown in Fig.~\ref{fig:e3}. Both a crossover and a first-order phase transition appear in the $T$-$\mu_Q$ slice separated by the critical surface at $\mu_B = 0.4$ GeV, which means that $\mu_Q = -0.1$ GeV because $\mu_B+\mu_Q/2=\mu_B^\mathrm{cs}$. The $T$-$\mu_S$ slice shows a tilted first-order transition because of the $\mu_S$ dependence of $T_c$.

The thermodynamic stability requires that the $4\times4$ susceptibility matrix of the pressure
\begin{eqnarray}
\chi=
\begin{pmatrix}
\dfrac{\partial^2P}{\partial T^2} & \dfrac{\partial^2P}{\partial T \partial \mu_Y} \\
\dfrac{\partial^2P}{\partial \mu_X \partial T} & \dfrac{\partial^2P}{\partial \mu_X \partial \mu_Y}
\end{pmatrix},
\end{eqnarray}
is positive semi-definite. Here it is checked in numerical estimations that the condition is satisfied for $\mu_B \leq 0.56$ GeV, except on the first-order phase boundary which is given by the Gibbs construction. Also, the sound velocity should satisfy $0\leq c_s \leq 1$ for causality. This is found to be numerically satisfied along the trajectories at $n_Q = 0.4n_B$ and $n_S = 0$ relevant for nuclear collisions (Sec.~\ref{sec:isentropic}). The results above $\mu_B/T\sim 3$ should be regarded as extrapolations because of the validity limitation in the Taylor expansion method of the lattice QCD simulations in the crossover baseline.

\subsection{Isentropic trajectories}
\label{sec:isentropic}

%%%%%%%%%%%%%%%%%%%%%%%%%%%%%%%%%%%%%%%%%%%%%%%%%%%%%%%%%%%%%%%
\begin{figure}[tb]
\includegraphics[width=3.4in]{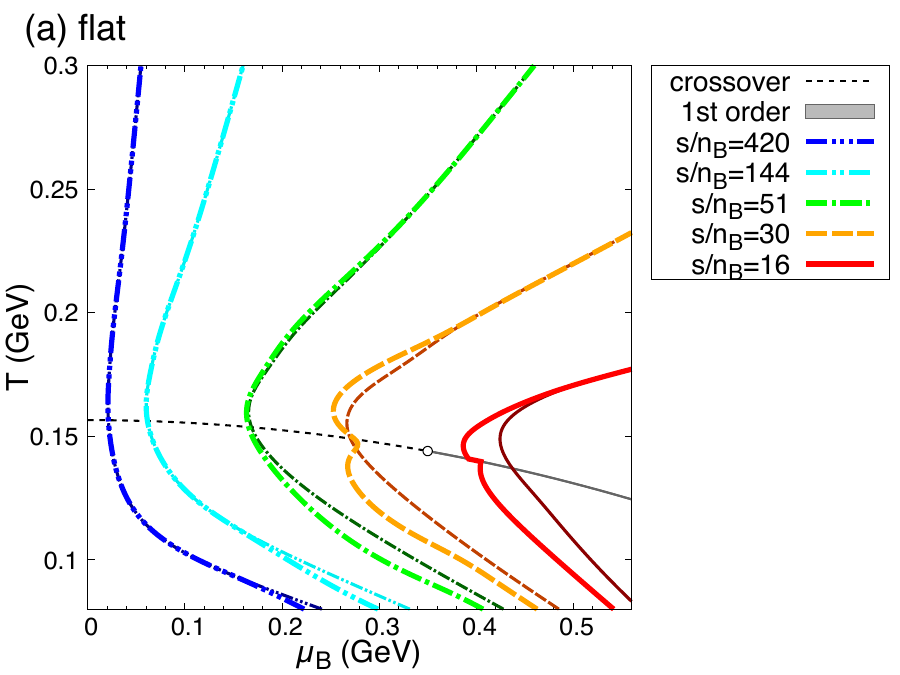}
\includegraphics[width=3.4in]{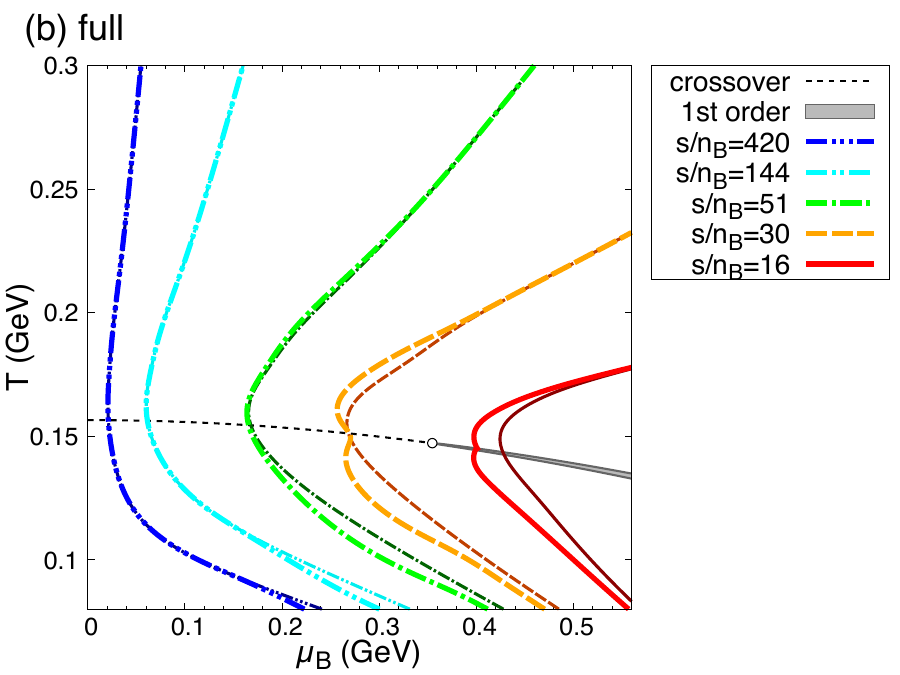}
\caption{The constant $s/n_B$ trajectories projected onto the $T$-$\mu_B$ plane with and without the critical region in the (a) flat and (b) full $T_c$ cases. The thick and thin trajectories correspond to the equations of state with and without the critical region.}
\label{fig:sovern_muB-T}
\end{figure}
%%%%%%%%%%%%%%%%%%%%%%%%%%%%%%%%%%%%%%%%%%%%%%%%%%%%%%%%%%%%%%%

%%%%%%%%%%%%%%%%%%%%%%%%%%%%%%%%%%%%%%%%%%%%%%%%%%%%%%%%%%%%%%%
\begin{figure}[tb]
\includegraphics[width=3.4in]{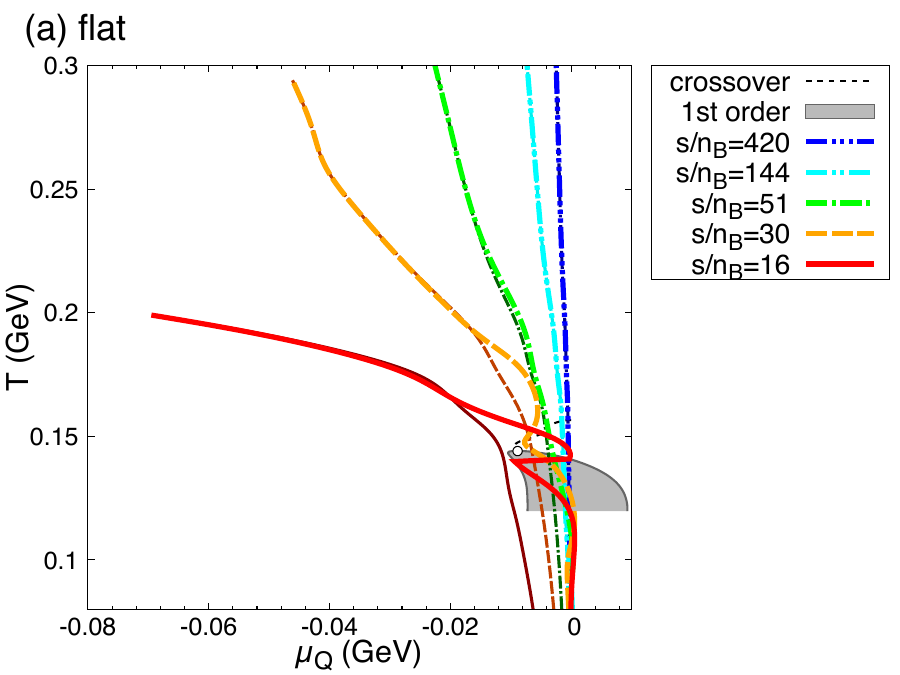}
\includegraphics[width=3.4in]{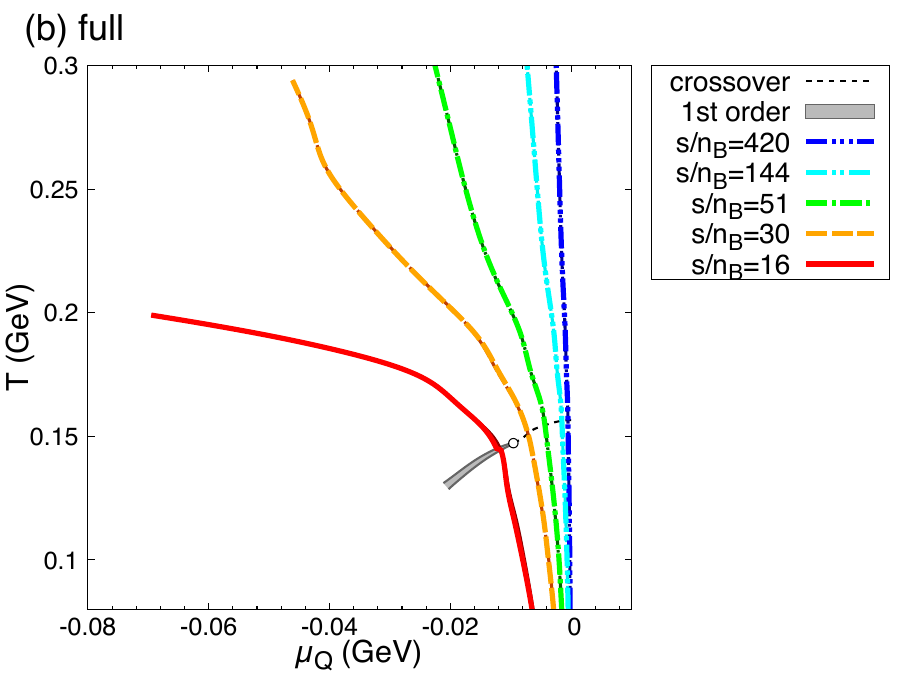}
\caption{The constant $s/n_B$ trajectories projected onto the $T$-$\mu_Q$ plane with and without the critical region in the (a) flat and (b) full $T_c$ cases. The thick and thin trajectories correspond to the equations of state with and without the critical region.}
\label{fig:sovern_muQ-T}
\end{figure}
%%%%%%%%%%%%%%%%%%%%%%%%%%%%%%%%%%%%%%%%%%%%%%%%%%%%%%%%%%%%%%%

%%%%%%%%%%%%%%%%%%%%%%%%%%%%%%%%%%%%%%%%%%%%%%%%%%%%%%%%%%%%%%%
\begin{figure}[tb]
\includegraphics[width=3.4in]{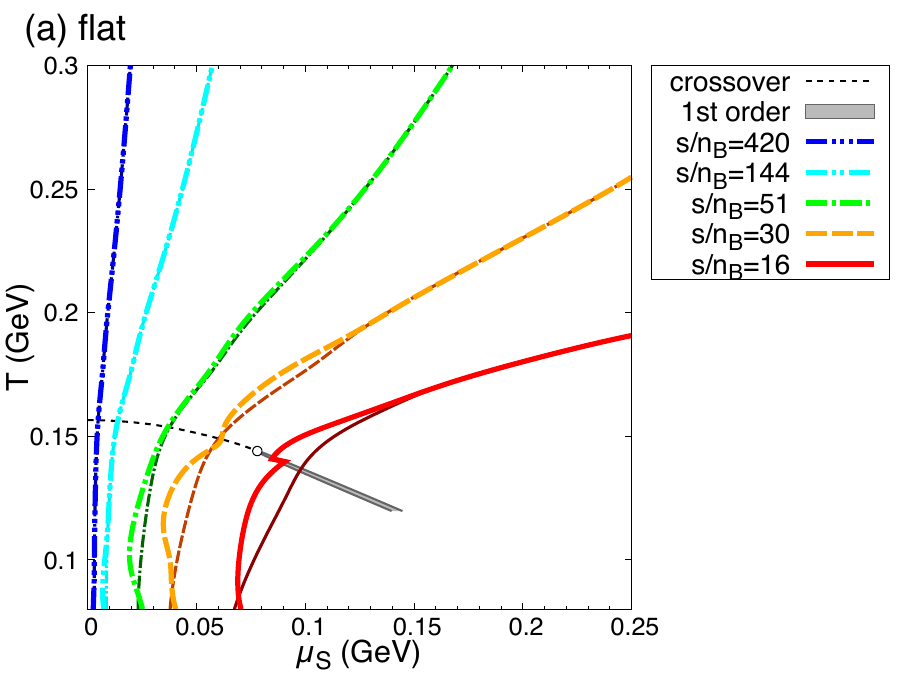}
\includegraphics[width=3.4in]{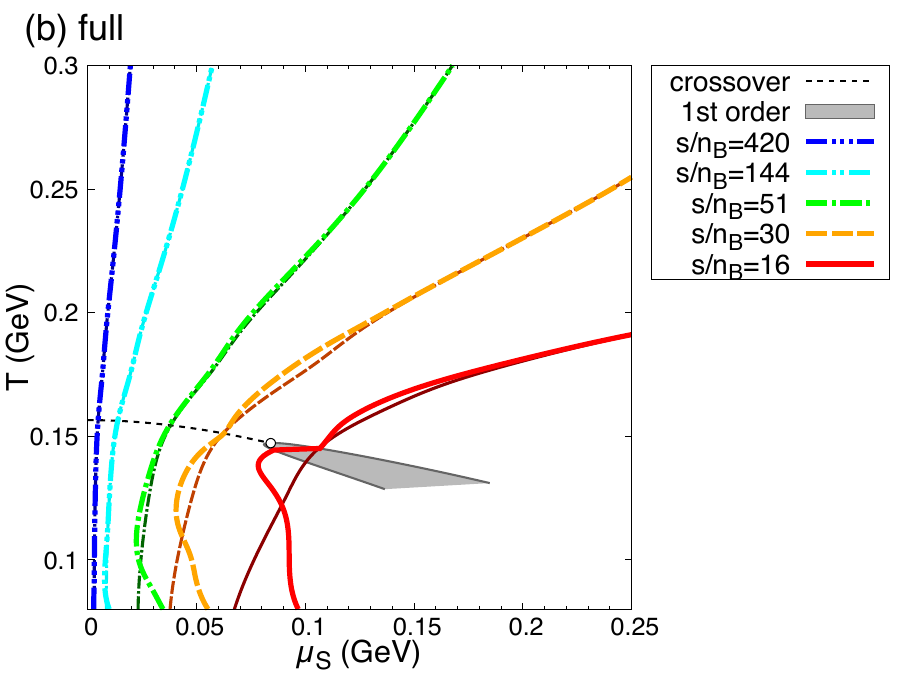}
\caption{The constant $s/n_B$ trajectories projected onto the $T$-$\mu_S$ plane with and without the critical region in the (a) flat and (b) full $T_c$ cases. The thick and thin trajectories correspond to the equations of state with and without the critical region.}
\label{fig:sovern_muS-T}
\end{figure}
%%%%%%%%%%%%%%%%%%%%%%%%%%%%%%%%%%%%%%%%%%%%%%%%%%%%%%%%%%%%%%%

The isentropic trajectories on the $T$-$\mu_B$ plane \cite{Stephanov:1998dy,Nonaka:2004pg,Dore:2022qyz,Pradeep:2024cca} are shown in Fig.~\ref{fig:sovern_muB-T} for $n_Q=0.4n_B$ and $n_S=0$. The results from the critical equation of state with (a) the flat $T_c$ and (b) the full tilted $T_c$ with $\mu_B^\mathrm{cs} = 0.35$~GeV are compared with those from the crossover equation of state \textsc{neos-4d}. The isentropes, $s/n_B=420,144,51$, and $30$ correspond to $\sqrt{s_{NN}}=200, 62.4, 19.6$, and $14.5$~GeV, respectively \cite{Gunther:2016vcp}. In addition, we consider $s/n_B=16$, which corresponds to $\sqrt{s_{NN}}=7.7$~GeV. Since $\mu_Q$ and $\mu_S$ are non-vanishing along the trajectories, we plot the intersection of the crossover and first-order phase transition with the surface of $n_Q=0.4n_B$ and $n_S=0$. The crossover appears as a line, whereas the first-order phase transition can occupy a finite coexistence region bounded by two binodal branches \cite{Hempel:2013tfa}. $\mu_B$ tends to decrease along the trajectories as $T$ decreases in the QGP phase, and becomes large in the hadronic phase because the carriers of the baryon number are switched from light quarks to protons and neutrons, which are much heavier. Comparing the trajectories of the critical and crossover equations of state, one can see that they are visibly distorted and show wiggles in the presence of the critical region. The trajectories of $s/n_B = 16$ cross the first-order phase transition hypersurface in the present parameter settings, exhibiting sharp peaks. 

Figure~\ref{fig:sovern_muQ-T} shows the same isentropic trajectories but on the $T$-$\mu_Q$ plane. The trajectories are visibly affected in the flat $T_c$ case. They exhibit characteristic distortions when passing through the first-order phase transition. They also shift towards larger $\mu_Q$ near the critical region because the flat critical hypersurface increases $n_B$ but hardly $n_Q$ for given temperature and chemical potentials, and $\mu_Q$ has to become larger to keep the $n_Q/n_B$ ratio fixed. On the other hand, the results of the full tilted $T_c$ model are close to those of the crossover model. This can be caused in part by the fact that the full $T_c$ model is constructed to satisfy isospin symmetry and $n_Q/n_B=0.4$ is fairly close to the isospin-symmetric condition. The trajectories on the $T$-$\mu_S$ plane are also affected by the critical surface (Fig.~\ref{fig:sovern_muS-T}). The difference between the flat and full $T_c$ cases is relatively small, but the former case crosses the mixed phase from smaller to larger $\mu_S$ as it cools down, while the latter case from larger to smaller $\mu_S$. Those results demonstrate that the temperature and chemical potentials are affected by the critical region if the fireball draws near to it.

%%%%%%%%%%%%%%%%%%%%%%%%%%%%%%%%%%%%%%%%%%%%%%%%%%%%%%%%%%%%%%%%
\section{Application to nuclear collisions}
\label{sec:application}
\vspace*{-2mm}
%%%%%%%%%%%%%%%%%%%%%%%%%%%%%%%%%%%%%%%%%%%%%%%%%%%%%%%%%%%%%%%%

\subsection{Hydrodynamic model}

We apply the equation of state with critical surfaces to a hydrodynamic model of relativistic nuclear collisions. A (1+1)-dimensional ideal hydrodynamic model is employed for demonstrative purposes. Viscosity and diffusion are neglected to focus on the critical effects via the equation of state and will be studied in future works. We use a parametric initial condition tuned for 0-5\% Au+Au collisions at $\sqrt{s_{NN}}=7.7$ GeV following Ref.~\cite{Monnai:2026fkp}:
\begin{eqnarray}
e(\eta_s) &=& e_0 \exp(-a_1 \eta_s^2 - a_2 \eta_s^4), \\
n_B(\eta_s) &=& n_{B,0}^{\mathrm{F}}(\eta_s) + n_{B,0}^{\mathrm{B}}(\eta_s),\\
n_Q(\eta_s) &=& c_0 n_{B}(\eta_s),\\
n_S(\eta_s) &=& 0,
\end{eqnarray}
and
\begin{align}
&n_{B,0}^{\mathrm{F/B}}(\eta_s)  \nonumber \\
&=\begin{cases}
n_0 \exp[-b_1 (\eta_s \mp \eta_0)^2 - b_2 (\eta_s \mp \eta_0)^4] &   (|\eta_s| > \eta_0), \\
\displaystyle n_0 \bigg\{(1-b_4) \exp[-b_3 (\eta_s \mp \eta_0)^2] + \frac{b_4}{2} \bigg\}&  (|\eta_s| \leq \eta_0),
\end{cases}\nonumber \\
\end{align}
where the upper (-) and lower (+) signs correspond to the forward ($\mathrm{F}$) and backward ($\mathrm{B}$) parts. $a_1=0.8, a_2=0.04, \eta_0=0.5, b_1=1.0, b_2=3.5$, and $b_3=1.2$. We use $b_4=0.9631$ to obtain continuous initial conditions. The hydrodynamization proper time is set to $\tau_0=3.6$ fm/$c$ (as we are studying $\sqrt{s_{NN}}=$ 7.7 GeV collisions whose overlap time is of that order \cite{Karpenko:2015xea,Shen:2017bsr}). $c_0 = 0.4$ is used to reflect the ratio of protons to nucleons in the Au nucleus. 
$e_0$ is constrained from the multiplicity of the corresponding system and the scaled rapidity distributions of similar systems \cite{STAR:2017sal,NA49:2006gaj,NA49:2007stj}. $n_0$ is determined so that the total net baryon number and the average number of participants from the Monte-Carlo Glauber model match. The effective transverse area of the system is set to $S=200$ fm$^2$ to partially compensate for the lack of radial expansion. 

The equation of state is tabulated in the same format as in the four-dimensional crossover equation of state \textsc{neos-4d} using the variables 
\begin{eqnarray}
    \tilde{T}(e,n_B,n_Q,n_S) &=& \bigg(\frac{12}{19\pi^2} e \bigg)^{1/4} , \\ 
    \tilde{\mu}_B(e,n_B,n_Q,n_S) &=& \frac{5 n_B-n_Q+2n_S}{\tilde{T}^2}, \\
    \tilde{\mu}_Q(e,n_B,n_Q,n_S) &=& \frac{- n_B+2n_Q-n_S}{\tilde{T}^2}, \\
    \tilde{\mu}_S(e,n_B,n_Q,n_S) &=& \frac{2 n_B - n_Q + 2n_S}{\tilde{T}^2},
\end{eqnarray}
defined in Ref.~\cite{Monnai:2024pvy} for efficient numerical simulations. When the thermodynamic variables fall on the first-order phase transition surface, the fraction of the hadronic component $x$ is determined by the lever rules 
\begin{eqnarray}
e &=& xe^-+(1-x)e^+, \label{eq:tie_e} \\
n_B &=& xn_B^-+(1-x)n_B^+, \label{eq:tie_nb}\\
n_Q &=& xn_Q^-+(1-x)n_Q^+, \label{eq:tie_nq}\\
n_S &=& xn_S^-+(1-x)n_S^+. \label{eq:tie_ns}
\end{eqnarray}
The superscripts $-,+$ denote the hadronic and the QGP ends of the connecting line at the same $T$, $\mu_B$, $\mu_Q$, and $\mu_S$, respectively. The five equations, Eqs.~(\ref{eq:tie_e})-(\ref{eq:tie_ns}) and $T=T_c(\mu_B,\mu_Q,\mu_S)$ from Eq.~(\ref{eq:tc}), uniquely determine the five unknown variables $x$, $T$, $\mu_B$, $\mu_Q$, and $\mu_S$ in the mixed phase for $0<x<1$ when the pressure is convex in the temperature and chemical potentials. This is a Gibbs construction of a non-congruent first-order transition. We use $\mu_B^\mathrm{cs} = 0.35$ GeV so that most fluid elements within the particlization hypersurface cross the first-order phase transition to demonstrate the qualitative influence of the critical region. 

We consider a Cooper-Frye particlization \cite{Cooper:1974mv} at $e = 0.25$ GeV/fm$^3$. We use the hadron resonance gas equation of state to convert the obtained energy and net charge densities into the temperature and chemical potentials used in the phase space distributions to ensure that those densities are reproduced at particlization. Strong and weak decays of hadron resonances are taken into account using the routine from Ref.~\cite{Sollfrank:1990qz} extended to include the rapidity dependence.

\subsection{Spacetime evolution}
\label{sec:evolution}

%%%%%%%%%%%%%%%%%%%%%%%%%%%%%%%%%%%%%%%%%%%%%%%%%%%%%%%%%%%%%%%
\begin{figure*}[tb]
\includegraphics[width=7.0in]{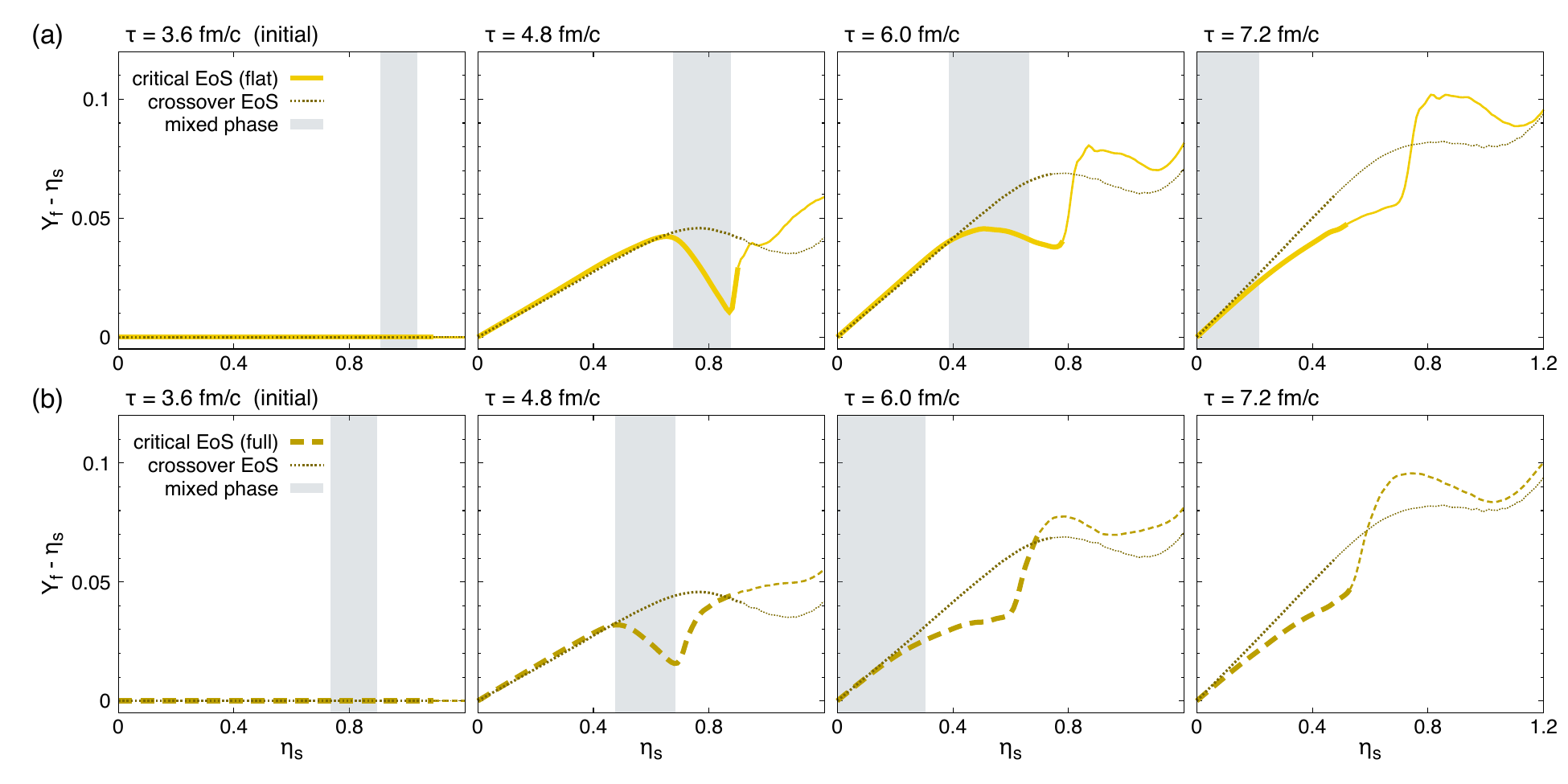}
\includegraphics[width=7.0in]{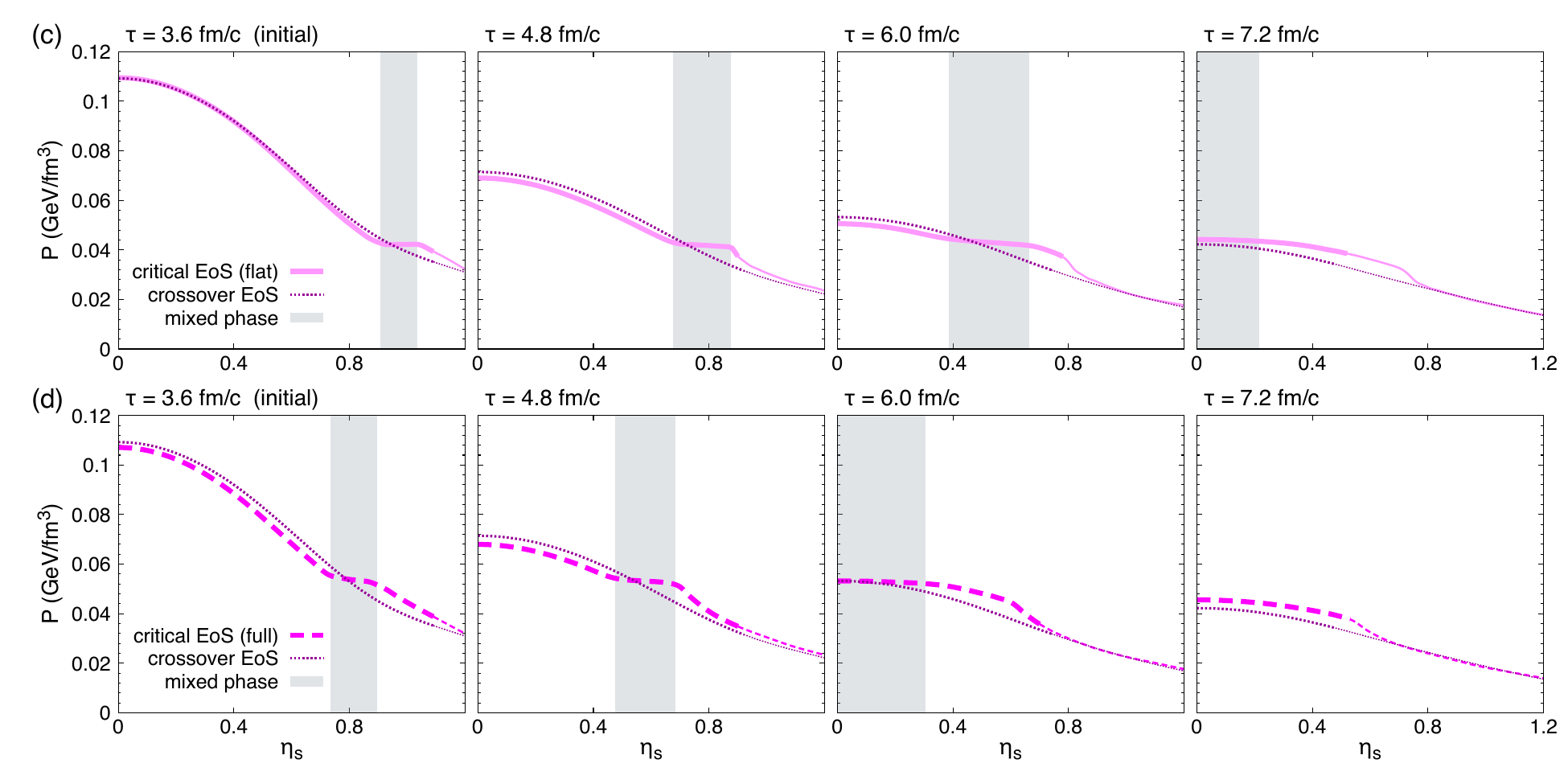}
\caption{The time evolution for the flow rapidity minus spacetime rapidity with the critical equation of state with (a) the flat $T_c$ (solid line) and (b) the full $T_c$ (dashed line) compared to that with the crossover one (dotted line). The thick and thin lines denote the regions above and below the particlization energy density, respectively. (c),(d): The same for the pressure.}
\label{fig:flow}
\end{figure*}
%%%%%%%%%%%%%%%%%%%%%%%%%%%%%%%%%%%%%%%%%%%%%%%%%%%%%%%%%%%%%%%

We first investigate the effect of the critical region on the hydrodynamic flow and the pressure as a function of time. Figure~\ref{fig:flow} (a) and (b) show the deviation of the flow rapidity $Y_f$, defined by $u^\mu=(\cosh Y_f,0,0,\sinh Y_f)$, from the Bjorken flow with the critical and the crossover equations of state at different proper times. The flow becomes larger during the time evolution because of the pressure gradients towards forward rapidity. One can see that the flow development is suppressed in the mixed phase \cite{Hung:1994eq} for the case with a critical equation of state. This is caused by the plateau in the pressure where the temperature and chemical potentials stay mostly the same while the energy density changes as shown in Fig.~\ref{fig:flow} (c) and (d). The steeper gradients in the pressure below the mixed phase lead to the rapid increase of the flow in the forward rapidity region, which can be sensitive to the size of the critical region. The pressure in the QGP phase is found to be slightly reduced in the presence of the critical regions. On the other hand, numerical simulations suggest that the effects on the energy and net charge densities are not large. Comparing the results from the flat and the full $T_c$ hypersurfaces, the former hits the mixed phase at more forward spacetime rapidity than the latter, leaving a slightly larger imprint on the flow.  

\subsection{Rapidity distributions}

%%%%%%%%%%%%%%%%%%%%%%%%%%%%%%%%%%%%%%%%%%%%%%%%%%%%%%%%%%%%%%%
\begin{figure*}[tb]
\includegraphics[width=3.4in]{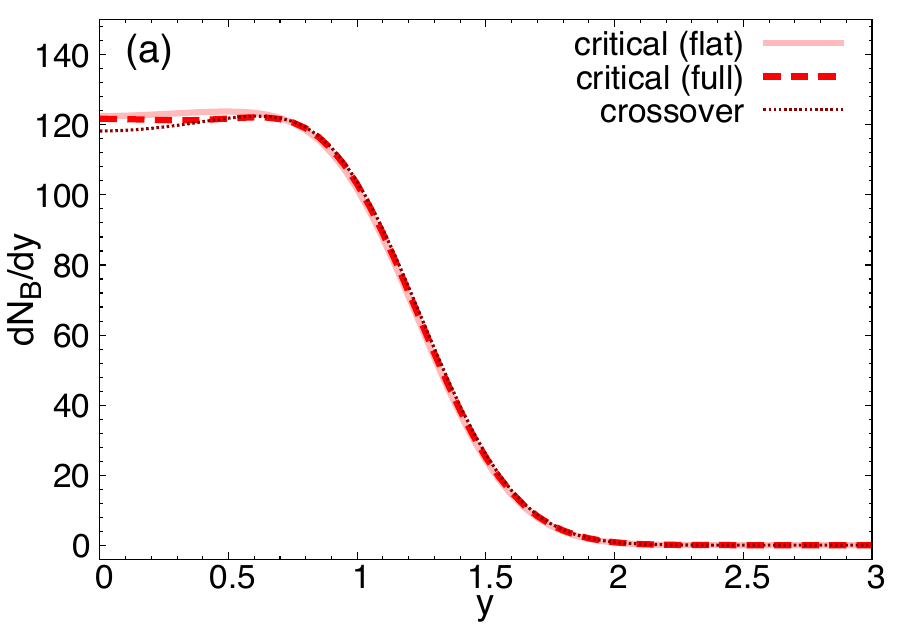}
\includegraphics[width=3.4in]{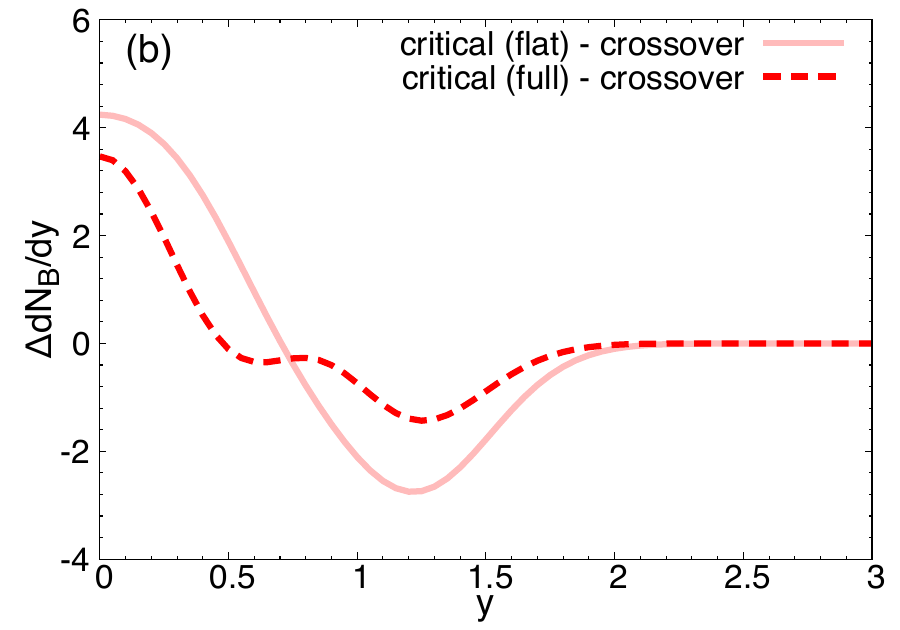}
\includegraphics[width=3.4in]{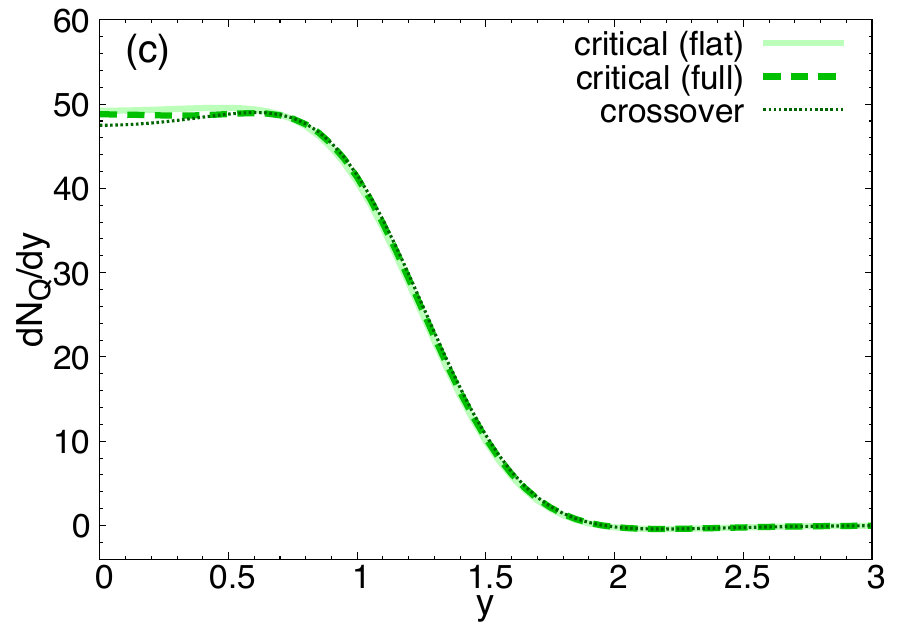}
\includegraphics[width=3.4in]{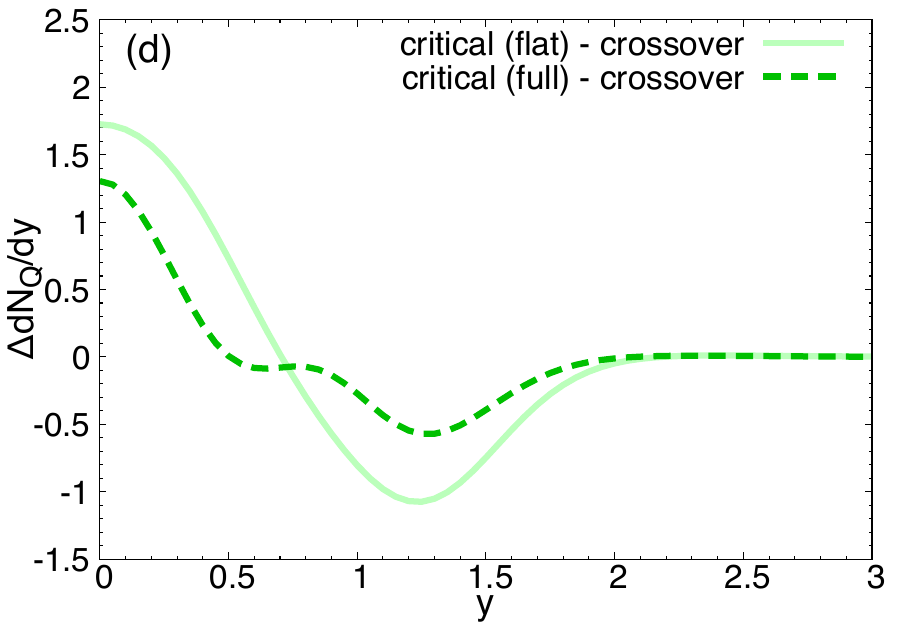}
\includegraphics[width=3.4in]{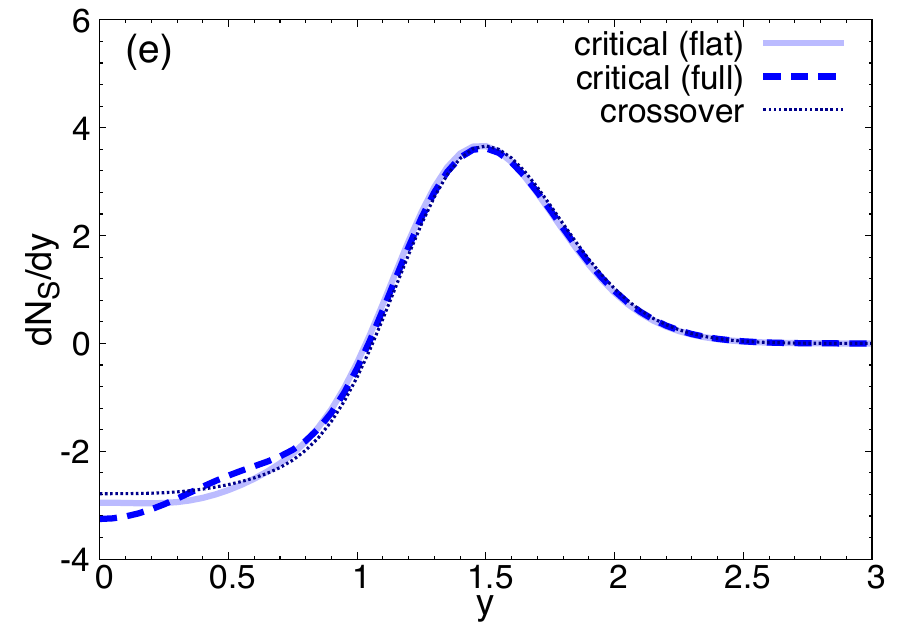}
\includegraphics[width=3.4in]{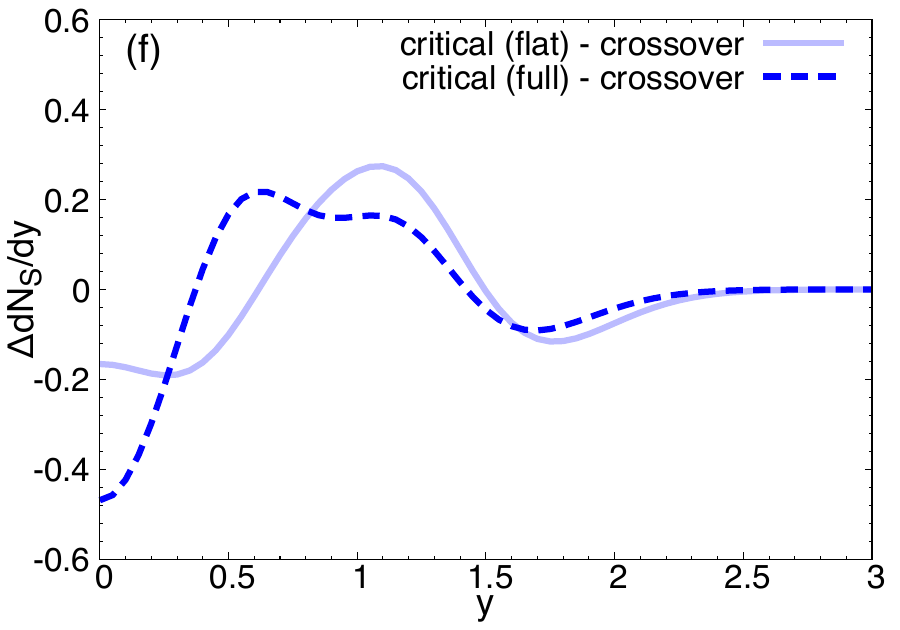}
\caption{The rapidity distributions of (a) net baryon, (c) electric charge, and (e) strangeness before hadronic decay with the crossover equation of state (thin-dotted line) and the critical equation of state with flat (thick solid line) and full (thick dashed line) $T_c$ for $\mu_{B}^\mathrm{cs} =$ 0.35 GeV. The differences between the critical and crossover equations of state are shown for (b) net baryon, (d) electric charge, and (f) strangeness.}
\label{fig:dndy_thermal}
\end{figure*}
%%%%%%%%%%%%%%%%%%%%%%%%%%%%%%%%%%%%%%%%%%%%%%%%%%%%%%%%%%%%%%%

%%%%%%%%%%%%%%%%%%%%%%%%%%%%%%%%%%%%%%%%%%%%%%%%%%%%%%%%%%%%%%%
\begin{figure*}[tb]
\includegraphics[width=3.4in]{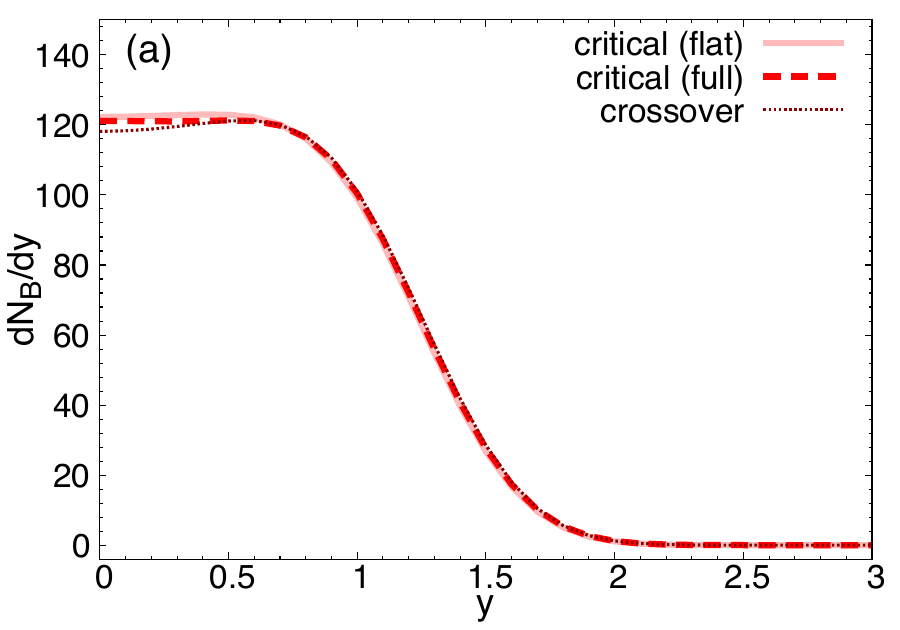}
\includegraphics[width=3.4in]{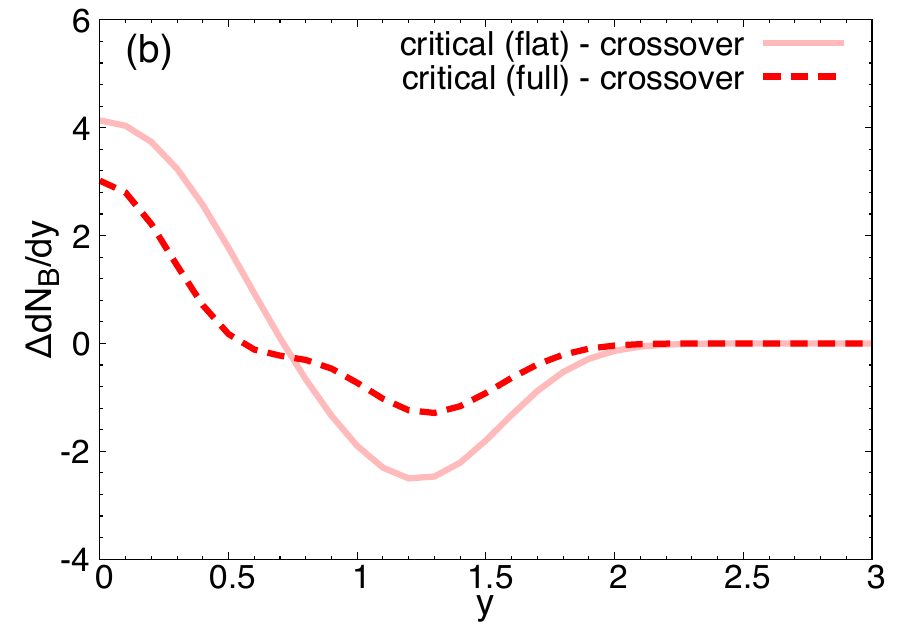}
\includegraphics[width=3.4in]{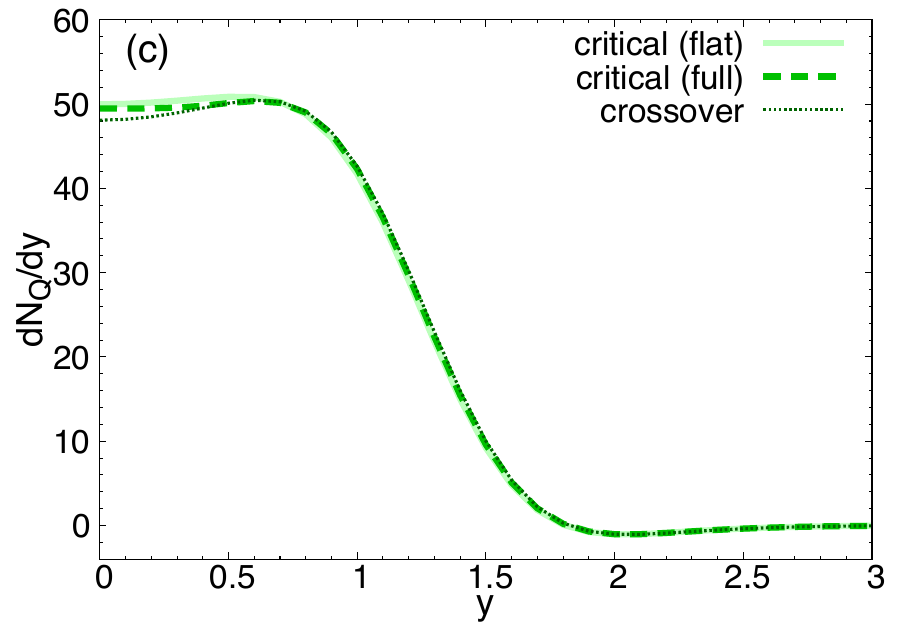}
\includegraphics[width=3.4in]{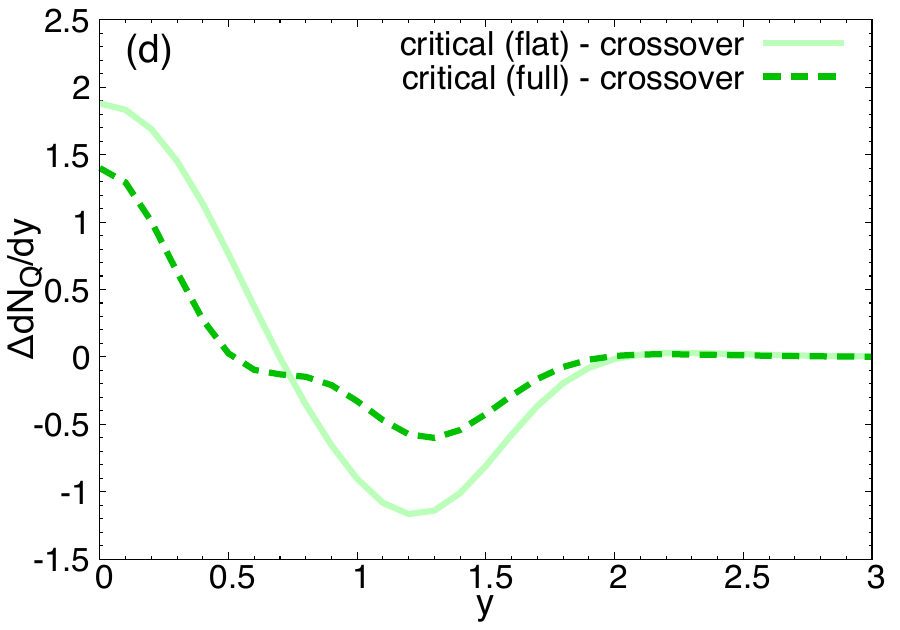}
\includegraphics[width=3.4in]{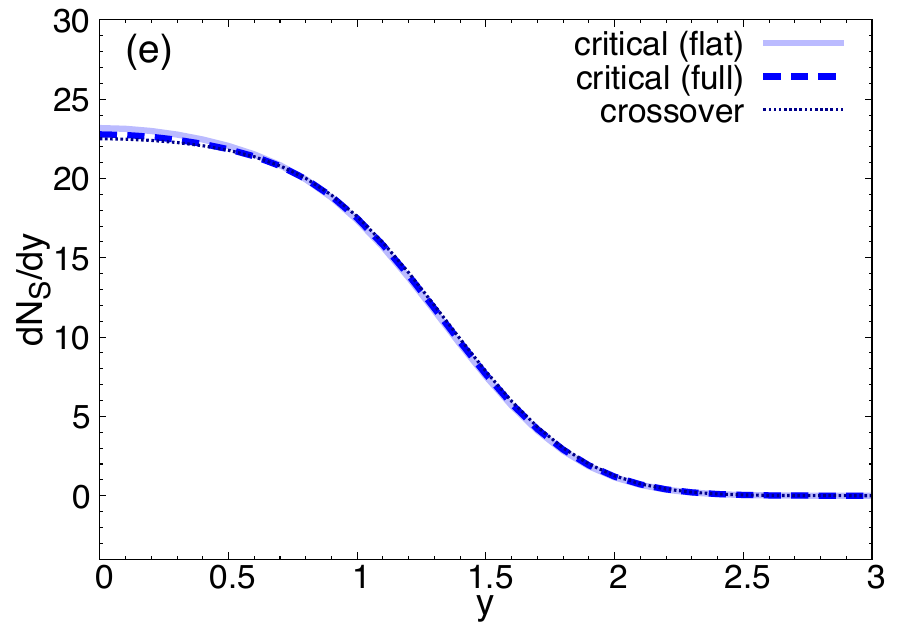}
\includegraphics[width=3.4in]{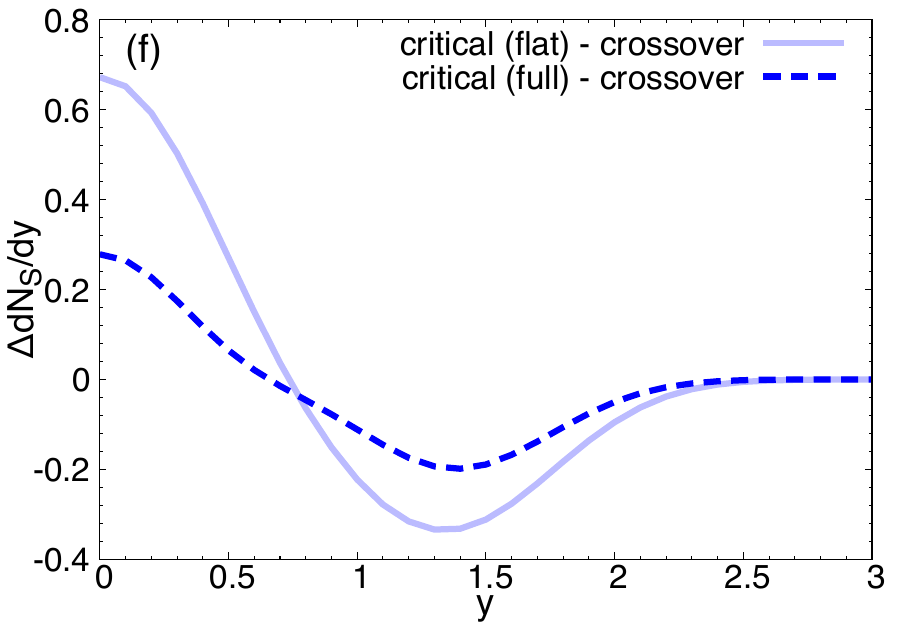}
\caption{The rapidity distributions of (a) net baryon, (c) electric charge, and (e) strangeness after hadronic decay with the crossover equation of state (thin-dotted line) and the critical equation of state with flat (thick solid line) and full (thick dashed line) $T_c$ for $\mu_{B}^\mathrm{cs} =$ 0.35 GeV. The differences between the critical and crossover equations of state are shown for (b) net baryon, (d) electric charge, and (f) strangeness.}
\label{fig:dndy_final}
\end{figure*}
%%%%%%%%%%%%%%%%%%%%%%%%%%%%%%%%%%%%%%%%%%%%%%%%%%%%%%%%%%%%%%%

The rapidity distributions of net baryon, electric charge, and strangeness at particlization from all the resonances with the mass below 2 GeV are shown in Fig.~\ref{fig:dndy_thermal}. The results of the critical equation of state with the flat and full $T_c$ and $\mu_B^\mathrm{cs}=0.35$~GeV are compared with those with the crossover equation of state. One can see that the effects of the critical surface and the first-order phase transition are at the percent level for the current parameter settings. The net baryon \cite{Ivanov:2012bh} and electric charge distributions are enhanced at midrapidity in the presence of the critical surface and the first-order phase transition because the longitudinal expansion is suppressed as discussed in Sec.~\ref{sec:evolution}. The full $T_c$ scenario results in a smaller critical effect than the flat $T_c$ scenario possibly because of the shorter contact with the mixed phase. The differential strangeness distribution is generally non-vanishing in momentum space because of the difference in the thermal smearing of different particle species. The global strangeness after rapidity integration is zero. 

Figure~\ref{fig:dndy_final} shows the same rapidity distributions after hadronic decays.
The net baryon and electric charge distributions are mostly unaffected by decay processes but the net strangeness distribution is found to be modified and to behave similarly to $dN_B/dy$ and $dN_Q/dy$. The large effects on $dN_S/dy$ come from the fact that the total strangeness is not conserved owing to weak decays. Quantitatively, the results indicate that the critical surface has only limited effects on rapidity distributions with the current parameter settings. On the other hand, the fact that the flat and full $T_c$ hypersurfaces lead to different corrections implies that the $\mu_Q$ and $\mu_S$ dependencies of the critical surface and the first-order phase transition can be instrumental when studying critical effects in nuclear collisions. 

It should be stressed that the numerical results are subject to the choice of non-universal parameters including the location and size of the critical region. The magnitude of the critical effects can also be sensitive to the particlization energy density unless criticality is consistently implemented in the hadronic transport models. 

%%%%%%%%%%%%%%%%%%%%%%%%%%%%%%%%%%%%%%%%%%%%%%%%%%%%%%%%%%%%%%%%
\section{Summary and outlook}
\label{sec:summary}
\vspace*{-2mm}
%%%%%%%%%%%%%%%%%%%%%%%%%%%%%%%%%%%%%%%%%%%%%%%%%%%%%%%%%%%%%%%%

We have constructed a QCD equation of state at finite chemical potentials with a critical region. Multiple conserved charges -- net baryon, electric charge, and strangeness -- are taken into account. The crossover baseline \textsc{neos-4d} is constructed from the Taylor expansion method of lattice QCD simulations and the hadron resonance gas model. The critical region is introduced by mapping that of the three-dimensional Ising model, which is expected to have the same critical exponents as QCD, onto the phase diagram. The critical point is extended to a critical surface, and the first-order phase transition line to a hypersurface. We have considered two different parametrizations of the quark-hadron transition temperature: (i) the $\mu_B$-dependent flat $T_c$, and (ii) the full $\mu_B$-$\mu_Q$-$\mu_S$-dependent $T_c$ based on lattice QCD calculations. The isospin symmetry is imposed in the latter case. The location of the critical surface on the $T_c$ hypersurface at $\mu_Q=\mu_S=0$ is treated as a parameter. The critical region is regulated by a window function. It should be noted that quantitative features are not uniquely determined and are dependent on the non-universal parameters in the current approach. The parameters are chosen so that thermodynamic consistency conditions are satisfied in the region of relevance to relativistic nuclear collisions. 

The four-dimensional critical equation of state is calculated numerically. The pressure has a kink while the energy and entropy densities have jumps at the first-order phase transition. It follows from the Clausius-Clapeyron equation that whether the net charge densities have a jump or not depends on the choice of $T_c$. The constant $s/n_B$ trajectories in the $T$-$\mu_B$-$\mu_Q$-$\mu_S$ space are also modified in the presence of the critical region. The choice of the location and the shape of the critical surface and first-order phase transition visibly affects the numerical results.

We have applied the obtained equation of state to a relativistic hydrodynamic model of nuclear collisions. We prepared a pre-calculated table of the critical equation of state in the same format as the one for \textsc{neos-4d} using the parton gas-like temperatures and chemical potentials $\tilde{T}, \tilde{\mu}_B, \tilde{\mu}_Q, \tilde{\mu}_S$ for numerical efficiency. For demonstrative purposes, we used a (1+1)-dimensional inviscid hydrodynamic model for Au+Au collisions at $\sqrt{s_{NN}}=7.7$ GeV. The location of the critical surface is chosen so that most fluid elements cross the first-order phase transition to elucidate the qualitative responses of the observables to the criticality. Estimation of the rapidity distributions of the net charges with and without the critical region indicates that the charges are condensed at midrapidity owing to the suppression of longitudinal flow, which is caused by the reduced pressure gradient in the first-order phase transition. On the other hand, the effect is at the percent level and might not be large enough for direct experimental measurements. Comparing the results before and after hadronic decay, the net baryon and electric charge distributions are not much affected, but the net strangeness distributions are modified significantly because this charge is not conserved in the included weak decays. 

Future prospects include extending the model to three dimensions to perform full quantitative analyses. The effects on the analysis of neutron skins and baryon junctions could also be interesting \cite{Pihan:2024lxw,Pihan:2025pep}. Another important direction would be the inclusion of dissipative processes. The critical modifications of bulk viscosity have been known to leave a sizable imprint on the rapidity distributions \cite{Monnai:2016kud}. Since the net charge distributions are sensitive to the interplay of baryon, electric charge, and strangeness diffusion \cite{Monnai:2026fkp}, introducing the critical effects on the corresponding transport coefficients \cite{Du:2021zqz} would be a natural next step. Finally, it would be pivotal to look for the observables sensitive to the critical region and to systematically change the location and shape of the critical surfaces to compare the theoretical calculations and experimental data to extract information on the four-dimensional QCD phase structure. 
Non-fluctuating signatures of the critical point based on the modification of isentropic trajectories have been proposed in Refs.~\cite{Pradeep:2024cca,Pradeep:2026xsu}. One may extend the framework to a fluctuating hydrodynamic model to study critical fluctuations quantitatively.

\begin{acknowledgments}
This work is supported by JSPS KAKENHI Grant Number JP24K07030 (A.M.), by the U.S. Department of Energy, Office of Science, Office of Nuclear Physics, under DOE Contract No.~DE-SC0012704 and within the framework of the Saturated Glue (SURGE) Topical Theory Collaboration (B.P.S.), Award No.~DE-SC0021969 (C.S.) and No.~DE-SC0026065 (G.P.). C.S. acknowledges a DOE Office of Science Early Career Award. 
\end{acknowledgments}

\bibliography{critical}

\begin{thebibliography}{82}%
\makeatletter
\providecommand \@ifxundefined [1]{%
 \@ifx{#1\undefined}
}%
\providecommand \@ifnum [1]{%
 \ifnum #1\expandafter \@firstoftwo
 \else \expandafter \@secondoftwo
 \fi
}%
\providecommand \@ifx [1]{%
 \ifx #1\expandafter \@firstoftwo
 \else \expandafter \@secondoftwo
 \fi
}%
\providecommand \natexlab [1]{#1}%
\providecommand \enquote  [1]{``#1''}%
\providecommand \bibnamefont  [1]{#1}%
\providecommand \bibfnamefont [1]{#1}%
\providecommand \citenamefont [1]{#1}%
\providecommand \href@noop [0]{\@secondoftwo}%
\providecommand \href [0]{\begingroup \@sanitize@url \@href}%
\providecommand \@href[1]{\@@startlink{#1}\@@href}%
\providecommand \@@href[1]{\endgroup#1\@@endlink}%
\providecommand \@sanitize@url [0]{\catcode `\\12\catcode `\$12\catcode
  `\&12\catcode `\#12\catcode `\^12\catcode `\_12\catcode `\%12\relax}%
\providecommand \@@startlink[1]{}%
\providecommand \@@endlink[0]{}%
\providecommand \url  [0]{\begingroup\@sanitize@url \@url }%
\providecommand \@url [1]{\endgroup\@href {#1}{\urlprefix }}%
\providecommand \urlprefix  [0]{URL }%
\providecommand \Eprint [0]{\href }%
\providecommand \doibase [0]{https://doi.org/}%
\providecommand \selectlanguage [0]{\@gobble}%
\providecommand \bibinfo  [0]{\@secondoftwo}%
\providecommand \bibfield  [0]{\@secondoftwo}%
\providecommand \translation [1]{[#1]}%
\providecommand \BibitemOpen [0]{}%
\providecommand \bibitemStop [0]{}%
\providecommand \bibitemNoStop [0]{.\EOS\space}%
\providecommand \EOS [0]{\spacefactor3000\relax}%
\providecommand \BibitemShut  [1]{\csname bibitem#1\endcsname}%
\let\auto@bib@innerbib\@empty
%</preamble>
\bibitem [{\citenamefont {Adcox}\ \emph {et~al.}(2005)\citenamefont {Adcox}
  \emph {et~al.}}]{Adcox:2004mh}%
  \BibitemOpen
  \bibfield  {author} {\bibinfo {author} {\bibfnamefont {K.}~\bibnamefont
  {Adcox}} \emph {et~al.} (\bibinfo {collaboration} {PHENIX}),\ }\bibfield
  {title} {\bibinfo {title} {{Formation of dense partonic matter in
  relativistic nucleus-nucleus collisions at RHIC: Experimental evaluation by
  the PHENIX collaboration}},\ }\href
  {https://doi.org/10.1016/j.nuclphysa.2005.03.086} {\bibfield  {journal}
  {\bibinfo  {journal} {Nucl. Phys. A}\ }\textbf {\bibinfo {volume} {757}},\
  \bibinfo {pages} {184} (\bibinfo {year} {2005})},\ \Eprint
  {https://arxiv.org/abs/nucl-ex/0410003} {arXiv:nucl-ex/0410003} \BibitemShut
  {NoStop}%
\bibitem [{\citenamefont {Adams}\ \emph {et~al.}(2005)\citenamefont {Adams}
  \emph {et~al.}}]{Adams:2005dq}%
  \BibitemOpen
  \bibfield  {author} {\bibinfo {author} {\bibfnamefont {J.}~\bibnamefont
  {Adams}} \emph {et~al.} (\bibinfo {collaboration} {STAR}),\ }\bibfield
  {title} {\bibinfo {title} {{Experimental and theoretical challenges in the
  search for the quark gluon plasma: The STAR Collaboration's critical
  assessment of the evidence from RHIC collisions}},\ }\href
  {https://doi.org/10.1016/j.nuclphysa.2005.03.085} {\bibfield  {journal}
  {\bibinfo  {journal} {Nucl. Phys. A}\ }\textbf {\bibinfo {volume} {757}},\
  \bibinfo {pages} {102} (\bibinfo {year} {2005})},\ \Eprint
  {https://arxiv.org/abs/nucl-ex/0501009} {arXiv:nucl-ex/0501009} \BibitemShut
  {NoStop}%
\bibitem [{\citenamefont {Back}\ \emph {et~al.}(2005)\citenamefont {Back} \emph
  {et~al.}}]{Back:2004je}%
  \BibitemOpen
  \bibfield  {author} {\bibinfo {author} {\bibfnamefont {B.}~\bibnamefont
  {Back}} \emph {et~al.} (\bibinfo {collaboration} {PHOBOS}),\ }\bibfield
  {title} {\bibinfo {title} {{The PHOBOS perspective on discoveries at RHIC}},\
  }\href {https://doi.org/10.1016/j.nuclphysa.2005.03.084} {\bibfield
  {journal} {\bibinfo  {journal} {Nucl. Phys. A}\ }\textbf {\bibinfo {volume}
  {757}},\ \bibinfo {pages} {28} (\bibinfo {year} {2005})},\ \Eprint
  {https://arxiv.org/abs/nucl-ex/0410022} {arXiv:nucl-ex/0410022} \BibitemShut
  {NoStop}%
\bibitem [{\citenamefont {Arsene}\ \emph {et~al.}(2005)\citenamefont {Arsene}
  \emph {et~al.}}]{Arsene:2004fa}%
  \BibitemOpen
  \bibfield  {author} {\bibinfo {author} {\bibfnamefont {I.}~\bibnamefont
  {Arsene}} \emph {et~al.} (\bibinfo {collaboration} {BRAHMS}),\ }\bibfield
  {title} {\bibinfo {title} {{Quark gluon plasma and color glass condensate at
  RHIC? The Perspective from the BRAHMS experiment}},\ }\href
  {https://doi.org/10.1016/j.nuclphysa.2005.02.130} {\bibfield  {journal}
  {\bibinfo  {journal} {Nucl. Phys. A}\ }\textbf {\bibinfo {volume} {757}},\
  \bibinfo {pages} {1} (\bibinfo {year} {2005})},\ \Eprint
  {https://arxiv.org/abs/nucl-ex/0410020} {arXiv:nucl-ex/0410020} \BibitemShut
  {NoStop}%
\bibitem [{\citenamefont {Harris}\ and\ \citenamefont
  {M{\"u}ller}(2024)}]{Harris:2023tti}%
  \BibitemOpen
  \bibfield  {author} {\bibinfo {author} {\bibfnamefont {J.~W.}\ \bibnamefont
  {Harris}}\ and\ \bibinfo {author} {\bibfnamefont {B.}~\bibnamefont
  {M{\"u}ller}},\ }\bibfield  {title} {\bibinfo {title} {{''QGP Signatures''
  Revisited}},\ }\href {https://doi.org/10.1140/epjc/s10052-024-12533-y}
  {\bibfield  {journal} {\bibinfo  {journal} {Eur. Phys. J. C}\ }\textbf
  {\bibinfo {volume} {84}},\ \bibinfo {pages} {247} (\bibinfo {year} {2024})},\
  \Eprint {https://arxiv.org/abs/2308.05743} {arXiv:2308.05743 [hep-ph]}
  \BibitemShut {NoStop}%
\bibitem [{\citenamefont {Aamodt}\ \emph {et~al.}(2010)\citenamefont {Aamodt}
  \emph {et~al.}}]{Aamodt:2010pa}%
  \BibitemOpen
  \bibfield  {author} {\bibinfo {author} {\bibfnamefont {K.}~\bibnamefont
  {Aamodt}} \emph {et~al.} (\bibinfo {collaboration} {ALICE}),\ }\bibfield
  {title} {\bibinfo {title} {{Elliptic flow of charged particles in Pb-Pb
  collisions at 2.76 TeV}},\ }\href
  {https://doi.org/10.1103/PhysRevLett.105.252302} {\bibfield  {journal}
  {\bibinfo  {journal} {Phys. Rev. Lett.}\ }\textbf {\bibinfo {volume} {105}},\
  \bibinfo {pages} {252302} (\bibinfo {year} {2010})},\ \Eprint
  {https://arxiv.org/abs/1011.3914} {arXiv:1011.3914 [nucl-ex]} \BibitemShut
  {NoStop}%
\bibitem [{\citenamefont {Aad}\ \emph {et~al.}(2012)\citenamefont {Aad} \emph
  {et~al.}}]{ATLAS:2011ah}%
  \BibitemOpen
  \bibfield  {author} {\bibinfo {author} {\bibfnamefont {G.}~\bibnamefont
  {Aad}} \emph {et~al.} (\bibinfo {collaboration} {ATLAS}),\ }\bibfield
  {title} {\bibinfo {title} {{Measurement of the pseudorapidity and transverse
  momentum dependence of the elliptic flow of charged particles in lead-lead
  collisions at $\sqrt{s_{NN}}=2.76$ TeV with the ATLAS detector}},\ }\href
  {https://doi.org/10.1016/j.physletb.2011.12.056} {\bibfield  {journal}
  {\bibinfo  {journal} {Phys. Lett. B}\ }\textbf {\bibinfo {volume} {707}},\
  \bibinfo {pages} {330} (\bibinfo {year} {2012})},\ \Eprint
  {https://arxiv.org/abs/1108.6018} {arXiv:1108.6018 [hep-ex]} \BibitemShut
  {NoStop}%
\bibitem [{\citenamefont {Chatrchyan}\ \emph {et~al.}(2012)\citenamefont
  {Chatrchyan} \emph {et~al.}}]{Chatrchyan:2012wg}%
  \BibitemOpen
  \bibfield  {author} {\bibinfo {author} {\bibfnamefont {S.}~\bibnamefont
  {Chatrchyan}} \emph {et~al.} (\bibinfo {collaboration} {CMS}),\ }\bibfield
  {title} {\bibinfo {title} {{Centrality dependence of dihadron correlations
  and azimuthal anisotropy harmonics in PbPb collisions at $\sqrt{s_{NN}}=2.76$
  TeV}},\ }\href {https://doi.org/10.1140/epjc/s10052-012-2012-3} {\bibfield
  {journal} {\bibinfo  {journal} {Eur. Phys. J. C}\ }\textbf {\bibinfo {volume}
  {72}},\ \bibinfo {pages} {2012} (\bibinfo {year} {2012})},\ \Eprint
  {https://arxiv.org/abs/1201.3158} {arXiv:1201.3158 [nucl-ex]} \BibitemShut
  {NoStop}%
\bibitem [{\citenamefont {Aoki}\ \emph {et~al.}(2006)\citenamefont {Aoki},
  \citenamefont {Endrodi}, \citenamefont {Fodor}, \citenamefont {Katz},\ and\
  \citenamefont {Szabo}}]{Aoki:2006we}%
  \BibitemOpen
  \bibfield  {author} {\bibinfo {author} {\bibfnamefont {Y.}~\bibnamefont
  {Aoki}}, \bibinfo {author} {\bibfnamefont {G.}~\bibnamefont {Endrodi}},
  \bibinfo {author} {\bibfnamefont {Z.}~\bibnamefont {Fodor}}, \bibinfo
  {author} {\bibfnamefont {S.}~\bibnamefont {Katz}},\ and\ \bibinfo {author}
  {\bibfnamefont {K.}~\bibnamefont {Szabo}},\ }\bibfield  {title} {\bibinfo
  {title} {{The Order of the quantum chromodynamics transition predicted by the
  standard model of particle physics}},\ }\href
  {https://doi.org/10.1038/nature05120} {\bibfield  {journal} {\bibinfo
  {journal} {Nature}\ }\textbf {\bibinfo {volume} {443}},\ \bibinfo {pages}
  {675} (\bibinfo {year} {2006})},\ \Eprint
  {https://arxiv.org/abs/hep-lat/0611014} {arXiv:hep-lat/0611014} \BibitemShut
  {NoStop}%
\bibitem [{\citenamefont {Borsanyi}\ \emph {et~al.}(2010)\citenamefont
  {Borsanyi}, \citenamefont {Fodor}, \citenamefont {Hoelbling}, \citenamefont
  {Katz}, \citenamefont {Krieg}, \citenamefont {Ratti},\ and\ \citenamefont
  {Szabo}}]{Borsanyi:2010bp}%
  \BibitemOpen
  \bibfield  {author} {\bibinfo {author} {\bibfnamefont {S.}~\bibnamefont
  {Borsanyi}}, \bibinfo {author} {\bibfnamefont {Z.}~\bibnamefont {Fodor}},
  \bibinfo {author} {\bibfnamefont {C.}~\bibnamefont {Hoelbling}}, \bibinfo
  {author} {\bibfnamefont {S.~D.}\ \bibnamefont {Katz}}, \bibinfo {author}
  {\bibfnamefont {S.}~\bibnamefont {Krieg}}, \bibinfo {author} {\bibfnamefont
  {C.}~\bibnamefont {Ratti}},\ and\ \bibinfo {author} {\bibfnamefont {K.~K.}\
  \bibnamefont {Szabo}} (\bibinfo {collaboration} {Wuppertal-Budapest}),\
  }\bibfield  {title} {\bibinfo {title} {{Is there still any $T_c$ mystery in
  lattice QCD? Results with physical masses in the continuum limit III}},\
  }\href {https://doi.org/10.1007/JHEP09(2010)073} {\bibfield  {journal}
  {\bibinfo  {journal} {JHEP}\ }\textbf {\bibinfo {volume} {09}},\ \bibinfo
  {pages} {073}},\ \Eprint {https://arxiv.org/abs/1005.3508} {arXiv:1005.3508
  [hep-lat]} \BibitemShut {NoStop}%
\bibitem [{\citenamefont {Bazavov}\ \emph
  {et~al.}(2012{\natexlab{a}})\citenamefont {Bazavov} \emph
  {et~al.}}]{Bazavov:2011nk}%
  \BibitemOpen
  \bibfield  {author} {\bibinfo {author} {\bibfnamefont {A.}~\bibnamefont
  {Bazavov}} \emph {et~al.},\ }\bibfield  {title} {\bibinfo {title} {{The
  chiral and deconfinement aspects of the QCD transition}},\ }\href
  {https://doi.org/10.1103/PhysRevD.85.054503} {\bibfield  {journal} {\bibinfo
  {journal} {Phys. Rev. D}\ }\textbf {\bibinfo {volume} {85}},\ \bibinfo
  {pages} {054503} (\bibinfo {year} {2012}{\natexlab{a}})},\ \Eprint
  {https://arxiv.org/abs/1111.1710} {arXiv:1111.1710 [hep-lat]} \BibitemShut
  {NoStop}%
\bibitem [{\citenamefont {Borsanyi}\ \emph {et~al.}(2024)\citenamefont
  {Borsanyi}, \citenamefont {Fodor}, \citenamefont {Guenther}, \citenamefont
  {Parotto}, \citenamefont {Pasztor}, \citenamefont {Pirelli}, \citenamefont
  {Szabo},\ and\ \citenamefont {Wong}}]{Borsanyi:2024xrx}%
  \BibitemOpen
  \bibfield  {author} {\bibinfo {author} {\bibfnamefont {S.}~\bibnamefont
  {Borsanyi}}, \bibinfo {author} {\bibfnamefont {Z.}~\bibnamefont {Fodor}},
  \bibinfo {author} {\bibfnamefont {J.~N.}\ \bibnamefont {Guenther}}, \bibinfo
  {author} {\bibfnamefont {P.}~\bibnamefont {Parotto}}, \bibinfo {author}
  {\bibfnamefont {A.}~\bibnamefont {Pasztor}}, \bibinfo {author} {\bibfnamefont
  {L.}~\bibnamefont {Pirelli}}, \bibinfo {author} {\bibfnamefont {K.~K.}\
  \bibnamefont {Szabo}},\ and\ \bibinfo {author} {\bibfnamefont {C.~H.}\
  \bibnamefont {Wong}},\ }\bibfield  {title} {\bibinfo {title} {{QCD
  deconfinement transition line up to {\ensuremath{\mu}}B=400{\,}{\,}MeV from
  finite volume lattice simulations}},\ }\href
  {https://doi.org/10.1103/PhysRevD.110.114507} {\bibfield  {journal} {\bibinfo
   {journal} {Phys. Rev. D}\ }\textbf {\bibinfo {volume} {110}},\ \bibinfo
  {pages} {114507} (\bibinfo {year} {2024})},\ \Eprint
  {https://arxiv.org/abs/2410.06216} {arXiv:2410.06216 [hep-lat]} \BibitemShut
  {NoStop}%
\bibitem [{\citenamefont {Asakawa}\ and\ \citenamefont
  {Yazaki}(1989)}]{Asakawa:1989bq}%
  \BibitemOpen
  \bibfield  {author} {\bibinfo {author} {\bibfnamefont {M.}~\bibnamefont
  {Asakawa}}\ and\ \bibinfo {author} {\bibfnamefont {K.}~\bibnamefont
  {Yazaki}},\ }\bibfield  {title} {\bibinfo {title} {{Chiral Restoration at
  Finite Density and Temperature}},\ }\href
  {https://doi.org/10.1016/0375-9474(89)90002-X} {\bibfield  {journal}
  {\bibinfo  {journal} {Nucl. Phys. A}\ }\textbf {\bibinfo {volume} {504}},\
  \bibinfo {pages} {668} (\bibinfo {year} {1989})}\BibitemShut {NoStop}%
\bibitem [{\citenamefont {Stephanov}\ \emph {et~al.}(1998)\citenamefont
  {Stephanov}, \citenamefont {Rajagopal},\ and\ \citenamefont
  {Shuryak}}]{Stephanov:1998dy}%
  \BibitemOpen
  \bibfield  {author} {\bibinfo {author} {\bibfnamefont {M.~A.}\ \bibnamefont
  {Stephanov}}, \bibinfo {author} {\bibfnamefont {K.}~\bibnamefont
  {Rajagopal}},\ and\ \bibinfo {author} {\bibfnamefont {E.~V.}\ \bibnamefont
  {Shuryak}},\ }\bibfield  {title} {\bibinfo {title} {{Signatures of the
  tricritical point in QCD}},\ }\href
  {https://doi.org/10.1103/PhysRevLett.81.4816} {\bibfield  {journal} {\bibinfo
   {journal} {Phys. Rev. Lett.}\ }\textbf {\bibinfo {volume} {81}},\ \bibinfo
  {pages} {4816} (\bibinfo {year} {1998})},\ \Eprint
  {https://arxiv.org/abs/hep-ph/9806219} {arXiv:hep-ph/9806219} \BibitemShut
  {NoStop}%
\bibitem [{\citenamefont {Stephanov}(2004)}]{Stephanov:2004wx}%
  \BibitemOpen
  \bibfield  {author} {\bibinfo {author} {\bibfnamefont {M.~A.}\ \bibnamefont
  {Stephanov}},\ }\bibfield  {title} {\bibinfo {title} {{QCD phase diagram and
  the critical point}},\ }\href {https://doi.org/10.1142/S0217751X05027965}
  {\bibfield  {journal} {\bibinfo  {journal} {Prog. Theor. Phys. Suppl.}\
  }\textbf {\bibinfo {volume} {153}},\ \bibinfo {pages} {139} (\bibinfo {year}
  {2004})},\ \Eprint {https://arxiv.org/abs/hep-ph/0402115}
  {arXiv:hep-ph/0402115} \BibitemShut {NoStop}%
\bibitem [{\citenamefont {Borsanyi}\ \emph {et~al.}(2012)\citenamefont
  {Borsanyi}, \citenamefont {Fodor}, \citenamefont {Katz}, \citenamefont
  {Krieg}, \citenamefont {Ratti},\ and\ \citenamefont
  {Szabo}}]{Borsanyi:2011sw}%
  \BibitemOpen
  \bibfield  {author} {\bibinfo {author} {\bibfnamefont {S.}~\bibnamefont
  {Borsanyi}}, \bibinfo {author} {\bibfnamefont {Z.}~\bibnamefont {Fodor}},
  \bibinfo {author} {\bibfnamefont {S.~D.}\ \bibnamefont {Katz}}, \bibinfo
  {author} {\bibfnamefont {S.}~\bibnamefont {Krieg}}, \bibinfo {author}
  {\bibfnamefont {C.}~\bibnamefont {Ratti}},\ and\ \bibinfo {author}
  {\bibfnamefont {K.}~\bibnamefont {Szabo}},\ }\bibfield  {title} {\bibinfo
  {title} {{Fluctuations of conserved charges at finite temperature from
  lattice QCD}},\ }\href {https://doi.org/10.1007/JHEP01(2012)138} {\bibfield
  {journal} {\bibinfo  {journal} {JHEP}\ }\textbf {\bibinfo {volume} {01}},\
  \bibinfo {pages} {138}},\ \Eprint {https://arxiv.org/abs/1112.4416}
  {arXiv:1112.4416 [hep-lat]} \BibitemShut {NoStop}%
\bibitem [{\citenamefont {Bellwied}\ \emph {et~al.}(2015)\citenamefont
  {Bellwied}, \citenamefont {Borsanyi}, \citenamefont {Fodor}, \citenamefont
  {Katz}, \citenamefont {Pasztor}, \citenamefont {Ratti},\ and\ \citenamefont
  {Szabo}}]{Bellwied:2015lba}%
  \BibitemOpen
  \bibfield  {author} {\bibinfo {author} {\bibfnamefont {R.}~\bibnamefont
  {Bellwied}}, \bibinfo {author} {\bibfnamefont {S.}~\bibnamefont {Borsanyi}},
  \bibinfo {author} {\bibfnamefont {Z.}~\bibnamefont {Fodor}}, \bibinfo
  {author} {\bibfnamefont {S.}~\bibnamefont {Katz}}, \bibinfo {author}
  {\bibfnamefont {A.}~\bibnamefont {Pasztor}}, \bibinfo {author} {\bibfnamefont
  {C.}~\bibnamefont {Ratti}},\ and\ \bibinfo {author} {\bibfnamefont
  {K.}~\bibnamefont {Szabo}},\ }\bibfield  {title} {\bibinfo {title}
  {{Fluctuations and correlations in high temperature QCD}},\ }\href
  {https://doi.org/10.1103/PhysRevD.92.114505} {\bibfield  {journal} {\bibinfo
  {journal} {Phys. Rev. D}\ }\textbf {\bibinfo {volume} {92}},\ \bibinfo
  {pages} {114505} (\bibinfo {year} {2015})},\ \Eprint
  {https://arxiv.org/abs/1507.04627} {arXiv:1507.04627 [hep-lat]} \BibitemShut
  {NoStop}%
\bibitem [{\citenamefont {Borsanyi}\ \emph {et~al.}(2018)\citenamefont
  {Borsanyi}, \citenamefont {Fodor}, \citenamefont {Guenther}, \citenamefont
  {Katz}, \citenamefont {Szabo}, \citenamefont {Pasztor}, \citenamefont
  {Portillo},\ and\ \citenamefont {Ratti}}]{Borsanyi:2018grb}%
  \BibitemOpen
  \bibfield  {author} {\bibinfo {author} {\bibfnamefont {S.}~\bibnamefont
  {Borsanyi}}, \bibinfo {author} {\bibfnamefont {Z.}~\bibnamefont {Fodor}},
  \bibinfo {author} {\bibfnamefont {J.~N.}\ \bibnamefont {Guenther}}, \bibinfo
  {author} {\bibfnamefont {S.~K.}\ \bibnamefont {Katz}}, \bibinfo {author}
  {\bibfnamefont {K.~K.}\ \bibnamefont {Szabo}}, \bibinfo {author}
  {\bibfnamefont {A.}~\bibnamefont {Pasztor}}, \bibinfo {author} {\bibfnamefont
  {I.}~\bibnamefont {Portillo}},\ and\ \bibinfo {author} {\bibfnamefont
  {C.}~\bibnamefont {Ratti}},\ }\bibfield  {title} {\bibinfo {title} {{Higher
  order fluctuations and correlations of conserved charges from lattice QCD}},\
  }\href {https://doi.org/10.1007/JHEP10(2018)205} {\bibfield  {journal}
  {\bibinfo  {journal} {JHEP}\ }\textbf {\bibinfo {volume} {10}},\ \bibinfo
  {pages} {205}},\ \Eprint {https://arxiv.org/abs/1805.04445} {arXiv:1805.04445
  [hep-lat]} \BibitemShut {NoStop}%
\bibitem [{\citenamefont {Bazavov}\ \emph
  {et~al.}(2012{\natexlab{b}})\citenamefont {Bazavov} \emph
  {et~al.}}]{Bazavov:2012jq}%
  \BibitemOpen
  \bibfield  {author} {\bibinfo {author} {\bibfnamefont {A.}~\bibnamefont
  {Bazavov}} \emph {et~al.} (\bibinfo {collaboration} {HotQCD}),\ }\bibfield
  {title} {\bibinfo {title} {{Fluctuations and Correlations of net baryon
  number, electric charge, and strangeness: A comparison of lattice QCD results
  with the hadron resonance gas model}},\ }\href
  {https://doi.org/10.1103/PhysRevD.86.034509} {\bibfield  {journal} {\bibinfo
  {journal} {Phys. Rev. D}\ }\textbf {\bibinfo {volume} {86}},\ \bibinfo
  {pages} {034509} (\bibinfo {year} {2012}{\natexlab{b}})},\ \Eprint
  {https://arxiv.org/abs/1203.0784} {arXiv:1203.0784 [hep-lat]} \BibitemShut
  {NoStop}%
\bibitem [{\citenamefont {Ding}\ \emph {et~al.}(2015)\citenamefont {Ding},
  \citenamefont {Mukherjee}, \citenamefont {Ohno}, \citenamefont {Petreczky},\
  and\ \citenamefont {Schadler}}]{Ding:2015fca}%
  \BibitemOpen
  \bibfield  {author} {\bibinfo {author} {\bibfnamefont {H.~T.}\ \bibnamefont
  {Ding}}, \bibinfo {author} {\bibfnamefont {S.}~\bibnamefont {Mukherjee}},
  \bibinfo {author} {\bibfnamefont {H.}~\bibnamefont {Ohno}}, \bibinfo {author}
  {\bibfnamefont {P.}~\bibnamefont {Petreczky}},\ and\ \bibinfo {author}
  {\bibfnamefont {H.~P.}\ \bibnamefont {Schadler}},\ }\bibfield  {title}
  {\bibinfo {title} {{Diagonal and off-diagonal quark number susceptibilities
  at high temperatures}},\ }\href {https://doi.org/10.1103/PhysRevD.92.074043}
  {\bibfield  {journal} {\bibinfo  {journal} {Phys. Rev. D}\ }\textbf {\bibinfo
  {volume} {92}},\ \bibinfo {pages} {074043} (\bibinfo {year} {2015})},\
  \Eprint {https://arxiv.org/abs/1507.06637} {arXiv:1507.06637 [hep-lat]}
  \BibitemShut {NoStop}%
\bibitem [{\citenamefont {Bazavov}\ \emph {et~al.}(2017)\citenamefont {Bazavov}
  \emph {et~al.}}]{Bazavov:2017dus}%
  \BibitemOpen
  \bibfield  {author} {\bibinfo {author} {\bibfnamefont {A.}~\bibnamefont
  {Bazavov}} \emph {et~al.},\ }\bibfield  {title} {\bibinfo {title} {{The QCD
  Equation of State to $\mathcal{O}(\mu_B^6)$ from Lattice QCD}},\ }\href
  {https://doi.org/10.1103/PhysRevD.95.054504} {\bibfield  {journal} {\bibinfo
  {journal} {Phys. Rev. D}\ }\textbf {\bibinfo {volume} {95}},\ \bibinfo
  {pages} {054504} (\bibinfo {year} {2017})},\ \Eprint
  {https://arxiv.org/abs/1701.04325} {arXiv:1701.04325 [hep-lat]} \BibitemShut
  {NoStop}%
\bibitem [{\citenamefont {Basar}(2024)}]{Basar:2023nkp}%
  \BibitemOpen
  \bibfield  {author} {\bibinfo {author} {\bibfnamefont {G.}~\bibnamefont
  {Basar}},\ }\bibfield  {title} {\bibinfo {title} {{QCD critical point,
  Lee-Yang edge singularities, and Pad{\'e} resummations}},\ }\href
  {https://doi.org/10.1103/PhysRevC.110.015203} {\bibfield  {journal} {\bibinfo
   {journal} {Phys. Rev. C}\ }\textbf {\bibinfo {volume} {110}},\ \bibinfo
  {pages} {015203} (\bibinfo {year} {2024})},\ \Eprint
  {https://arxiv.org/abs/2312.06952} {arXiv:2312.06952 [hep-th]} \BibitemShut
  {NoStop}%
\bibitem [{\citenamefont {Clarke}\ \emph {et~al.}(2025)\citenamefont {Clarke},
  \citenamefont {Dimopoulos}, \citenamefont {Di~Renzo}, \citenamefont
  {Goswami}, \citenamefont {Schmidt}, \citenamefont {Singh},\ and\
  \citenamefont {Zambello}}]{Clarke:2024ugt}%
  \BibitemOpen
  \bibfield  {author} {\bibinfo {author} {\bibfnamefont {D.~A.}\ \bibnamefont
  {Clarke}}, \bibinfo {author} {\bibfnamefont {P.}~\bibnamefont {Dimopoulos}},
  \bibinfo {author} {\bibfnamefont {F.}~\bibnamefont {Di~Renzo}}, \bibinfo
  {author} {\bibfnamefont {J.}~\bibnamefont {Goswami}}, \bibinfo {author}
  {\bibfnamefont {C.}~\bibnamefont {Schmidt}}, \bibinfo {author} {\bibfnamefont
  {S.}~\bibnamefont {Singh}},\ and\ \bibinfo {author} {\bibfnamefont
  {K.}~\bibnamefont {Zambello}},\ }\bibfield  {title} {\bibinfo {title}
  {{Searching for the QCD critical end point using multipoint Pad{\'e}
  approximations}},\ }\href {https://doi.org/10.1103/y6kg-ry8x} {\bibfield
  {journal} {\bibinfo  {journal} {Phys. Rev. D}\ }\textbf {\bibinfo {volume}
  {112}},\ \bibinfo {pages} {L091504} (\bibinfo {year} {2025})},\ \Eprint
  {https://arxiv.org/abs/2405.10196} {arXiv:2405.10196 [hep-lat]} \BibitemShut
  {NoStop}%
\bibitem [{\citenamefont {Borsanyi}\ \emph {et~al.}(2025)\citenamefont
  {Borsanyi}, \citenamefont {Fodor}, \citenamefont {Guenther}, \citenamefont
  {Parotto}, \citenamefont {Pasztor}, \citenamefont {Ratti}, \citenamefont
  {Vovchenko},\ and\ \citenamefont {Wong}}]{Borsanyi:2025dyp}%
  \BibitemOpen
  \bibfield  {author} {\bibinfo {author} {\bibfnamefont {S.}~\bibnamefont
  {Borsanyi}}, \bibinfo {author} {\bibfnamefont {Z.}~\bibnamefont {Fodor}},
  \bibinfo {author} {\bibfnamefont {J.~N.}\ \bibnamefont {Guenther}}, \bibinfo
  {author} {\bibfnamefont {P.}~\bibnamefont {Parotto}}, \bibinfo {author}
  {\bibfnamefont {A.}~\bibnamefont {Pasztor}}, \bibinfo {author} {\bibfnamefont
  {C.}~\bibnamefont {Ratti}}, \bibinfo {author} {\bibfnamefont
  {V.}~\bibnamefont {Vovchenko}},\ and\ \bibinfo {author} {\bibfnamefont
  {C.~H.}\ \bibnamefont {Wong}},\ }\bibfield  {title} {\bibinfo {title}
  {{Lattice QCD constraints on the critical point from an improved precision
  equation of state}},\ }\href {https://doi.org/10.1103/rj6r-dmg9} {\bibfield
  {journal} {\bibinfo  {journal} {Phys. Rev. D}\ }\textbf {\bibinfo {volume}
  {112}},\ \bibinfo {pages} {L111505} (\bibinfo {year} {2025})},\ \Eprint
  {https://arxiv.org/abs/2502.10267} {arXiv:2502.10267 [hep-lat]} \BibitemShut
  {NoStop}%
\bibitem [{\citenamefont {Shah}\ \emph
  {et~al.}(2026{\natexlab{a}})\citenamefont {Shah}, \citenamefont {Hippert},
  \citenamefont {Noronha}, \citenamefont {Ratti},\ and\ \citenamefont
  {Vovchenko}}]{Shah:2024img}%
  \BibitemOpen
  \bibfield  {author} {\bibinfo {author} {\bibfnamefont {H.}~\bibnamefont
  {Shah}}, \bibinfo {author} {\bibfnamefont {M.}~\bibnamefont {Hippert}},
  \bibinfo {author} {\bibfnamefont {J.}~\bibnamefont {Noronha}}, \bibinfo
  {author} {\bibfnamefont {C.}~\bibnamefont {Ratti}},\ and\ \bibinfo {author}
  {\bibfnamefont {V.}~\bibnamefont {Vovchenko}},\ }\bibfield  {title} {\bibinfo
  {title} {{Locating the QCD critical point through contours of constant
  entropy density}},\ }\href {https://doi.org/10.1103/cbwj-4jfl} {\bibfield
  {journal} {\bibinfo  {journal} {Phys. Rev. C}\ }\textbf {\bibinfo {volume}
  {113}},\ \bibinfo {pages} {L012201} (\bibinfo {year} {2026}{\natexlab{a}})},\
  \Eprint {https://arxiv.org/abs/2410.16206} {arXiv:2410.16206 [hep-ph]}
  \BibitemShut {NoStop}%
\bibitem [{\citenamefont {Kolb}\ \emph {et~al.}(2001)\citenamefont {Kolb},
  \citenamefont {Huovinen}, \citenamefont {Heinz},\ and\ \citenamefont
  {Heiselberg}}]{Kolb:2000fha}%
  \BibitemOpen
  \bibfield  {author} {\bibinfo {author} {\bibfnamefont {P.}~\bibnamefont
  {Kolb}}, \bibinfo {author} {\bibfnamefont {P.}~\bibnamefont {Huovinen}},
  \bibinfo {author} {\bibfnamefont {U.~W.}\ \bibnamefont {Heinz}},\ and\
  \bibinfo {author} {\bibfnamefont {H.}~\bibnamefont {Heiselberg}},\ }\bibfield
   {title} {\bibinfo {title} {{Elliptic flow at SPS and RHIC: From kinetic
  transport to hydrodynamics}},\ }\href
  {https://doi.org/10.1016/S0370-2693(01)00079-X} {\bibfield  {journal}
  {\bibinfo  {journal} {Phys. Lett. B}\ }\textbf {\bibinfo {volume} {500}},\
  \bibinfo {pages} {232} (\bibinfo {year} {2001})},\ \Eprint
  {https://arxiv.org/abs/hep-ph/0012137} {arXiv:hep-ph/0012137} \BibitemShut
  {NoStop}%
\bibitem [{\citenamefont {Schenke}\ \emph {et~al.}(2011)\citenamefont
  {Schenke}, \citenamefont {Jeon},\ and\ \citenamefont
  {Gale}}]{Schenke:2010rr}%
  \BibitemOpen
  \bibfield  {author} {\bibinfo {author} {\bibfnamefont {B.}~\bibnamefont
  {Schenke}}, \bibinfo {author} {\bibfnamefont {S.}~\bibnamefont {Jeon}},\ and\
  \bibinfo {author} {\bibfnamefont {C.}~\bibnamefont {Gale}},\ }\bibfield
  {title} {\bibinfo {title} {{Elliptic and triangular flow in event-by-event
  (3+1)D viscous hydrodynamics}},\ }\href
  {https://doi.org/10.1103/PhysRevLett.106.042301} {\bibfield  {journal}
  {\bibinfo  {journal} {Phys. Rev. Lett.}\ }\textbf {\bibinfo {volume} {106}},\
  \bibinfo {pages} {042301} (\bibinfo {year} {2011})},\ \Eprint
  {https://arxiv.org/abs/1009.3244} {arXiv:1009.3244 [hep-ph]} \BibitemShut
  {NoStop}%
\bibitem [{\citenamefont {Aggarwal}\ \emph {et~al.}(2010)\citenamefont
  {Aggarwal} \emph {et~al.}}]{STAR:2010vob}%
  \BibitemOpen
  \bibfield  {author} {\bibinfo {author} {\bibfnamefont {M.~M.}\ \bibnamefont
  {Aggarwal}} \emph {et~al.} (\bibinfo {collaboration} {STAR}),\ }\bibfield
  {title} {\bibinfo {title} {{An Experimental Exploration of the QCD Phase
  Diagram: The Search for the Critical Point and the Onset of
  De-confinement}},\ }\href@noop {} {\  (\bibinfo {year} {2010})},\ \Eprint
  {https://arxiv.org/abs/1007.2613} {arXiv:1007.2613 [nucl-ex]} \BibitemShut
  {NoStop}%
\bibitem [{\citenamefont {Adamczyk}\ \emph {et~al.}(2014)\citenamefont
  {Adamczyk} \emph {et~al.}}]{STAR:2014clz}%
  \BibitemOpen
  \bibfield  {author} {\bibinfo {author} {\bibfnamefont {L.}~\bibnamefont
  {Adamczyk}} \emph {et~al.} (\bibinfo {collaboration} {STAR}),\ }\bibfield
  {title} {\bibinfo {title} {{Beam-Energy Dependence of the Directed Flow of
  Protons, Antiprotons, and Pions in Au+Au Collisions}},\ }\href
  {https://doi.org/10.1103/PhysRevLett.112.162301} {\bibfield  {journal}
  {\bibinfo  {journal} {Phys. Rev. Lett.}\ }\textbf {\bibinfo {volume} {112}},\
  \bibinfo {pages} {162301} (\bibinfo {year} {2014})},\ \Eprint
  {https://arxiv.org/abs/1401.3043} {arXiv:1401.3043 [nucl-ex]} \BibitemShut
  {NoStop}%
\bibitem [{\citenamefont {Adamczyk}\ \emph {et~al.}(2018)\citenamefont
  {Adamczyk} \emph {et~al.}}]{STAR:2017okv}%
  \BibitemOpen
  \bibfield  {author} {\bibinfo {author} {\bibfnamefont {L.}~\bibnamefont
  {Adamczyk}} \emph {et~al.} (\bibinfo {collaboration} {STAR}),\ }\bibfield
  {title} {\bibinfo {title} {{Beam-Energy Dependence of Directed Flow of
  $\Lambda$, $\bar{\Lambda}$, $K^\pm$, $K^0_s$ and $\phi$ in Au+Au
  Collisions}},\ }\href {https://doi.org/10.1103/PhysRevLett.120.062301}
  {\bibfield  {journal} {\bibinfo  {journal} {Phys. Rev. Lett.}\ }\textbf
  {\bibinfo {volume} {120}},\ \bibinfo {pages} {062301} (\bibinfo {year}
  {2018})},\ \Eprint {https://arxiv.org/abs/1708.07132} {arXiv:1708.07132
  [hep-ex]} \BibitemShut {NoStop}%
\bibitem [{\citenamefont {Aboona}\ \emph {et~al.}(2025)\citenamefont {Aboona}
  \emph {et~al.}}]{STAR:2025zdq}%
  \BibitemOpen
  \bibfield  {author} {\bibinfo {author} {\bibfnamefont {B.~E.}\ \bibnamefont
  {Aboona}} \emph {et~al.} (\bibinfo {collaboration} {STAR}),\ }\bibfield
  {title} {\bibinfo {title} {{Precision Measurement of Net-Proton-Number
  Fluctuations in Au+Au Collisions at RHIC}},\ }\href
  {https://doi.org/10.1103/9l69-2d7p} {\bibfield  {journal} {\bibinfo
  {journal} {Phys. Rev. Lett.}\ }\textbf {\bibinfo {volume} {135}},\ \bibinfo
  {pages} {142301} (\bibinfo {year} {2025})},\ \Eprint
  {https://arxiv.org/abs/2504.00817} {arXiv:2504.00817 [nucl-ex]} \BibitemShut
  {NoStop}%
\bibitem [{\citenamefont {Ablyazimov}\ \emph {et~al.}(2017)\citenamefont
  {Ablyazimov} \emph {et~al.}}]{CBM:2016kpk}%
  \BibitemOpen
  \bibfield  {author} {\bibinfo {author} {\bibfnamefont {T.}~\bibnamefont
  {Ablyazimov}} \emph {et~al.} (\bibinfo {collaboration} {CBM}),\ }\bibfield
  {title} {\bibinfo {title} {{Challenges in QCD matter physics --The scientific
  programme of the Compressed Baryonic Matter experiment at FAIR}},\ }\href
  {https://doi.org/10.1140/epja/i2017-12248-y} {\bibfield  {journal} {\bibinfo
  {journal} {Eur. Phys. J. A}\ }\textbf {\bibinfo {volume} {53}},\ \bibinfo
  {pages} {60} (\bibinfo {year} {2017})},\ \Eprint
  {https://arxiv.org/abs/1607.01487} {arXiv:1607.01487 [nucl-ex]} \BibitemShut
  {NoStop}%
\bibitem [{\citenamefont {Blaschke}\ \emph {et~al.}(2016)\citenamefont
  {Blaschke}, \citenamefont {Aichelin}, \citenamefont {Bratkovskaya},
  \citenamefont {Friese}, \citenamefont {Gazdzicki}, \citenamefont {Randrup},
  \citenamefont {Rogachevsky}, \citenamefont {Teryaev},\ and\ \citenamefont
  {Toneev}}]{NICA:2016}%
  \BibitemOpen
  \bibfield  {author} {\bibinfo {author} {\bibfnamefont {D.}~\bibnamefont
  {Blaschke}}, \bibinfo {author} {\bibfnamefont {J.}~\bibnamefont {Aichelin}},
  \bibinfo {author} {\bibfnamefont {E.}~\bibnamefont {Bratkovskaya}}, \bibinfo
  {author} {\bibfnamefont {V.}~\bibnamefont {Friese}}, \bibinfo {author}
  {\bibfnamefont {M.}~\bibnamefont {Gazdzicki}}, \bibinfo {author}
  {\bibfnamefont {J.}~\bibnamefont {Randrup}}, \bibinfo {author} {\bibfnamefont
  {O.}~\bibnamefont {Rogachevsky}}, \bibinfo {author} {\bibfnamefont
  {O.}~\bibnamefont {Teryaev}},\ and\ \bibinfo {author} {\bibfnamefont
  {V.}~\bibnamefont {Toneev}},\ }\bibfield  {title} {\bibinfo {title} {{Topical
  issue on Exploring Strongly Interacting Matter at High Densities - NICA White
  Paper}},\ }\href {https://doi.org/10.1140/epja/i2016-16267-x} {\bibfield
  {journal} {\bibinfo  {journal} {Eur. Phys. J. A}\ }\textbf {\bibinfo {volume}
  {52}},\ \bibinfo {pages} {267} (\bibinfo {year} {2016})}\BibitemShut
  {NoStop}%
\bibitem [{\citenamefont {Zhou}\ and\ \citenamefont
  {Yang}(2022)}]{Zhou:2022pxl}%
  \BibitemOpen
  \bibfield  {author} {\bibinfo {author} {\bibfnamefont {X.}~\bibnamefont
  {Zhou}}\ and\ \bibinfo {author} {\bibfnamefont {J.}~\bibnamefont {Yang}}
  (\bibinfo {collaboration} {HIAF project team}),\ }\bibfield  {title}
  {\bibinfo {title} {{Status of the high-intensity heavy-ion accelerator
  facility in China}},\ }\href {https://doi.org/10.1007/s43673-022-00064-1}
  {\bibfield  {journal} {\bibinfo  {journal} {AAPPS Bull.}\ }\textbf {\bibinfo
  {volume} {32}},\ \bibinfo {pages} {35} (\bibinfo {year} {2022})}\BibitemShut
  {NoStop}%
\bibitem [{\citenamefont {{{J-PARC-HI Collaboration}}}(2016)}]{JPARC-HI:2016}%
  \BibitemOpen
  \bibfield  {author} {\bibinfo {author} {\bibnamefont {{{J-PARC-HI
  Collaboration}}}},\ }\href
  {https://j-parc.jp/researcher/Hadron/en/pac_1607/pdf/LoI_2016-16.pdf}
  {\bibinfo {title} {{{Letter of Intent for J-PARC Heavy-Ion Program
  (J-PARC-HI)}}}},\ \bibinfo {howpublished} {KEK/J-PARC-PAC 2016-16} (\bibinfo
  {year} {2016})\BibitemShut {NoStop}%
\bibitem [{\citenamefont {Werner}\ \emph {et~al.}(2010)\citenamefont {Werner},
  \citenamefont {Karpenko}, \citenamefont {Pierog}, \citenamefont {Bleicher},\
  and\ \citenamefont {Mikhailov}}]{Werner:2010aa}%
  \BibitemOpen
  \bibfield  {author} {\bibinfo {author} {\bibfnamefont {K.}~\bibnamefont
  {Werner}}, \bibinfo {author} {\bibfnamefont {I.}~\bibnamefont {Karpenko}},
  \bibinfo {author} {\bibfnamefont {T.}~\bibnamefont {Pierog}}, \bibinfo
  {author} {\bibfnamefont {M.}~\bibnamefont {Bleicher}},\ and\ \bibinfo
  {author} {\bibfnamefont {K.}~\bibnamefont {Mikhailov}},\ }\bibfield  {title}
  {\bibinfo {title} {{Event-by-Event Simulation of the Three-Dimensional
  Hydrodynamic Evolution from Flux Tube Initial Conditions in Ultrarelativistic
  Heavy Ion Collisions}},\ }\href {https://doi.org/10.1103/PhysRevC.82.044904}
  {\bibfield  {journal} {\bibinfo  {journal} {Phys. Rev. C}\ }\textbf {\bibinfo
  {volume} {82}},\ \bibinfo {pages} {044904} (\bibinfo {year} {2010})},\
  \Eprint {https://arxiv.org/abs/1004.0805} {arXiv:1004.0805 [nucl-th]}
  \BibitemShut {NoStop}%
\bibitem [{\citenamefont {Monnai}\ \emph {et~al.}(2019)\citenamefont {Monnai},
  \citenamefont {Schenke},\ and\ \citenamefont {Shen}}]{Monnai:2019hkn}%
  \BibitemOpen
  \bibfield  {author} {\bibinfo {author} {\bibfnamefont {A.}~\bibnamefont
  {Monnai}}, \bibinfo {author} {\bibfnamefont {B.}~\bibnamefont {Schenke}},\
  and\ \bibinfo {author} {\bibfnamefont {C.}~\bibnamefont {Shen}},\ }\bibfield
  {title} {\bibinfo {title} {{Equation of state at finite densities for QCD
  matter in nuclear collisions}},\ }\href
  {https://doi.org/10.1103/PhysRevC.100.024907} {\bibfield  {journal} {\bibinfo
   {journal} {Phys. Rev. C}\ }\textbf {\bibinfo {volume} {100}},\ \bibinfo
  {pages} {024907} (\bibinfo {year} {2019})},\ \Eprint
  {https://arxiv.org/abs/1902.05095} {arXiv:1902.05095 [nucl-th]} \BibitemShut
  {NoStop}%
\bibitem [{\citenamefont {Noronha-Hostler}\ \emph {et~al.}(2019)\citenamefont
  {Noronha-Hostler}, \citenamefont {Parotto}, \citenamefont {Ratti},\ and\
  \citenamefont {Stafford}}]{Noronha-Hostler:2019ayj}%
  \BibitemOpen
  \bibfield  {author} {\bibinfo {author} {\bibfnamefont {J.}~\bibnamefont
  {Noronha-Hostler}}, \bibinfo {author} {\bibfnamefont {P.}~\bibnamefont
  {Parotto}}, \bibinfo {author} {\bibfnamefont {C.}~\bibnamefont {Ratti}},\
  and\ \bibinfo {author} {\bibfnamefont {J.}~\bibnamefont {Stafford}},\
  }\bibfield  {title} {\bibinfo {title} {{Lattice-based equation of state at
  finite baryon number, electric charge and strangeness chemical potentials}},\
  }\href {https://doi.org/10.1103/PhysRevC.100.064910} {\bibfield  {journal}
  {\bibinfo  {journal} {Phys. Rev. C}\ }\textbf {\bibinfo {volume} {100}},\
  \bibinfo {pages} {064910} (\bibinfo {year} {2019})},\ \Eprint
  {https://arxiv.org/abs/1902.06723} {arXiv:1902.06723 [hep-ph]} \BibitemShut
  {NoStop}%
\bibitem [{\citenamefont {Aryal}\ \emph {et~al.}(2020)\citenamefont {Aryal},
  \citenamefont {Constantinou}, \citenamefont {Farias},\ and\ \citenamefont
  {Dexheimer}}]{Aryal:2020ocm}%
  \BibitemOpen
  \bibfield  {author} {\bibinfo {author} {\bibfnamefont {K.}~\bibnamefont
  {Aryal}}, \bibinfo {author} {\bibfnamefont {C.}~\bibnamefont {Constantinou}},
  \bibinfo {author} {\bibfnamefont {R.~L.~S.}\ \bibnamefont {Farias}},\ and\
  \bibinfo {author} {\bibfnamefont {V.}~\bibnamefont {Dexheimer}},\ }\bibfield
  {title} {\bibinfo {title} {{High-Energy Phase Diagrams with Charge and
  Isospin Axes under Heavy-Ion Collision and Stellar Conditions}},\ }\href
  {https://doi.org/10.1103/PhysRevD.102.076016} {\bibfield  {journal} {\bibinfo
   {journal} {Phys. Rev. D}\ }\textbf {\bibinfo {volume} {102}},\ \bibinfo
  {pages} {076016} (\bibinfo {year} {2020})},\ \Eprint
  {https://arxiv.org/abs/2004.03039} {arXiv:2004.03039 [nucl-th]} \BibitemShut
  {NoStop}%
\bibitem [{\citenamefont {Karthein}\ \emph {et~al.}(2021)\citenamefont
  {Karthein}, \citenamefont {Mroczek}, \citenamefont {Nava~Acuna},
  \citenamefont {Noronha-Hostler}, \citenamefont {Parotto}, \citenamefont
  {Price},\ and\ \citenamefont {Ratti}}]{Karthein:2021nxe}%
  \BibitemOpen
  \bibfield  {author} {\bibinfo {author} {\bibfnamefont {J.~M.}\ \bibnamefont
  {Karthein}}, \bibinfo {author} {\bibfnamefont {D.}~\bibnamefont {Mroczek}},
  \bibinfo {author} {\bibfnamefont {A.~R.}\ \bibnamefont {Nava~Acuna}},
  \bibinfo {author} {\bibfnamefont {J.}~\bibnamefont {Noronha-Hostler}},
  \bibinfo {author} {\bibfnamefont {P.}~\bibnamefont {Parotto}}, \bibinfo
  {author} {\bibfnamefont {D.~R.~P.}\ \bibnamefont {Price}},\ and\ \bibinfo
  {author} {\bibfnamefont {C.}~\bibnamefont {Ratti}},\ }\bibfield  {title}
  {\bibinfo {title} {{Strangeness-neutral equation of state for QCD with a
  critical point}},\ }\href {https://doi.org/10.1140/epjp/s13360-021-01615-5}
  {\bibfield  {journal} {\bibinfo  {journal} {Eur. Phys. J. Plus}\ }\textbf
  {\bibinfo {volume} {136}},\ \bibinfo {pages} {621} (\bibinfo {year}
  {2021})},\ \Eprint {https://arxiv.org/abs/2103.08146} {arXiv:2103.08146
  [hep-ph]} \BibitemShut {NoStop}%
\bibitem [{\citenamefont {Sch\"afer}\ \emph {et~al.}(2022)\citenamefont
  {Sch\"afer}, \citenamefont {Karpenko}, \citenamefont {Wu}, \citenamefont
  {Hammelmann},\ and\ \citenamefont {Elfner}}]{Schafer:2021csj}%
  \BibitemOpen
  \bibfield  {author} {\bibinfo {author} {\bibfnamefont {A.}~\bibnamefont
  {Sch\"afer}}, \bibinfo {author} {\bibfnamefont {I.}~\bibnamefont {Karpenko}},
  \bibinfo {author} {\bibfnamefont {X.-Y.}\ \bibnamefont {Wu}}, \bibinfo
  {author} {\bibfnamefont {J.}~\bibnamefont {Hammelmann}},\ and\ \bibinfo
  {author} {\bibfnamefont {H.}~\bibnamefont {Elfner}} (\bibinfo {collaboration}
  {SMASH}),\ }\bibfield  {title} {\bibinfo {title} {{Particle production in a
  hybrid approach for a beam energy scan of Au+Au/Pb+Pb collisions between
  $\sqrt{s_\textrm{NN}}$ = 4.3 GeV and $\sqrt{s_\textrm{NN}}$ = 200.0 GeV}},\
  }\href {https://doi.org/10.1140/epja/s10050-022-00872-x} {\bibfield
  {journal} {\bibinfo  {journal} {Eur. Phys. J. A}\ }\textbf {\bibinfo {volume}
  {58}},\ \bibinfo {pages} {230} (\bibinfo {year} {2022})},\ \Eprint
  {https://arxiv.org/abs/2112.08724} {arXiv:2112.08724 [hep-ph]} \BibitemShut
  {NoStop}%
\bibitem [{\citenamefont {Monnai}\ \emph {et~al.}(2021)\citenamefont {Monnai},
  \citenamefont {Schenke},\ and\ \citenamefont {Shen}}]{Monnai:2021kgu}%
  \BibitemOpen
  \bibfield  {author} {\bibinfo {author} {\bibfnamefont {A.}~\bibnamefont
  {Monnai}}, \bibinfo {author} {\bibfnamefont {B.}~\bibnamefont {Schenke}},\
  and\ \bibinfo {author} {\bibfnamefont {C.}~\bibnamefont {Shen}},\ }\bibfield
  {title} {\bibinfo {title} {{QCD Equation of State at Finite Chemical
  Potentials for Relativistic Nuclear Collisions}},\ }\href
  {https://doi.org/10.1142/S0217751X21300076} {\bibfield  {journal} {\bibinfo
  {journal} {Int. J. Mod. Phys. A}\ }\textbf {\bibinfo {volume} {36}},\
  \bibinfo {pages} {2130007} (\bibinfo {year} {2021})},\ \Eprint
  {https://arxiv.org/abs/2101.11591} {arXiv:2101.11591 [nucl-th]} \BibitemShut
  {NoStop}%
\bibitem [{\citenamefont {Monnai}\ \emph {et~al.}(2024)\citenamefont {Monnai},
  \citenamefont {Pihan}, \citenamefont {Schenke},\ and\ \citenamefont
  {Shen}}]{Monnai:2024pvy}%
  \BibitemOpen
  \bibfield  {author} {\bibinfo {author} {\bibfnamefont {A.}~\bibnamefont
  {Monnai}}, \bibinfo {author} {\bibfnamefont {G.}~\bibnamefont {Pihan}},
  \bibinfo {author} {\bibfnamefont {B.}~\bibnamefont {Schenke}},\ and\ \bibinfo
  {author} {\bibfnamefont {C.}~\bibnamefont {Shen}},\ }\bibfield  {title}
  {\bibinfo {title} {{Four-dimensional QCD equation~of state with multiple
  chemical potentials}},\ }\href {https://doi.org/10.1103/PhysRevC.110.044905}
  {\bibfield  {journal} {\bibinfo  {journal} {Phys. Rev. C}\ }\textbf {\bibinfo
  {volume} {110}},\ \bibinfo {pages} {044905} (\bibinfo {year} {2024})},\
  \Eprint {https://arxiv.org/abs/2406.11610} {arXiv:2406.11610 [nucl-th]}
  \BibitemShut {NoStop}%
\bibitem [{\citenamefont {Plumberg}\ \emph {et~al.}(2025)\citenamefont
  {Plumberg} \emph {et~al.}}]{Plumberg:2024leb}%
  \BibitemOpen
  \bibfield  {author} {\bibinfo {author} {\bibfnamefont {C.}~\bibnamefont
  {Plumberg}} \emph {et~al.},\ }\bibfield  {title} {\bibinfo {title}
  {{Conservation of B, S, and Q charges in relativistic viscous hydrodynamics
  solved with smoothed particle hydrodynamics}},\ }\href
  {https://doi.org/10.1103/PhysRevC.111.044905} {\bibfield  {journal} {\bibinfo
   {journal} {Phys. Rev. C}\ }\textbf {\bibinfo {volume} {111}},\ \bibinfo
  {pages} {044905} (\bibinfo {year} {2025})},\ \Eprint
  {https://arxiv.org/abs/2405.09648} {arXiv:2405.09648 [nucl-th]} \BibitemShut
  {NoStop}%
\bibitem [{\citenamefont {Abuali}\ \emph {et~al.}(2025)\citenamefont {Abuali},
  \citenamefont {Bors{\'a}nyi}, \citenamefont {Fodor}, \citenamefont {Jahan},
  \citenamefont {Kahangirwe}, \citenamefont {Parotto}, \citenamefont
  {P{\'a}sztor}, \citenamefont {Ratti}, \citenamefont {Shah},\ and\
  \citenamefont {Trabulsi}}]{Abuali:2025tbd}%
  \BibitemOpen
  \bibfield  {author} {\bibinfo {author} {\bibfnamefont {A.}~\bibnamefont
  {Abuali}}, \bibinfo {author} {\bibfnamefont {S.}~\bibnamefont
  {Bors{\'a}nyi}}, \bibinfo {author} {\bibfnamefont {Z.}~\bibnamefont {Fodor}},
  \bibinfo {author} {\bibfnamefont {J.}~\bibnamefont {Jahan}}, \bibinfo
  {author} {\bibfnamefont {M.}~\bibnamefont {Kahangirwe}}, \bibinfo {author}
  {\bibfnamefont {P.}~\bibnamefont {Parotto}}, \bibinfo {author} {\bibfnamefont
  {A.}~\bibnamefont {P{\'a}sztor}}, \bibinfo {author} {\bibfnamefont
  {C.}~\bibnamefont {Ratti}}, \bibinfo {author} {\bibfnamefont
  {H.}~\bibnamefont {Shah}},\ and\ \bibinfo {author} {\bibfnamefont {S.~A.}\
  \bibnamefont {Trabulsi}},\ }\bibfield  {title} {\bibinfo {title} {{New 4D
  lattice QCD equation of state: Extended density coverage from a generalized
  T' expansion}},\ }\href {https://doi.org/10.1103/2dmh-26yh} {\bibfield
  {journal} {\bibinfo  {journal} {Phys. Rev. D}\ }\textbf {\bibinfo {volume}
  {112}},\ \bibinfo {pages} {054502} (\bibinfo {year} {2025})},\ \Eprint
  {https://arxiv.org/abs/2504.01881} {arXiv:2504.01881 [hep-lat]} \BibitemShut
  {NoStop}%
\bibitem [{\citenamefont {Pala}\ \emph {et~al.}(2025)\citenamefont {Pala} \emph
  {et~al.}}]{Pala:2025qoa}%
  \BibitemOpen
  \bibfield  {author} {\bibinfo {author} {\bibfnamefont {K.~P.}\ \bibnamefont
  {Pala}} \emph {et~al.},\ }\bibfield  {title} {\bibinfo {title}
  {{NuclearConfectionery: Multi-stage Simulation Framework for Modeling
  Relativistic Heavy-ion Collisions}},\ }\href@noop {} {\  (\bibinfo {year}
  {2025})},\ \Eprint {https://arxiv.org/abs/2511.22852} {arXiv:2511.22852
  [nucl-th]} \BibitemShut {NoStop}%
\bibitem [{\citenamefont {Li}\ \emph {et~al.}(2026)\citenamefont {Li},
  \citenamefont {Pang},\ and\ \citenamefont {Qin}}]{Li:2026hnl}%
  \BibitemOpen
  \bibfield  {author} {\bibinfo {author} {\bibfnamefont {F.-P.}\ \bibnamefont
  {Li}}, \bibinfo {author} {\bibfnamefont {L.-G.}\ \bibnamefont {Pang}},\ and\
  \bibinfo {author} {\bibfnamefont {G.-Y.}\ \bibnamefont {Qin}},\ }\bibfield
  {title} {\bibinfo {title} {{Four-dimensional QCD equation of state from a
  quasi-parton model with physics-informed neural networks}},\ }\href@noop {}
  {\  (\bibinfo {year} {2026})},\ \Eprint {https://arxiv.org/abs/2604.22352}
  {arXiv:2604.22352 [nucl-th]} \BibitemShut {NoStop}%
\bibitem [{\citenamefont {Shah}\ \emph
  {et~al.}(2026{\natexlab{b}})\citenamefont {Shah}, \citenamefont {Gyure},
  \citenamefont {Leon}, \citenamefont {Di~Clemente}, \citenamefont {Hippert},
  \citenamefont {Ratti},\ and\ \citenamefont {Vovchenko}}]{Shah:2026mzu}%
  \BibitemOpen
  \bibfield  {author} {\bibinfo {author} {\bibfnamefont {H.}~\bibnamefont
  {Shah}}, \bibinfo {author} {\bibfnamefont {T.}~\bibnamefont {Gyure}},
  \bibinfo {author} {\bibfnamefont {A.}~\bibnamefont {Leon}}, \bibinfo {author}
  {\bibfnamefont {F.}~\bibnamefont {Di~Clemente}}, \bibinfo {author}
  {\bibfnamefont {M.}~\bibnamefont {Hippert}}, \bibinfo {author} {\bibfnamefont
  {C.}~\bibnamefont {Ratti}},\ and\ \bibinfo {author} {\bibfnamefont
  {V.}~\bibnamefont {Vovchenko}},\ }\bibfield  {title} {\bibinfo {title} {{QCD
  critical surface from constant entropy contours}},\ }\href@noop {} {\
  (\bibinfo {year} {2026}{\natexlab{b}})},\ \Eprint
  {https://arxiv.org/abs/2606.28282} {arXiv:2606.28282 [nucl-th]} \BibitemShut
  {NoStop}%
\bibitem [{\citenamefont {Di~Clemente}\ \emph {et~al.}(2026)\citenamefont
  {Di~Clemente}, \citenamefont {Garella}, \citenamefont {Jahan}, \citenamefont
  {Kahangirwe}, \citenamefont {Karthein}, \citenamefont {Noronha-Hostler},
  \citenamefont {Ratti},\ and\ \citenamefont {Stephanov}}]{DiClemente:2026hne}%
  \BibitemOpen
  \bibfield  {author} {\bibinfo {author} {\bibfnamefont {F.}~\bibnamefont
  {Di~Clemente}}, \bibinfo {author} {\bibfnamefont {P.}~\bibnamefont
  {Garella}}, \bibinfo {author} {\bibfnamefont {J.}~\bibnamefont {Jahan}},
  \bibinfo {author} {\bibfnamefont {M.}~\bibnamefont {Kahangirwe}}, \bibinfo
  {author} {\bibfnamefont {J.~M.}\ \bibnamefont {Karthein}}, \bibinfo {author}
  {\bibfnamefont {J.}~\bibnamefont {Noronha-Hostler}}, \bibinfo {author}
  {\bibfnamefont {C.}~\bibnamefont {Ratti}},\ and\ \bibinfo {author}
  {\bibfnamefont {M.}~\bibnamefont {Stephanov}},\ }\bibfield  {title} {\bibinfo
  {title} {{A 4D $T^\prime$-expanded lattice QCD equation of state with a
  multi-dimensional 3D-Ising-type critical contribution}},\ }\href@noop {} {\
  (\bibinfo {year} {2026})},\ \Eprint {https://arxiv.org/abs/2610.18830}
  {arXiv:2610.18830 [nucl-th]} \BibitemShut {NoStop}%
\bibitem [{\citenamefont {Gyure}\ \emph {et~al.}(2026)\citenamefont {Gyure},
  \citenamefont {Shah}, \citenamefont {Formaggio}, \citenamefont {Di~Clemente},
  \citenamefont {Hippert}, \citenamefont {Ratti},\ and\ \citenamefont
  {Vovchenko}}]{Gyure:2026stu}%
  \BibitemOpen
  \bibfield  {author} {\bibinfo {author} {\bibfnamefont {T.}~\bibnamefont
  {Gyure}}, \bibinfo {author} {\bibfnamefont {H.}~\bibnamefont {Shah}},
  \bibinfo {author} {\bibfnamefont {L.}~\bibnamefont {Formaggio}}, \bibinfo
  {author} {\bibfnamefont {F.}~\bibnamefont {Di~Clemente}}, \bibinfo {author}
  {\bibfnamefont {M.}~\bibnamefont {Hippert}}, \bibinfo {author} {\bibfnamefont
  {C.}~\bibnamefont {Ratti}},\ and\ \bibinfo {author} {\bibfnamefont
  {V.}~\bibnamefont {Vovchenko}},\ }\bibfield  {title} {\bibinfo {title}
  {{Four-dimensional QCD equation of state with a critical surface from
  contours of constant entropy density}},\ }\href@noop {} {\  (\bibinfo {year}
  {2026})},\ \Eprint {https://arxiv.org/abs/2610.20806} {arXiv:2610.20806
  [nucl-th]} \BibitemShut {NoStop}%
\bibitem [{\citenamefont {Jahan}\ \emph {et~al.}(2026)\citenamefont {Jahan}
  \emph {et~al.}}]{Jahan:2026hvs}%
  \BibitemOpen
  \bibfield  {author} {\bibinfo {author} {\bibfnamefont {J.}~\bibnamefont
  {Jahan}} \emph {et~al.},\ }\bibfield  {title} {\bibinfo {title} {{Studying
  the QCD Matter produced in Heavy-Ion Collisions using the MUSES Calculation
  Engine}},\ }\href@noop {} {\  (\bibinfo {year} {2026})},\ \Eprint
  {https://arxiv.org/abs/2606.26326} {arXiv:2606.26326 [nucl-th]} \BibitemShut
  {NoStop}%
\bibitem [{\citenamefont {Berges}\ and\ \citenamefont
  {Rajagopal}(1999)}]{Berges:1998rc}%
  \BibitemOpen
  \bibfield  {author} {\bibinfo {author} {\bibfnamefont {J.}~\bibnamefont
  {Berges}}\ and\ \bibinfo {author} {\bibfnamefont {K.}~\bibnamefont
  {Rajagopal}},\ }\bibfield  {title} {\bibinfo {title} {{Color
  superconductivity and chiral symmetry restoration at nonzero baryon density
  and temperature}},\ }\href {https://doi.org/10.1016/S0550-3213(98)00620-8}
  {\bibfield  {journal} {\bibinfo  {journal} {Nucl. Phys. B}\ }\textbf
  {\bibinfo {volume} {538}},\ \bibinfo {pages} {215} (\bibinfo {year}
  {1999})},\ \Eprint {https://arxiv.org/abs/hep-ph/9804233}
  {arXiv:hep-ph/9804233} \BibitemShut {NoStop}%
\bibitem [{\citenamefont {Halasz}\ \emph {et~al.}(1998)\citenamefont {Halasz},
  \citenamefont {Jackson}, \citenamefont {Shrock}, \citenamefont {Stephanov},\
  and\ \citenamefont {Verbaarschot}}]{Halasz:1998qr}%
  \BibitemOpen
  \bibfield  {author} {\bibinfo {author} {\bibfnamefont {A.~M.}\ \bibnamefont
  {Halasz}}, \bibinfo {author} {\bibfnamefont {A.}~\bibnamefont {Jackson}},
  \bibinfo {author} {\bibfnamefont {R.}~\bibnamefont {Shrock}}, \bibinfo
  {author} {\bibfnamefont {M.~A.}\ \bibnamefont {Stephanov}},\ and\ \bibinfo
  {author} {\bibfnamefont {J.}~\bibnamefont {Verbaarschot}},\ }\bibfield
  {title} {\bibinfo {title} {{On the phase diagram of QCD}},\ }\href
  {https://doi.org/10.1103/PhysRevD.58.096007} {\bibfield  {journal} {\bibinfo
  {journal} {Phys. Rev. D}\ }\textbf {\bibinfo {volume} {58}},\ \bibinfo
  {pages} {096007} (\bibinfo {year} {1998})},\ \Eprint
  {https://arxiv.org/abs/hep-ph/9804290} {arXiv:hep-ph/9804290} \BibitemShut
  {NoStop}%
\bibitem [{\citenamefont {Nonaka}\ and\ \citenamefont
  {Asakawa}(2005)}]{Nonaka:2004pg}%
  \BibitemOpen
  \bibfield  {author} {\bibinfo {author} {\bibfnamefont {C.}~\bibnamefont
  {Nonaka}}\ and\ \bibinfo {author} {\bibfnamefont {M.}~\bibnamefont
  {Asakawa}},\ }\bibfield  {title} {\bibinfo {title} {{Hydrodynamical evolution
  near the QCD critical end point}},\ }\href
  {https://doi.org/10.1103/PhysRevC.71.044904} {\bibfield  {journal} {\bibinfo
  {journal} {Phys. Rev. C}\ }\textbf {\bibinfo {volume} {71}},\ \bibinfo
  {pages} {044904} (\bibinfo {year} {2005})},\ \Eprint
  {https://arxiv.org/abs/nucl-th/0410078} {arXiv:nucl-th/0410078} \BibitemShut
  {NoStop}%
\bibitem [{\citenamefont {Parotto}\ \emph {et~al.}(2020)\citenamefont
  {Parotto}, \citenamefont {Bluhm}, \citenamefont {Mroczek}, \citenamefont
  {Nahrgang}, \citenamefont {Noronha-Hostler}, \citenamefont {Rajagopal},
  \citenamefont {Ratti}, \citenamefont {Sch\"afer},\ and\ \citenamefont
  {Stephanov}}]{Parotto:2018pwx}%
  \BibitemOpen
  \bibfield  {author} {\bibinfo {author} {\bibfnamefont {P.}~\bibnamefont
  {Parotto}}, \bibinfo {author} {\bibfnamefont {M.}~\bibnamefont {Bluhm}},
  \bibinfo {author} {\bibfnamefont {D.}~\bibnamefont {Mroczek}}, \bibinfo
  {author} {\bibfnamefont {M.}~\bibnamefont {Nahrgang}}, \bibinfo {author}
  {\bibfnamefont {J.}~\bibnamefont {Noronha-Hostler}}, \bibinfo {author}
  {\bibfnamefont {K.}~\bibnamefont {Rajagopal}}, \bibinfo {author}
  {\bibfnamefont {C.}~\bibnamefont {Ratti}}, \bibinfo {author} {\bibfnamefont
  {T.}~\bibnamefont {Sch\"afer}},\ and\ \bibinfo {author} {\bibfnamefont
  {M.}~\bibnamefont {Stephanov}},\ }\bibfield  {title} {\bibinfo {title} {{QCD
  equation of state matched to lattice data and exhibiting a critical point
  singularity}},\ }\href {https://doi.org/10.1103/PhysRevC.101.034901}
  {\bibfield  {journal} {\bibinfo  {journal} {Phys. Rev. C}\ }\textbf {\bibinfo
  {volume} {101}},\ \bibinfo {pages} {034901} (\bibinfo {year} {2020})},\
  \Eprint {https://arxiv.org/abs/1805.05249} {arXiv:1805.05249 [hep-ph]}
  \BibitemShut {NoStop}%
\bibitem [{\citenamefont {Kapusta}\ \emph {et~al.}(2022)\citenamefont
  {Kapusta}, \citenamefont {Welle},\ and\ \citenamefont
  {Plumberg}}]{Kapusta:2021oco}%
  \BibitemOpen
  \bibfield  {author} {\bibinfo {author} {\bibfnamefont {J.}~\bibnamefont
  {Kapusta}}, \bibinfo {author} {\bibfnamefont {T.}~\bibnamefont {Welle}},\
  and\ \bibinfo {author} {\bibfnamefont {C.}~\bibnamefont {Plumberg}},\
  }\bibfield  {title} {\bibinfo {title} {{Embedding a Critical Point in a
  Hadron to Quark{\textendash}Gluon Crossover Equation of State}},\ }\href
  {https://doi.org/10.5506/APhysPolBSupp.16.1-A46} {\bibfield  {journal}
  {\bibinfo  {journal} {Phys. Rev. C}\ }\textbf {\bibinfo {volume} {106}},\
  \bibinfo {pages} {014909} (\bibinfo {year} {2022})},\ \Eprint
  {https://arxiv.org/abs/2112.07563} {arXiv:2112.07563 [nucl-th]} \BibitemShut
  {NoStop}%
\bibitem [{\citenamefont {Mroczek}\ \emph {et~al.}(2023)\citenamefont
  {Mroczek}, \citenamefont {Hjorth-Jensen}, \citenamefont {Noronha-Hostler},
  \citenamefont {Parotto}, \citenamefont {Ratti},\ and\ \citenamefont
  {Vilalta}}]{Mroczek:2022oga}%
  \BibitemOpen
  \bibfield  {author} {\bibinfo {author} {\bibfnamefont {D.}~\bibnamefont
  {Mroczek}}, \bibinfo {author} {\bibfnamefont {M.}~\bibnamefont
  {Hjorth-Jensen}}, \bibinfo {author} {\bibfnamefont {J.}~\bibnamefont
  {Noronha-Hostler}}, \bibinfo {author} {\bibfnamefont {P.}~\bibnamefont
  {Parotto}}, \bibinfo {author} {\bibfnamefont {C.}~\bibnamefont {Ratti}},\
  and\ \bibinfo {author} {\bibfnamefont {R.}~\bibnamefont {Vilalta}},\
  }\bibfield  {title} {\bibinfo {title} {{Mapping out the thermodynamic
  stability of a QCD equation~of state with a critical point using active
  learning}},\ }\href {https://doi.org/10.1103/PhysRevC.107.054911} {\bibfield
  {journal} {\bibinfo  {journal} {Phys. Rev. C}\ }\textbf {\bibinfo {volume}
  {107}},\ \bibinfo {pages} {054911} (\bibinfo {year} {2023})},\ \Eprint
  {https://arxiv.org/abs/2203.13876} {arXiv:2203.13876 [nucl-th]} \BibitemShut
  {NoStop}%
\bibitem [{\citenamefont {Kahangirwe}\ \emph {et~al.}(2024)\citenamefont
  {Kahangirwe}, \citenamefont {Bass}, \citenamefont {Bratkovskaya},
  \citenamefont {Jahan}, \citenamefont {Moreau}, \citenamefont {Parotto},
  \citenamefont {Price}, \citenamefont {Ratti}, \citenamefont {Soloveva},\ and\
  \citenamefont {Stephanov}}]{Kahangirwe:2024cny}%
  \BibitemOpen
  \bibfield  {author} {\bibinfo {author} {\bibfnamefont {M.}~\bibnamefont
  {Kahangirwe}}, \bibinfo {author} {\bibfnamefont {S.~A.}\ \bibnamefont
  {Bass}}, \bibinfo {author} {\bibfnamefont {E.}~\bibnamefont {Bratkovskaya}},
  \bibinfo {author} {\bibfnamefont {J.}~\bibnamefont {Jahan}}, \bibinfo
  {author} {\bibfnamefont {P.}~\bibnamefont {Moreau}}, \bibinfo {author}
  {\bibfnamefont {P.}~\bibnamefont {Parotto}}, \bibinfo {author} {\bibfnamefont
  {D.}~\bibnamefont {Price}}, \bibinfo {author} {\bibfnamefont
  {C.}~\bibnamefont {Ratti}}, \bibinfo {author} {\bibfnamefont
  {O.}~\bibnamefont {Soloveva}},\ and\ \bibinfo {author} {\bibfnamefont
  {M.}~\bibnamefont {Stephanov}},\ }\bibfield  {title} {\bibinfo {title}
  {{Finite density QCD equation of state: Critical point and lattice-based T'
  expansion}},\ }\href {https://doi.org/10.1103/PhysRevD.109.094046} {\bibfield
   {journal} {\bibinfo  {journal} {Phys. Rev. D}\ }\textbf {\bibinfo {volume}
  {109}},\ \bibinfo {pages} {094046} (\bibinfo {year} {2024})},\ \Eprint
  {https://arxiv.org/abs/2402.08636} {arXiv:2402.08636 [nucl-th]} \BibitemShut
  {NoStop}%
\bibitem [{\citenamefont {Karthein}\ \emph {et~al.}(2025)\citenamefont
  {Karthein}, \citenamefont {Koch},\ and\ \citenamefont
  {Ratti}}]{Karthein:2024zvs}%
  \BibitemOpen
  \bibfield  {author} {\bibinfo {author} {\bibfnamefont {J.~M.}\ \bibnamefont
  {Karthein}}, \bibinfo {author} {\bibfnamefont {V.}~\bibnamefont {Koch}},\
  and\ \bibinfo {author} {\bibfnamefont {C.}~\bibnamefont {Ratti}},\ }\bibfield
   {title} {\bibinfo {title} {{Description of the first order phase transition
  region of an equation of state for QCD with a critical point}},\ }\href
  {https://doi.org/10.1103/PhysRevD.111.034013} {\bibfield  {journal} {\bibinfo
   {journal} {Phys. Rev. D}\ }\textbf {\bibinfo {volume} {111}},\ \bibinfo
  {pages} {034013} (\bibinfo {year} {2025})},\ \Eprint
  {https://arxiv.org/abs/2409.13961} {arXiv:2409.13961 [nucl-th]} \BibitemShut
  {NoStop}%
\bibitem [{\citenamefont {Tanabashi}\ \emph {et~al.}(2018)\citenamefont
  {Tanabashi} \emph {et~al.}}]{Tanabashi:2018oca}%
  \BibitemOpen
  \bibfield  {author} {\bibinfo {author} {\bibfnamefont {M.}~\bibnamefont
  {Tanabashi}} \emph {et~al.} (\bibinfo {collaboration} {Particle Data
  Group}),\ }\bibfield  {title} {\bibinfo {title} {{Review of Particle
  Physics}},\ }\href {https://doi.org/10.1103/PhysRevD.98.030001} {\bibfield
  {journal} {\bibinfo  {journal} {Phys. Rev. D}\ }\textbf {\bibinfo {volume}
  {98}},\ \bibinfo {pages} {030001} (\bibinfo {year} {2018})}\BibitemShut
  {NoStop}%
\bibitem [{\citenamefont {Bazavov}\ \emph {et~al.}(2019)\citenamefont {Bazavov}
  \emph {et~al.}}]{HotQCD:2018pds}%
  \BibitemOpen
  \bibfield  {author} {\bibinfo {author} {\bibfnamefont {A.}~\bibnamefont
  {Bazavov}} \emph {et~al.} (\bibinfo {collaboration} {HotQCD}),\ }\bibfield
  {title} {\bibinfo {title} {{Chiral crossover in QCD at zero and non-zero
  chemical potentials}},\ }\href
  {https://doi.org/10.1016/j.physletb.2019.05.013} {\bibfield  {journal}
  {\bibinfo  {journal} {Phys. Lett. B}\ }\textbf {\bibinfo {volume} {795}},\
  \bibinfo {pages} {15} (\bibinfo {year} {2019})},\ \Eprint
  {https://arxiv.org/abs/1812.08235} {arXiv:1812.08235 [hep-lat]} \BibitemShut
  {NoStop}%
\bibitem [{\citenamefont {Schofield}(1969)}]{Schofield:1969zzac}%
  \BibitemOpen
  \bibfield  {author} {\bibinfo {author} {\bibfnamefont {P.}~\bibnamefont
  {Schofield}},\ }\bibfield  {title} {\bibinfo {title} {{Parametric
  Representation of the Equation of State Near A Critical Point}},\ }\href
  {https://doi.org/10.1103/PhysRevLett.22.606} {\bibfield  {journal} {\bibinfo
  {journal} {Phys. Rev. Lett.}\ }\textbf {\bibinfo {volume} {22}},\ \bibinfo
  {pages} {606} (\bibinfo {year} {1969})}\BibitemShut {NoStop}%
\bibitem [{\citenamefont {Guida}\ and\ \citenamefont
  {Zinn-Justin}(1997)}]{Guida:1996ep}%
  \BibitemOpen
  \bibfield  {author} {\bibinfo {author} {\bibfnamefont {R.}~\bibnamefont
  {Guida}}\ and\ \bibinfo {author} {\bibfnamefont {J.}~\bibnamefont
  {Zinn-Justin}},\ }\bibfield  {title} {\bibinfo {title} {{3-D Ising model: The
  Scaling equation of state}},\ }\href
  {https://doi.org/10.1016/S0550-3213(96)00704-3} {\bibfield  {journal}
  {\bibinfo  {journal} {Nucl. Phys. B}\ }\textbf {\bibinfo {volume} {489}},\
  \bibinfo {pages} {626} (\bibinfo {year} {1997})},\ \Eprint
  {https://arxiv.org/abs/hep-th/9610223} {arXiv:hep-th/9610223} \BibitemShut
  {NoStop}%
\bibitem [{\citenamefont {Dore}\ \emph {et~al.}(2022)\citenamefont {Dore},
  \citenamefont {Karthein}, \citenamefont {Long}, \citenamefont {Mroczek},
  \citenamefont {Noronha-Hostler}, \citenamefont {Parotto}, \citenamefont
  {Ratti},\ and\ \citenamefont {Yamauchi}}]{Dore:2022qyz}%
  \BibitemOpen
  \bibfield  {author} {\bibinfo {author} {\bibfnamefont {T.}~\bibnamefont
  {Dore}}, \bibinfo {author} {\bibfnamefont {J.~M.}\ \bibnamefont {Karthein}},
  \bibinfo {author} {\bibfnamefont {I.}~\bibnamefont {Long}}, \bibinfo {author}
  {\bibfnamefont {D.}~\bibnamefont {Mroczek}}, \bibinfo {author} {\bibfnamefont
  {J.}~\bibnamefont {Noronha-Hostler}}, \bibinfo {author} {\bibfnamefont
  {P.}~\bibnamefont {Parotto}}, \bibinfo {author} {\bibfnamefont
  {C.}~\bibnamefont {Ratti}},\ and\ \bibinfo {author} {\bibfnamefont
  {Y.}~\bibnamefont {Yamauchi}},\ }\bibfield  {title} {\bibinfo {title}
  {{Critical lensing and kurtosis near a critical point in the QCD phase
  diagram in and out of equilibrium}},\ }\href
  {https://doi.org/10.1103/PhysRevD.106.094024} {\bibfield  {journal} {\bibinfo
   {journal} {Phys. Rev. D}\ }\textbf {\bibinfo {volume} {106}},\ \bibinfo
  {pages} {094024} (\bibinfo {year} {2022})},\ \Eprint
  {https://arxiv.org/abs/2207.04086} {arXiv:2207.04086 [nucl-th]} \BibitemShut
  {NoStop}%
\bibitem [{\citenamefont {Pradeep}\ \emph {et~al.}(2024)\citenamefont
  {Pradeep}, \citenamefont {Sogabe}, \citenamefont {Stephanov},\ and\
  \citenamefont {Yee}}]{Pradeep:2024cca}%
  \BibitemOpen
  \bibfield  {author} {\bibinfo {author} {\bibfnamefont {M.~S.}\ \bibnamefont
  {Pradeep}}, \bibinfo {author} {\bibfnamefont {N.}~\bibnamefont {Sogabe}},
  \bibinfo {author} {\bibfnamefont {M.}~\bibnamefont {Stephanov}},\ and\
  \bibinfo {author} {\bibfnamefont {H.-U.}\ \bibnamefont {Yee}},\ }\bibfield
  {title} {\bibinfo {title} {{Nonmonotonic specific entropy on the transition
  line near the QCD critical point}},\ }\href
  {https://doi.org/10.1103/PhysRevC.109.064905} {\bibfield  {journal} {\bibinfo
   {journal} {Phys. Rev. C}\ }\textbf {\bibinfo {volume} {109}},\ \bibinfo
  {pages} {064905} (\bibinfo {year} {2024})},\ \Eprint
  {https://arxiv.org/abs/2402.09519} {arXiv:2402.09519 [nucl-th]} \BibitemShut
  {NoStop}%
\bibitem [{\citenamefont {Guenther}\ \emph {et~al.}(2017)\citenamefont
  {Guenther}, \citenamefont {Bellwied}, \citenamefont {Borsanyi}, \citenamefont
  {Fodor}, \citenamefont {Katz}, \citenamefont {Pasztor}, \citenamefont
  {Ratti},\ and\ \citenamefont {Szab\'o}}]{Gunther:2016vcp}%
  \BibitemOpen
  \bibfield  {author} {\bibinfo {author} {\bibfnamefont {J.}~\bibnamefont
  {Guenther}}, \bibinfo {author} {\bibfnamefont {R.}~\bibnamefont {Bellwied}},
  \bibinfo {author} {\bibfnamefont {S.}~\bibnamefont {Borsanyi}}, \bibinfo
  {author} {\bibfnamefont {Z.}~\bibnamefont {Fodor}}, \bibinfo {author}
  {\bibfnamefont {S.}~\bibnamefont {Katz}}, \bibinfo {author} {\bibfnamefont
  {A.}~\bibnamefont {Pasztor}}, \bibinfo {author} {\bibfnamefont
  {C.}~\bibnamefont {Ratti}},\ and\ \bibinfo {author} {\bibfnamefont
  {K.}~\bibnamefont {Szab\'o}},\ }\bibfield  {title} {\bibinfo {title} {{The
  QCD equation of state at finite density from analytical continuation}},\
  }\href {https://doi.org/10.1016/j.nuclphysa.2017.05.044} {\bibfield
  {journal} {\bibinfo  {journal} {Nucl. Phys. A}\ }\textbf {\bibinfo {volume}
  {967}},\ \bibinfo {pages} {720} (\bibinfo {year} {2017})},\ \Eprint
  {https://arxiv.org/abs/1607.02493} {arXiv:1607.02493 [hep-lat]} \BibitemShut
  {NoStop}%
\bibitem [{\citenamefont {Hempel}\ \emph {et~al.}(2013)\citenamefont {Hempel},
  \citenamefont {Dexheimer}, \citenamefont {Schramm},\ and\ \citenamefont
  {Iosilevskiy}}]{Hempel:2013tfa}%
  \BibitemOpen
  \bibfield  {author} {\bibinfo {author} {\bibfnamefont {M.}~\bibnamefont
  {Hempel}}, \bibinfo {author} {\bibfnamefont {V.}~\bibnamefont {Dexheimer}},
  \bibinfo {author} {\bibfnamefont {S.}~\bibnamefont {Schramm}},\ and\ \bibinfo
  {author} {\bibfnamefont {I.}~\bibnamefont {Iosilevskiy}},\ }\bibfield
  {title} {\bibinfo {title} {{Noncongruence of the nuclear liquid-gas and
  deconfinement phase transitions}},\ }\href
  {https://doi.org/10.1103/PhysRevC.88.014906} {\bibfield  {journal} {\bibinfo
  {journal} {Phys. Rev. C}\ }\textbf {\bibinfo {volume} {88}},\ \bibinfo
  {pages} {014906} (\bibinfo {year} {2013})},\ \Eprint
  {https://arxiv.org/abs/1302.2835} {arXiv:1302.2835 [nucl-th]} \BibitemShut
  {NoStop}%
\bibitem [{\citenamefont {Monnai}\ \emph {et~al.}(2026)\citenamefont {Monnai},
  \citenamefont {Pihan}, \citenamefont {Schenke},\ and\ \citenamefont
  {Shen}}]{Monnai:2026fkp}%
  \BibitemOpen
  \bibfield  {author} {\bibinfo {author} {\bibfnamefont {A.}~\bibnamefont
  {Monnai}}, \bibinfo {author} {\bibfnamefont {G.}~\bibnamefont {Pihan}},
  \bibinfo {author} {\bibfnamefont {B.}~\bibnamefont {Schenke}},\ and\ \bibinfo
  {author} {\bibfnamefont {C.}~\bibnamefont {Shen}},\ }\bibfield  {title}
  {\bibinfo {title} {{Signatures of QCD conductivities in heavy-ion
  collisions}},\ }\href {https://doi.org/10.1103/tbxt-j97w} {\bibfield
  {journal} {\bibinfo  {journal} {Phys. Rev. C}\ }\textbf {\bibinfo {volume}
  {113}},\ \bibinfo {pages} {054905} (\bibinfo {year} {2026})},\ \Eprint
  {https://arxiv.org/abs/2601.12384} {arXiv:2601.12384 [nucl-th]} \BibitemShut
  {NoStop}%
\bibitem [{\citenamefont {Karpenko}\ \emph {et~al.}(2015)\citenamefont
  {Karpenko}, \citenamefont {Huovinen}, \citenamefont {Petersen},\ and\
  \citenamefont {Bleicher}}]{Karpenko:2015xea}%
  \BibitemOpen
  \bibfield  {author} {\bibinfo {author} {\bibfnamefont {I.}~\bibnamefont
  {Karpenko}}, \bibinfo {author} {\bibfnamefont {P.}~\bibnamefont {Huovinen}},
  \bibinfo {author} {\bibfnamefont {H.}~\bibnamefont {Petersen}},\ and\
  \bibinfo {author} {\bibfnamefont {M.}~\bibnamefont {Bleicher}},\ }\bibfield
  {title} {\bibinfo {title} {{Estimation of the shear viscosity at finite
  net-baryon density from $A+A$ collision data at $\sqrt{s_\mathrm{NN}} =
  7.7-200$ GeV}},\ }\href {https://doi.org/10.1103/PhysRevC.91.064901}
  {\bibfield  {journal} {\bibinfo  {journal} {Phys. Rev. C}\ }\textbf {\bibinfo
  {volume} {91}},\ \bibinfo {pages} {064901} (\bibinfo {year} {2015})},\
  \Eprint {https://arxiv.org/abs/1502.01978} {arXiv:1502.01978 [nucl-th]}
  \BibitemShut {NoStop}%
\bibitem [{\citenamefont {Shen}\ and\ \citenamefont
  {Schenke}(2018)}]{Shen:2017bsr}%
  \BibitemOpen
  \bibfield  {author} {\bibinfo {author} {\bibfnamefont {C.}~\bibnamefont
  {Shen}}\ and\ \bibinfo {author} {\bibfnamefont {B.}~\bibnamefont {Schenke}},\
  }\bibfield  {title} {\bibinfo {title} {{Dynamical initial state model for
  relativistic heavy-ion collisions}},\ }\href
  {https://doi.org/10.1103/PhysRevC.97.024907} {\bibfield  {journal} {\bibinfo
  {journal} {Phys. Rev. C}\ }\textbf {\bibinfo {volume} {97}},\ \bibinfo
  {pages} {024907} (\bibinfo {year} {2018})},\ \Eprint
  {https://arxiv.org/abs/1710.00881} {arXiv:1710.00881 [nucl-th]} \BibitemShut
  {NoStop}%
\bibitem [{\citenamefont {Adamczyk}\ \emph {et~al.}(2017)\citenamefont
  {Adamczyk} \emph {et~al.}}]{STAR:2017sal}%
  \BibitemOpen
  \bibfield  {author} {\bibinfo {author} {\bibfnamefont {L.}~\bibnamefont
  {Adamczyk}} \emph {et~al.} (\bibinfo {collaboration} {STAR}),\ }\bibfield
  {title} {\bibinfo {title} {{Bulk Properties of the Medium Produced in
  Relativistic Heavy-Ion Collisions from the Beam Energy Scan Program}},\
  }\href {https://doi.org/10.1103/PhysRevC.96.044904} {\bibfield  {journal}
  {\bibinfo  {journal} {Phys. Rev. C}\ }\textbf {\bibinfo {volume} {96}},\
  \bibinfo {pages} {044904} (\bibinfo {year} {2017})},\ \Eprint
  {https://arxiv.org/abs/1701.07065} {arXiv:1701.07065 [nucl-ex]} \BibitemShut
  {NoStop}%
\bibitem [{\citenamefont {Alt}\ \emph {et~al.}(2006)\citenamefont {Alt} \emph
  {et~al.}}]{NA49:2006gaj}%
  \BibitemOpen
  \bibfield  {author} {\bibinfo {author} {\bibfnamefont {C.}~\bibnamefont
  {Alt}} \emph {et~al.} (\bibinfo {collaboration} {NA49}),\ }\bibfield  {title}
  {\bibinfo {title} {{Energy and centrality dependence of anti-p and p
  production and the anti-Lambda/anti-p ratio in Pb+Pb collisions between
  20/A-GeV and 158/A-Gev}},\ }\href
  {https://doi.org/10.1103/PhysRevC.73.044910} {\bibfield  {journal} {\bibinfo
  {journal} {Phys. Rev. C}\ }\textbf {\bibinfo {volume} {73}},\ \bibinfo
  {pages} {044910} (\bibinfo {year} {2006})}\BibitemShut {NoStop}%
\bibitem [{\citenamefont {Alt}\ \emph {et~al.}(2008)\citenamefont {Alt} \emph
  {et~al.}}]{NA49:2007stj}%
  \BibitemOpen
  \bibfield  {author} {\bibinfo {author} {\bibfnamefont {C.}~\bibnamefont
  {Alt}} \emph {et~al.} (\bibinfo {collaboration} {NA49}),\ }\bibfield  {title}
  {\bibinfo {title} {{Pion and kaon production in central Pb + Pb collisions at
  20-A and 30-A-GeV: Evidence for the onset of deconfinement}},\ }\href
  {https://doi.org/10.1103/PhysRevC.77.024903} {\bibfield  {journal} {\bibinfo
  {journal} {Phys. Rev. C}\ }\textbf {\bibinfo {volume} {77}},\ \bibinfo
  {pages} {024903} (\bibinfo {year} {2008})},\ \Eprint
  {https://arxiv.org/abs/0710.0118} {arXiv:0710.0118 [nucl-ex]} \BibitemShut
  {NoStop}%
\bibitem [{\citenamefont {Cooper}\ and\ \citenamefont
  {Frye}(1974)}]{Cooper:1974mv}%
  \BibitemOpen
  \bibfield  {author} {\bibinfo {author} {\bibfnamefont {F.}~\bibnamefont
  {Cooper}}\ and\ \bibinfo {author} {\bibfnamefont {G.}~\bibnamefont {Frye}},\
  }\bibfield  {title} {\bibinfo {title} {{Comment on the Single Particle
  Distribution in the Hydrodynamic and Statistical Thermodynamic Models of
  Multiparticle Production}},\ }\href {https://doi.org/10.1103/PhysRevD.10.186}
  {\bibfield  {journal} {\bibinfo  {journal} {Phys. Rev. D}\ }\textbf {\bibinfo
  {volume} {10}},\ \bibinfo {pages} {186} (\bibinfo {year} {1974})}\BibitemShut
  {NoStop}%
\bibitem [{\citenamefont {Sollfrank}\ \emph {et~al.}(1990)\citenamefont
  {Sollfrank}, \citenamefont {Koch},\ and\ \citenamefont
  {Heinz}}]{Sollfrank:1990qz}%
  \BibitemOpen
  \bibfield  {author} {\bibinfo {author} {\bibfnamefont {J.}~\bibnamefont
  {Sollfrank}}, \bibinfo {author} {\bibfnamefont {P.}~\bibnamefont {Koch}},\
  and\ \bibinfo {author} {\bibfnamefont {U.~W.}\ \bibnamefont {Heinz}},\
  }\bibfield  {title} {\bibinfo {title} {{The Influence of resonance decays on
  the P(t) spectra from heavy ion collisions}},\ }\href
  {https://doi.org/10.1016/0370-2693(90)90870-C} {\bibfield  {journal}
  {\bibinfo  {journal} {Phys. Lett. B}\ }\textbf {\bibinfo {volume} {252}},\
  \bibinfo {pages} {256} (\bibinfo {year} {1990})}\BibitemShut {NoStop}%
\bibitem [{\citenamefont {Hung}\ and\ \citenamefont
  {Shuryak}(1995)}]{Hung:1994eq}%
  \BibitemOpen
  \bibfield  {author} {\bibinfo {author} {\bibfnamefont {C.~M.}\ \bibnamefont
  {Hung}}\ and\ \bibinfo {author} {\bibfnamefont {E.~V.}\ \bibnamefont
  {Shuryak}},\ }\bibfield  {title} {\bibinfo {title} {{Hydrodynamics near the
  QCD phase transition: Looking for the longest lived fireball}},\ }\href
  {https://doi.org/10.1103/PhysRevLett.75.4003} {\bibfield  {journal} {\bibinfo
   {journal} {Phys. Rev. Lett.}\ }\textbf {\bibinfo {volume} {75}},\ \bibinfo
  {pages} {4003} (\bibinfo {year} {1995})},\ \Eprint
  {https://arxiv.org/abs/hep-ph/9412360} {arXiv:hep-ph/9412360} \BibitemShut
  {NoStop}%
\bibitem [{\citenamefont {Ivanov}(2013)}]{Ivanov:2012bh}%
  \BibitemOpen
  \bibfield  {author} {\bibinfo {author} {\bibfnamefont {Y.~B.}\ \bibnamefont
  {Ivanov}},\ }\bibfield  {title} {\bibinfo {title} {{Baryon Stopping as a
  Probe of Deconfinement Onset in Relativistic Heavy-Ion Collisions}},\ }\href
  {https://doi.org/10.1016/j.physletb.2013.02.038} {\bibfield  {journal}
  {\bibinfo  {journal} {Phys. Lett. B}\ }\textbf {\bibinfo {volume} {721}},\
  \bibinfo {pages} {123} (\bibinfo {year} {2013})},\ \Eprint
  {https://arxiv.org/abs/1211.2579} {arXiv:1211.2579 [hep-ph]} \BibitemShut
  {NoStop}%
\bibitem [{\citenamefont {Pihan}\ \emph {et~al.}(2024)\citenamefont {Pihan},
  \citenamefont {Monnai}, \citenamefont {Schenke},\ and\ \citenamefont
  {Shen}}]{Pihan:2024lxw}%
  \BibitemOpen
  \bibfield  {author} {\bibinfo {author} {\bibfnamefont {G.}~\bibnamefont
  {Pihan}}, \bibinfo {author} {\bibfnamefont {A.}~\bibnamefont {Monnai}},
  \bibinfo {author} {\bibfnamefont {B.}~\bibnamefont {Schenke}},\ and\ \bibinfo
  {author} {\bibfnamefont {C.}~\bibnamefont {Shen}},\ }\bibfield  {title}
  {\bibinfo {title} {{Unveiling Baryon Charge Carriers through Charge Stopping
  in Isobar Collisions}},\ }\href
  {https://doi.org/10.1103/PhysRevLett.133.182301} {\bibfield  {journal}
  {\bibinfo  {journal} {Phys. Rev. Lett.}\ }\textbf {\bibinfo {volume} {133}},\
  \bibinfo {pages} {182301} (\bibinfo {year} {2024})},\ \Eprint
  {https://arxiv.org/abs/2405.19439} {arXiv:2405.19439 [nucl-th]} \BibitemShut
  {NoStop}%
\bibitem [{\citenamefont {Pihan}\ \emph {et~al.}(2026)\citenamefont {Pihan},
  \citenamefont {Monnai}, \citenamefont {Schenke},\ and\ \citenamefont
  {Shen}}]{Pihan:2025pep}%
  \BibitemOpen
  \bibfield  {author} {\bibinfo {author} {\bibfnamefont {G.}~\bibnamefont
  {Pihan}}, \bibinfo {author} {\bibfnamefont {A.}~\bibnamefont {Monnai}},
  \bibinfo {author} {\bibfnamefont {B.}~\bibnamefont {Schenke}},\ and\ \bibinfo
  {author} {\bibfnamefont {C.}~\bibnamefont {Shen}},\ }\bibfield  {title}
  {\bibinfo {title} {{Neutron skin from conserved charge measurements at
  collider experiments}},\ }\href
  {https://doi.org/10.1016/j.physletb.2026.141044} {\bibfield  {journal}
  {\bibinfo  {journal} {Phys. Lett. B}\ }\textbf {\bibinfo {volume} {882}},\
  \bibinfo {pages} {141044} (\bibinfo {year} {2026})},\ \Eprint
  {https://arxiv.org/abs/2509.21644} {arXiv:2509.21644 [nucl-th]} \BibitemShut
  {NoStop}%
\bibitem [{\citenamefont {Monnai}\ \emph {et~al.}(2017)\citenamefont {Monnai},
  \citenamefont {Mukherjee},\ and\ \citenamefont {Yin}}]{Monnai:2016kud}%
  \BibitemOpen
  \bibfield  {author} {\bibinfo {author} {\bibfnamefont {A.}~\bibnamefont
  {Monnai}}, \bibinfo {author} {\bibfnamefont {S.}~\bibnamefont {Mukherjee}},\
  and\ \bibinfo {author} {\bibfnamefont {Y.}~\bibnamefont {Yin}},\ }\bibfield
  {title} {\bibinfo {title} {{Phenomenological Consequences of Enhanced Bulk
  Viscosity Near the QCD Critical Point}},\ }\href
  {https://doi.org/10.1103/PhysRevC.95.034902} {\bibfield  {journal} {\bibinfo
  {journal} {Phys. Rev. C}\ }\textbf {\bibinfo {volume} {95}},\ \bibinfo
  {pages} {034902} (\bibinfo {year} {2017})},\ \Eprint
  {https://arxiv.org/abs/1606.00771} {arXiv:1606.00771 [nucl-th]} \BibitemShut
  {NoStop}%
\bibitem [{\citenamefont {Du}\ \emph {et~al.}(2021)\citenamefont {Du},
  \citenamefont {An},\ and\ \citenamefont {Heinz}}]{Du:2021zqz}%
  \BibitemOpen
  \bibfield  {author} {\bibinfo {author} {\bibfnamefont {L.}~\bibnamefont
  {Du}}, \bibinfo {author} {\bibfnamefont {X.}~\bibnamefont {An}},\ and\
  \bibinfo {author} {\bibfnamefont {U.}~\bibnamefont {Heinz}},\ }\bibfield
  {title} {\bibinfo {title} {{Baryon transport and the QCD critical point}},\
  }\href {https://doi.org/10.1103/PhysRevC.104.064904} {\bibfield  {journal}
  {\bibinfo  {journal} {Phys. Rev. C}\ }\textbf {\bibinfo {volume} {104}},\
  \bibinfo {pages} {064904} (\bibinfo {year} {2021})},\ \Eprint
  {https://arxiv.org/abs/2107.02302} {arXiv:2107.02302 [hep-ph]} \BibitemShut
  {NoStop}%
\bibitem [{\citenamefont {Pradeep}\ \emph {et~al.}(2026)\citenamefont
  {Pradeep}, \citenamefont {Sogabe}, \citenamefont {Stephanov},\ and\
  \citenamefont {Yee}}]{Pradeep:2026xsu}%
  \BibitemOpen
  \bibfield  {author} {\bibinfo {author} {\bibfnamefont {M.~S.}\ \bibnamefont
  {Pradeep}}, \bibinfo {author} {\bibfnamefont {N.}~\bibnamefont {Sogabe}},
  \bibinfo {author} {\bibfnamefont {M.}~\bibnamefont {Stephanov}},\ and\
  \bibinfo {author} {\bibfnamefont {H.-U.}\ \bibnamefont {Yee}},\ }\bibfield
  {title} {\bibinfo {title} {{A non-fluctuational signature of the QCD critical
  point}},\ }\href {https://doi.org/10.1051/epjconf/202636415012} {\bibfield
  {journal} {\bibinfo  {journal} {EPJ Web Conf.}\ }\textbf {\bibinfo {volume}
  {364}},\ \bibinfo {pages} {15012} (\bibinfo {year} {2026})}\BibitemShut
  {NoStop}%
\end{thebibliography}%

\end{document}